\pdfoutput=1
\documentclass[sigconf, nonacm]{acmart}

\usepackage{textcase}
\makeatletter
\expandafter\def\expandafter\@secfont\expandafter{\@secfont\MakeTextUppercase}
\makeatother

\usepackage{xcolor}
\usepackage{array}
\usepackage{needspace}
\usepackage{float}
\newsavebox{\illustrationbox}

\newcommand{\boldstart}[1]{\noindent \textbf{\boldmath #1}}
\usepackage{tikz}
\usetikzlibrary{arrows.meta, positioning, fit, backgrounds, shapes.geometric, decorations.pathmorphing}
\definecolor{msgctrl}{RGB}{255,242,204}
\definecolor{msgctrlline}{RGB}{214,182,86}
\definecolor{msgdata}{RGB}{218,232,252}
\definecolor{msgdataline}{RGB}{108,142,191}
\definecolor{cvport}{RGB}{225,190,231}
\definecolor{cvportline}{RGB}{123,31,162}
\tikzset{
  op/.style={draw, circle, minimum size=13pt, inner sep=1pt, font=\small},
  cport/.style={draw=cvportline, fill=cvport, circle, minimum size=5pt, inner sep=0pt},
  ctrlop/.style={draw, rounded corners=2pt, thick, fill=black!8,
                 minimum height=17pt, inner xsep=5pt, align=center,
                 font=\small},
  data/.style={draw, densely dotted, rounded corners=2pt,
               minimum height=15pt, inner xsep=4pt, align=center,
               font=\scriptsize},
  flow/.style={-{Stealth[length=5pt]}, semithick},
  blockbody/.style={draw, dashed, rounded corners=4pt, inner sep=6pt},
  statebox/.style={draw=msgctrlline, fill=msgctrl, minimum height=13pt,
                   inner xsep=3pt, font=\scriptsize},
  tuplebox/.style={draw=msgdataline, fill=msgdata, minimum height=13pt,
                   minimum width=11pt, inner xsep=2pt, font=\scriptsize},
  coord/.style={draw, double, rounded corners=1pt, minimum height=15pt,
                inner xsep=5pt, font=\scriptsize},
  subdag/.style={draw, dashed, rounded corners=3pt, inner sep=3pt,
                 font=\scriptsize, align=center},
  sop/.style={draw, circle, minimum size=5.5pt, inner sep=0pt},
  sflow/.style={-{Stealth[length=2.5pt]}, thin},
  curly/.style={flow, decorate,
                decoration={snake, amplitude=.6pt, segment length=4pt, post length=3pt}},
}
\newcommand{\sysname}{Texera\xspace}
\newcommand{\sys}{WAFFLE\xspace}
\newcommand{\loopstart}{\textsf{LoopStart}\xspace}
\newcommand{\loopend}{\textsf{LoopEnd}\xspace}
\newcommand{\prim}[1]{{\setlength{\fboxsep}{1.5pt}%
  \fcolorbox{black}{white}{\texttt{\small #1}}}}
\newcommand{\primname}[1]{\mbox{\textit{#1}}}
\newcommand{\opname}[1]{\textsf{#1}}
\usepackage{xspace}
\usepackage{stfloats}

\AddToHook{shipout/after}{%
  \ifnum\numexpr\ReadonlyShipoutCounter+1\relax=\PreviousTotalPages\relax
    \balance
  \fi}

\begin{document}
\title{WAFFLE: Expressive Loop Control for Distributed Visual Dataflows}

\author{Xinyuan Lin}
\affiliation{%
  \institution{University of California, Irvine}
  \city{Irvine}
  \state{CA 92697}
  \country{USA}
}
\email{xinyual3@ics.uci.edu}

\author{Xiaozhen Liu}
\affiliation{%
  \institution{University of California, Irvine}
  \city{Irvine}
  \state{CA 92697}
  \country{USA}
}
\email{xiaozl3@ics.uci.edu}

\author{Chen Li}
\affiliation{%
  \institution{University of California, Irvine}
  \city{Irvine}
  \state{CA 92697}
  \country{USA}
}
\email{chenli@ics.uci.edu}

\begin{abstract}
Workflows represented as directed acyclic graphs (DAGs) give analysts and AI agents a structured view of a data analysis. Analysts can build and inspect workflows through a graphical interface, while agents can use a large language model to reason about individual steps and their dependencies. Yet the rules for repeating part of a workflow can be difficult to express on the graph. For example, an analyst running $k$-means may want to try several cluster counts and stop when a quality score reaches a target. Many visual workflow systems provide specialized operators for different loop patterns and focus on single-machine execution.  We present \sys{}, a novel framework for expressive loop control in distributed visual workflows. An author marks the part of the workflow to repeat and uses four programmable primitives to specify how the loop starts, what input each iteration receives, how the loop state changes, and when to continue. To execute such loops across machines, \sys{} delivers loop variables to the workers that need them and coordinates when each iteration can begin. We implemented \sys{} in Apache Texera and evaluated it through experiments and a user study. Our results show that \sys{} expresses a wider range of loop behaviors than the specialized operators in existing systems and supports loops in both materialized and pipelined execution.
\end{abstract}

\maketitle

\pagestyle{plain}
\begingroup\small\noindent\raggedright\textbf{Artifact Availability:}\\
The source code, data, and/or other artifacts have been made available at \url{https://github.com/Texera/WAFFLE}.
\endgroup\par\addvspace{0.25\baselineskip}

\section{Introduction}
\label{sec:introduction}

Visual workflows (or dataflows) represent a data analysis as a directed acyclic graph (DAG), in which operators perform individual steps and edges make the data dependencies between steps explicit. This representation has become increasingly common in data science systems. In KNIME~\cite{knime}, RapidMiner~\cite{rapidminer}, Dataiku~\cite{dataiku}, and Apache Texera\footnote{An Apache Incubator project (\url{https://texera.apache.org}).}~\cite{texera}, analysts build workflows by connecting operators on a graphical canvas. Databricks recently introduced a similar interface in Lakeflow Designer~\cite{lakeflow-designer}. For domain experts, the canvas makes it possible to assemble an analysis and inspect intermediate results with little or no programming~\cite{galaxy,scriptsvsgui}. Data Formulator~2, for example, lets analysts revisit an earlier step and explore an alternative by branching from it~\cite{formulator}. For AI agents, the same graph provides an explicit representation of the steps and their dependencies that a large language model can reason about when constructing or revising an analysis. Our recent work on BobFlow~\cite{bobflow,bobflowdemo} illustrates how this shared representation supports collaboration: an agent can construct a workflow, an analyst can inspect the output of a particular operator, and either can revise that operator on the same canvas.

\begin{figure}[!htbp]
  \centering
  \includegraphics[width=\columnwidth]{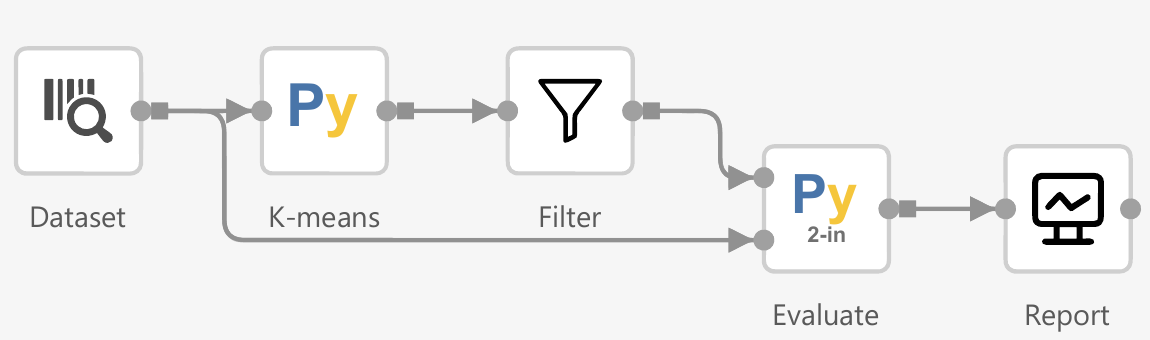}
  \caption{An example workflow to run the $k$-means algorithm for a fixed cluster count $K$. The \opname{Evaluate} operator scores the filtered clustering output using the original records.}
  \label{fig:clustering-workflow}
  \Description{A Texera workflow connects Dataset to K-means, Filter, Evaluate, and Report in sequence. A second edge carries the original records from Dataset to the lower input of Evaluate.}
\end{figure}

For example, an analyst choosing a cluster count can use the workflow in Figure~\ref{fig:clustering-workflow} to test one choice, say $K=2$, and inspect the resulting quality score.  

Suppose the analyst wants to try cluster counts from 2 through 10 and stop at the first score of at least 0.8. If the score at $K=2$ is 0.71, the workflow must run the \opname{K-means}, \opname{Filter}, and \opname{Evaluate} operators again on the same records with $K=3$. The analyst needs to specify which operators repeat, which input stays fixed, how $K$ changes, and how the score determines whether to continue. Together, these choices define the \emph{loop control} for the part of the workflow that needs to repeat.

Many visual workflow systems support loops through specialized operators. KNIME, for example, offers different loop starts for counting iterations, processing chunks, and iterating over files. Users must learn which operator fits a task, and a change to the task may exceed what the chosen operator can express. An analyst who initially tries every value of $K$ may later want to stop at the first value that meets a quality target. Expressing that change can require additional operators to expose the score and test the stopping condition. Much of the loop support in existing visual workflow systems also centers on single-machine execution. Section~\ref{sec:prelim-existing} discusses these approaches and their limitations.

Large-scale analyses often exceed a single machine's memory and compute, so visual workflows increasingly run on distributed engines such as Spark~\cite{spark} (used by Dataiku~\cite{dataiku-visual-spark} and Lakeflow Designer~\cite{lakeflow-designer}), Flink~\cite{flink}, and Texera~\cite{texera} to partition data and execute operators across machines. Spark and Flink were built for host-language programs, where loops live in driver code or programmatic iteration APIs~\cite{flinkiter}. Moving loop logic into host code, however, takes it off the canvas and breaks the shared visual representation for analysts and AI agents. In this paper, we develop \sys{}, a novel framework to support expressive loop control on the canvas in a distributed execution engine, and address the challenges of parallel workers per operator as well as complex loop structures such as branching and rejoining paths and nested loops.

\begin{figure}[htbp]
  \centering
  \includegraphics[width=\columnwidth]{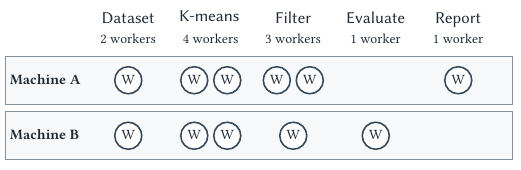}
  \caption{A distributed execution of the example workflow on two machines.}
  \label{fig:distributed-engine}
  \Description{Dataset has one worker on each machine, and K-means has two on each. Filter has two workers on Machine A and one on Machine B. Evaluate runs on B and Report runs on A.}
\end{figure}

The framework includes  four programmable steps, or \emph{primitives} (Section~\ref{sec:framework-boundaries}). In the running example, the primitives control the repeated runs of the clustering workflow in Figure~\ref{fig:clustering-workflow}. First, a step called \primname{init()} sets the starting number of clusters to two. For each run, \primname{provideData()} supplies the same records so that the analyst can compare clusterings across cluster counts. Once the \opname{Evaluate} operator produces a score, \primname{update()} increases the cluster count by one. Finally, \primname{checkCondition()} returns true if the score from the completed run is below 0.8 and the updated cluster count is at most ten. For example, a score of 0.71 with two clusters leads to a run with three.  To orchestrate these steps on a single machine, the engine can keep the current cluster count and quality score in local memory. In a distributed engine, as shown in Figure~\ref{fig:distributed-engine}, the workers that cluster the records, the worker that computes the score, and the worker that tests the stopping condition may execute on different machines at different times. They share no global memory. If the loop continues, the updated cluster count must reach the start of the loop even though data tuples flow only from upstream to downstream. 

Three questions arise naturally in a distributed engine. \emph{First, how can primitives on different workers share state within and across iterations?} In particular, the continuation test needs the score from \opname{Evaluate}, and the next iteration needs the updated cluster count. \emph{Second, how should control values travel along workflow edges with the data they govern?} Each \opname{K-means} worker needs the current $K$ before processing its first record. \emph{Third, how should the engine schedule the execution of a workflow that contains a loop?} In \emph{materialized execution}, a producer stores its output before its consumer starts. In \emph{pipelined execution}, the consumer can process tuples as they arrive.  These primitives make the optimization and scheduling of a workflow more challenging, especially for a pipelined execution.

We address these challenges with the following contributions.

\boldstart{(1) Expressive loop control (Section~\ref{sec:framework}).}
We propose one canvas construct (\loopstart{} and \loopend{}) driven by four primitives, runtime control variables, and control ports under well-formed loop rules, replacing fixed catalogs. Analysts and AI agents can bind properties and change input selection, updates, or stopping logic without rewiring the graph.

\boldstart{(2) Acyclic distributed loop execution (Section~\ref{sec:state}).}
We study how to execute loops across distributed workers without shared memory while keeping the workflow acyclic. Boundary workers run the four primitives on stored inputs and persist loop variables while control messages travel forward, keeping data off the coordinator. To repeat, the coordinator starts fresh workers once all body operators finish, avoiding operator reset logic.

\boldstart{(3) Distributed control-variable handling (Section~\ref{sec:state-lifecycle}).}
We study how to bind, merge, and scope control variables across distributed workers. Operators bind properties at the first tuple via FIFO control messages, or wait at a control port for sources, row conversion, and late or cross-branch values. Write-once merging deduplicates copies and flags conflicts on rejoining paths without global barriers, parallel edges broadcast messages with once-per-edge port conversion, and loop-ID and depth tags enforce nested lexical scoping.

\boldstart{(4) Materialized and pipelined loop scheduling (Section~\ref{sec:scheduling}).}
We study how to schedule loops in materialized and pipelined modes. In materialized mode, \sys{} stores and replays control messages per edge, enforces a completion barrier over all loop operators, and restarts loops in topological order. In pipelined mode, it extends Pasta~\cite{pasta} by materializing port and boundary edges to finish ports first and isolate loop regions, enabling hierarchical planning that matches flat search's schedulable plans and minimum additive cost on well-formed loops.

\boldstart{(5) Implementation and evaluation (Section~\ref{sec:eval}).}
We implement \sys{} in Apache \sysname{}~\cite{texera} and evaluate it via workflow benchmarks, an analyst user study, and LLM-agent tasks. \sys{} reproduces published loops and expresses adaptive policies without adding operators, helping analysts and an LLM agent build and revise loops more reliably than in baseline systems. Experiments also confirm order-independent merging and consistent parallel binding, quantify materialized boundary overhead against static unrolling, and show major planning speedups on branching graphs.

\section{Preliminaries}
\label{sec:prelim}

\subsection{Workflows and Their Distributed Executions}
\label{sec:prelim-workflows}

In a GUI-based workflow system (e.g., KNIME~\cite{knime}, Orange~\cite{orange}, or Texera~\cite{texera}), a \emph{workflow} is a directed acyclic graph (DAG) of \emph{operators}~\cite{dryad,hyracks,knime}, each with input ports, output ports, and \emph{properties} such as the cluster count of \opname{K-means} or the path of a file scan (Figure~\ref{fig:clustering-workflow}). Every property is \emph{static}: the user sets its value before execution, and it remains fixed during the run. Directed \emph{edges} connect output ports to input ports and carry tables modeled as bags of \emph{tuples} with a fixed schema. A \emph{source} operator produces tuples from bounded inputs, and downstream operators consume tuples and emit results until all source data is processed.

A distributed engine such as Amber~\cite{amber} runs a workflow on workers across machines managed by a coordinator (Figure~\ref{fig:distributed-engine}); we initially assume one worker per operator and generalize to multiple workers in \S\ref{sec:state-alignment}. Workers share no memory and pass tuples along edges, while the coordinator sends control messages~\cite{icedtea,stateretrieval}.

\subsection{Need for Loop Control}
\label{sec:prelim-need}

Because operator properties are fixed before execution, a workflow cannot natively repeat a sub-DAG with a different property value each time, as the following examples illustrate.

\begin{example}
\label{ex:kmeans}
A data scientist wants to find the number of clusters $K$ that gives the best score on a dataset. Silhouette width~\cite{silhouettes} and the gap statistic~\cite{gapstat} are two criteria for choosing $K$. The same sub-DAG runs \opname{K-means}~\cite{lloyd,macqueen} and scores the result for each $K$ from 2 through 10.
\end{example}

\begin{example}
\label{ex:files}
An analyst wants the average order price for each monthly CSV file in the directory \texttt{sales/}, running the same sub-DAG once per file to read its rows and average order prices.
\end{example}

In a standard DAG workflow, each operator runs only once. Supporting \emph{loop control} requires specifying which operators repeat and when to stop: a \emph{loop} encloses the repeated sub-DAG between two boundary operators, \loopstart{} and \loopend{}, serving as a loop header in imperative code. Unlike a program where data and loop variables share one memory space, a workflow streams data as tuples, stores configuration in static properties, and executes operators on separate workers, so each iteration must deliver the updated $K$ or file path to every worker that uses it.

\subsection{Limitations of Existing Solutions}
\label{sec:prelim-existing}

Custom update and stopping rules can be hard to express or revise in existing visual workflow systems (Table~\ref{tab:loop-comparison}). First, catalog-based systems such as KNIME~\cite{knimeflow}, RapidMiner~\cite{rapidminercustom}, and Alteryx~\cite{alteryx} offer specialized loop operators or macros for fixed patterns, such as counting iterations, stepping through table chunks, or running per control record. When an analyst needs custom logic, such as stopping Example~\ref{ex:kmeans} at a target score or updating $K$ adaptively, built-in loop nodes often fall short, forcing users to switch constructs or wire extra formula, filter, or Python nodes to update flow variables or macros. In KNIME Analytics Platform and RapidMiner Studio, a counting loop can run its entire body on the analyst's workstation~\cite{knimeflow,rapidminercustom}. Second, feedback-edge tools such as n8n~\cite{n8nloops} avoid large catalogs by updating $K$ in one node, testing termination in an \opname{If} node, and wiring a backward edge to the body, introducing cycles and scattering control across nodes and links. Third, Dataiku can run visual recipes on Spark~\cite{dataiku-visual-spark}. Its canvas has no loop construct, so analysts use an external Python scenario to repeat recipes~\cite{dataikuscenarios}.

Table~\ref{tab:loop-comparison} counts KNIME's loop-start families with recursive variants grouped once~\cite{knimeloopref}, RapidMiner's Loops-group operators~\cite{rapidminerloops}, and \sys{}'s \loopstart{}/\loopend{} pair as one. Section~\ref{sec:framework} introduces \sys{} to overcome these limitations on the canvas.

\begin{table}[!htbp]
  \centering
  \caption{Dedicated loop constructs on the canvas.}
  \label{tab:loop-comparison}
\footnotesize \setlength{\tabcolsep}{3pt}
  \begin{tabular}{|l|c|>{\raggedright\arraybackslash}p{4.6cm}|}
    \hline
    \textbf{System} & \textbf{Loop} & \textbf{How users specify loops} \\
    & \textbf{constructs} & \\
    \hline
    KNIME~\cite{knime,knimeloopref} & 9 & Choose matching loop start and end nodes \\
    \hline
    RapidMiner~\cite{rapidminer,rapidminerloops} & 18 & Put the steps to repeat inside a loop operator \\
    \hline
    Alteryx~\cite{alteryx} & 2 & Use a batch or iterative macro \\
    \hline
    n8n~\cite{n8nloops} & 1 & Use Loop Over Items or loop back with If \\
    \hline
    Dataiku~\cite{dataikuscenarios} & 0 & Repeat data processing with a Python script \\
    \hline
    \textbf{\sys} & 1 & Write loop logic in four code fields \\
    \hline
  \end{tabular}
\end{table}

\section{The \sys{} Framework}
\label{sec:framework}

We develop a new framework called ``\sys{}''\footnote{\textbf{W}orkflows \textbf{A}nd control \textbf{F}low: a \textbf{F}ramework for \textbf{L}oop \textbf{E}xecution.} to support loop control in distributed visual workflow systems. Authors use the same loop construct in both execution modes. A control port makes a property dependency explicit when its value may arrive late on an ordinary input (Sections~\ref{sec:framework-port} and~\ref{sec:scheduling}).

\makeatletter\@secpenalty=0\makeatother
\subsection{Overview}
\makeatletter\@secpenalty=-300\makeatother
\label{sec:framework-overview}
\label{sec:requirements}

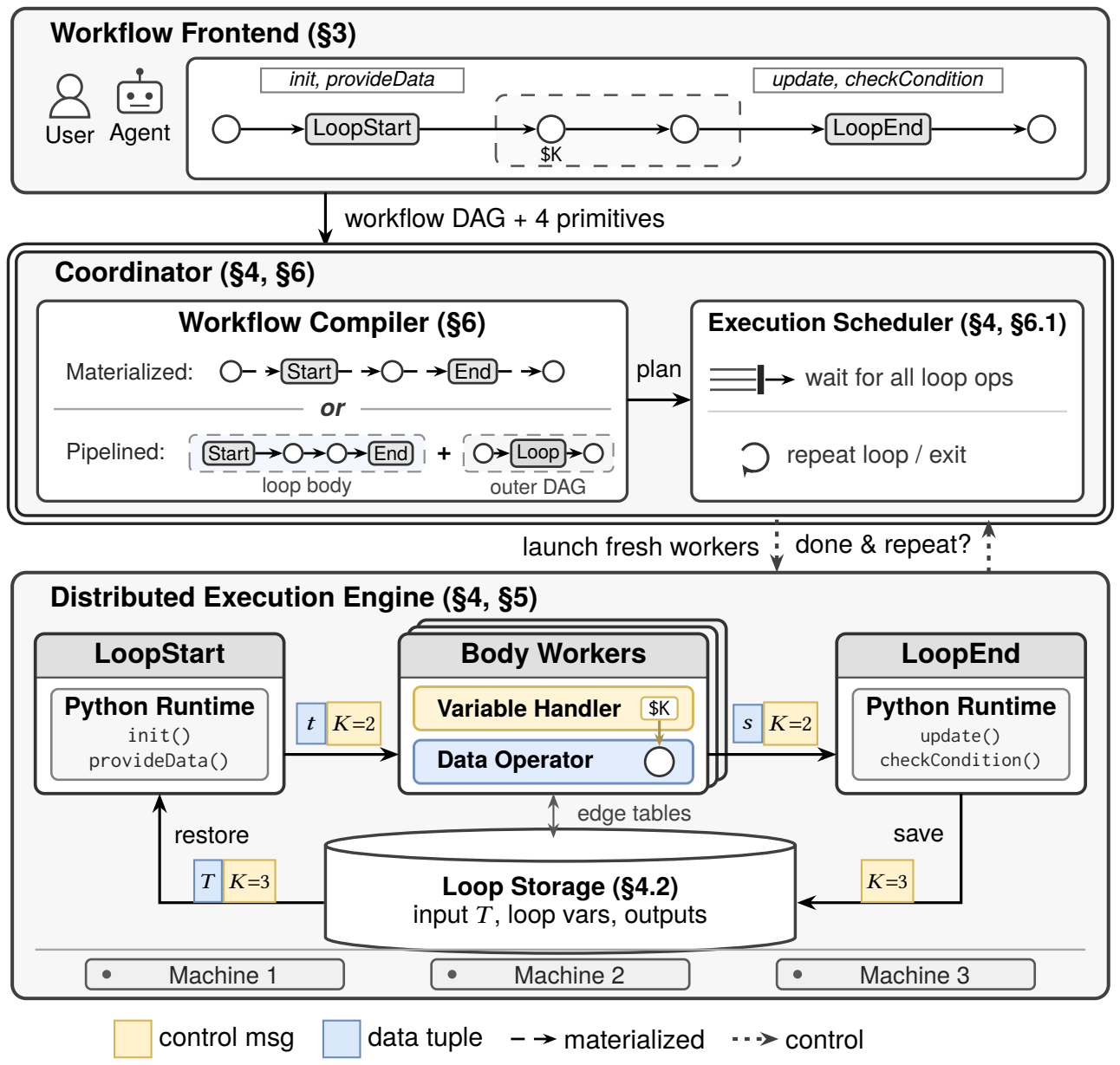
\begin{figure}[!htbp]
  \centering
  {\renewcommand{\familydefault}{qhv}\renewcommand{\sfdefault}{qhv}\normalfont
  \begin{tikzpicture}[x=1pt,y=1pt,
      tier/.style={draw=black!75, rounded corners=3pt, line width=0.75pt, fill=black!3},
      comp/.style={draw=black!75, rounded corners=2pt, line width=0.62pt, fill=white},
      wbox/.style={draw=black!80, rounded corners=2pt, line width=0.7pt, fill=white},
      submod/.style={draw=black!50, fill=black!3, rounded corners=1.5pt, line width=0.48pt},
      sbox/.style={statebox, minimum height=8pt, inner xsep=1.1pt, font=\fontsize{4.9}{5.4}\selectfont},
      tbox/.style={tuplebox, minimum height=8pt, minimum width=6.2pt, inner xsep=0.9pt, font=\fontsize{4.9}{5.4}\selectfont},
      arrlbl/.style={font=\fontsize{5.6}{6.2}\selectfont, inner sep=1pt, fill=white, text=black},
      sublbl/.style={font=\fontsize{5.3}{5.8}\selectfont, text=black!80, inner sep=0pt, align=left},
      ctrlarr/.style={-{Stealth[length=4pt]}, line width=0.8pt, black!75, dash pattern=on 1.1pt off 1.5pt},
      mainarr/.style={-{Stealth[length=4.2pt]}, semithick},
      miniarr/.style={-{Stealth[length=3.0pt]}, line width=0.52pt},
      minimat/.style={-{Stealth[length=3.0pt]}, line width=0.52pt, densely dashed},
      miniop/.style={draw=black!80, circle, fill=white, minimum size=5.8pt, inner sep=0pt, line width=0.52pt},
      minictrl/.style={draw=black!80, rounded corners=1.2pt, fill=black!10, line width=0.52pt,
                       font=\fontsize{4.9}{5.4}\selectfont\sffamily, inner xsep=1.5pt, inner ysep=0.9pt}]

    \draw[tier] (0,175) rectangle (238,215);
    \node[font=\scriptsize\bfseries, anchor=west] at (5,209) {Workflow Frontend (\S\ref{sec:framework})};

    \draw[draw=black!75, fill=white, line width=0.55pt] (12.5,198) circle (2.6pt);
    \draw[draw=black!75, fill=white, line width=0.55pt] (8.3,191.4) arc[start angle=180, end angle=0, radius=4.2pt] -- cycle;
    \node[font=\fontsize{5.1}{5.5}\selectfont] at (12.5,187.6) {User};

    \draw[draw=black!75, fill=white, rounded corners=1.2pt, line width=0.55pt] (23,192.4) rectangle (32.4,199);
    \draw[black!75, line width=0.5pt] (27.7,199) -- (27.7,201);
    \fill[black!75] (27.7,201.3) circle (0.8pt);
    \fill[black!75] (25.7,196) circle (0.8pt);
    \fill[black!75] (29.7,196) circle (0.8pt);
    \draw[black!75, line width=0.45pt] (25.6,193.9) -- (29.8,193.9);
    \node[font=\fontsize{5.1}{5.5}\selectfont] at (27.7,187.6) {Agent};

    \draw[comp] (38,178) rectangle (233,204.2);
    \draw[draw=black!65, dashed, rounded corners=2pt, line width=0.5pt, fill=black!2]
      (105,180.8) rectangle (158,196.2);
    \node[miniop] (c_s) at (46.5,188.8) {};
    \node[minictrl] (c_ls) at (76,188.8) {LoopStart};
    \node[miniop] (c_1) at (117,188.8) {};
    \node[font=\fontsize{5.0}{5.4}\selectfont\ttfamily] at (117,183.3) {\$K};
    \node[miniop] (c_2) at (146,188.8) {};
    \node[minictrl] (c_le) at (188,188.8) {LoopEnd};
    \node[miniop] (c_e) at (223.5,188.8) {};
    \draw[draw=black!50, fill=white, line width=0.4pt] (54,196.8) rectangle (98,202);
    \node[font=\fontsize{4.4}{4.8}\selectfont\itshape] at (76,199.4) {init, provideData};
    \draw[draw=black!50, fill=white, line width=0.4pt] (161,196.8) rectangle (215,202);
    \node[font=\fontsize{4.4}{4.8}\selectfont\itshape] at (188,199.4) {update, checkCondition};
    \draw[miniarr] (c_s) -- (c_ls);
    \draw[miniarr] (c_ls) -- (c_1);
    \draw[miniarr] (c_1) -- (c_2);
    \draw[miniarr] (c_2) -- (c_le);
    \draw[miniarr] (c_le) -- (c_e);

    \draw[mainarr] (68,175) -- (68,163);
    \node[arrlbl, anchor=west] at (71,169) {workflow DAG + 4 primitives};

    \draw[draw=black!85, double, double distance=1.1pt, rounded corners=3pt, line width=0.65pt, fill=black!3]
      (0,104) rectangle (238,163);
    \node[font=\scriptsize\bfseries, anchor=west] at (6,157.2) {Coordinator (\S\ref{sec:state}, \S\ref{sec:scheduling})};

    \draw[comp] (5.5,108) rectangle (133.5,151.5);
    \node[font=\fontsize{6.0}{6.6}\selectfont\bfseries] at (69.5,146.2) {Workflow Compiler (\S\ref{sec:scheduling})};
    \node[font=\fontsize{4.9}{5.3}\selectfont, anchor=west, text=black!85] at (8.5,136.2) {Materialized:};
    \node[miniop, minimum size=4.4pt] (m0) at (47.5,136.2) {};
    \node[minictrl, inner xsep=1.2pt, font=\fontsize{4.5}{4.9}\selectfont\sffamily] (m1) at (64.5,136.2) {Start};
    \node[miniop, minimum size=4.4pt] (m2) at (82.5,136.2) {};
    \node[minictrl, inner xsep=1.2pt, font=\fontsize{4.5}{4.9}\selectfont\sffamily] (m3) at (100,136.2) {End};
    \node[miniop, minimum size=4.4pt] (m4) at (117.5,136.2) {};
    \draw[minimat] (m0) -- (m1);
    \draw[minimat] (m1) -- (m2);
    \draw[minimat] (m2) -- (m3);
    \draw[minimat] (m3) -- (m4);
    \draw[black!35, line width=0.45pt] (9,128.0) -- (130,128.0);
    \node[font=\fontsize{5.3}{5.7}\selectfont\bfseries\itshape, text=black!80, fill=white, inner xsep=3.5pt, inner ysep=0.4pt] at (69.5,128.0) {or};
    \node[font=\fontsize{4.9}{5.3}\selectfont, anchor=west, text=black!85] at (8.5,118.4) {Pipelined:};
    \draw[draw=black!45, densely dashed, rounded corners=1.2pt, fill=msgdata!30] (38.5,114.4) rectangle (89.5,122.4);
    \node[minictrl, inner xsep=1.0pt, font=\fontsize{4.2}{4.6}\selectfont\sffamily] (p1) at (47,118.4) {Start};
    \node[miniop, minimum size=4.0pt] (p2) at (61,118.4) {};
    \node[miniop, minimum size=4.0pt] (p3) at (70.5,118.4) {};
    \node[minictrl, inner xsep=1.0pt, font=\fontsize{4.2}{4.6}\selectfont\sffamily] (p4) at (82.2,118.4) {End};
    \draw[miniarr] (p1) -- (p2);
    \draw[miniarr] (p2) -- (p3);
    \draw[miniarr] (p3) -- (p4);
    \node[font=\fontsize{5.8}{6.2}\selectfont\bfseries] at (93.8,118.4) {+};
    \draw[draw=black!45, densely dashed, rounded corners=1.2pt, fill=black!3] (98,114.4) rectangle (130.5,122.4);
    \node[miniop, minimum size=4.0pt] (o1) at (102.3,118.4) {};
    \node[minictrl, inner xsep=1.2pt, fill=black!14, font=\fontsize{4.2}{4.6}\selectfont\sffamily] (ob) at (114.2,118.4) {Loop};
    \node[miniop, minimum size=4.0pt] (o2) at (126.2,118.4) {};
    \draw[minimat] (o1) -- (ob);
    \draw[minimat] (ob) -- (o2);
    \node[font=\fontsize{4.5}{4.9}\selectfont, text=black!75] at (64,111.2) {loop body};
    \node[font=\fontsize{4.5}{4.9}\selectfont, text=black!75] at (114.2,111.2) {outer DAG};

    \draw[mainarr] (133.5,130) -- (147.5,130);
    \node[font=\fontsize{5.2}{5.6}\selectfont, above=0.6pt] at (140.5,130) {plan};

    \draw[comp] (147.5,108) rectangle (232.5,151.5);
    \node[font=\fontsize{5.4}{6.0}\selectfont\bfseries] at (190,146.2) {Execution Scheduler (\S\ref{sec:state}, \S\ref{sec:scheduling-reexec})};
    \draw[black!70, line width=0.5pt] (151.5,136.6) -- (161.5,136.6);
    \draw[black!70, line width=0.5pt] (151.5,134.4) -- (161.5,134.4);
    \draw[black!70, line width=0.5pt] (151.5,132.2) -- (161.5,132.2);
    \draw[black!85, line width=1.4pt] (162.5,131.2) -- (162.5,137.6);
    \draw[miniarr] (163.5,134.4) -- (170,134.4);
    \node[sublbl, anchor=west] at (172,134.4) {wait for all loop ops};
    \draw[black!18, line width=0.4pt] (151,127.5) -- (229,127.5);
    \draw[-{Stealth[length=2.8pt]}, line width=0.6pt, black!80] (158.5,119.0) arc[start angle=150, end angle=-150, radius=3.0pt];
    \node[sublbl, anchor=west] at (168,117.8) {repeat loop / exit};

    \draw[ctrlarr] (166,104) -- (166,92.5);
    \node[arrlbl, anchor=east] at (163.5,98.2) {launch fresh workers};
    \draw[ctrlarr] (212,92.5) -- (212,104);
    \node[arrlbl, anchor=east] at (209.5,98.2) {done \& repeat?};

    \draw[tier] (0,0) rectangle (238,92.5);
    \node[font=\scriptsize\bfseries, anchor=west] at (5,86.5) {Distributed Execution Engine (\S\ref{sec:state}, \S\ref{sec:state-lifecycle})};

    \begin{scope}
      \clip[rounded corners=2pt] (5,44.5) rectangle (59,79.2);
      \fill[white] (5,44.5) rectangle (59,79.2);
      \fill[black!12] (5,69.7) rectangle (59,79.2);
      \draw[black!65, line width=0.45pt] (5,69.7) -- (59,69.7);
    \end{scope}
    \draw[wbox, fill=none] (5,44.5) rectangle (59,79.2);
    \node[font=\scriptsize\bfseries] at (32,74.4) {\loopstart};
    \draw[submod] (8.5,47.5) rectangle (55.5,67.2);
    \node[font=\fontsize{5.4}{6.0}\selectfont\bfseries] at (32,63.0) {Python Runtime};
    \node[font=\fontsize{4.7}{5.4}\selectfont\ttfamily, text=black!85, align=center] at (32,54.2) {init()\\provideData()};

    \draw[wbox, fill=black!5] (88,47.5) rectangle (155,82.2);
    \draw[wbox, fill=black!3] (86,46.0) rectangle (153,80.7);
    \begin{scope}
      \clip[rounded corners=2pt] (84,44.5) rectangle (151,79.2);
      \fill[white] (84,44.5) rectangle (151,79.2);
      \fill[black!12] (84,69.7) rectangle (151,79.2);
      \draw[black!65, line width=0.45pt] (84,69.7) -- (151,69.7);
    \end{scope}
    \draw[wbox, fill=none] (84,44.5) rectangle (151,79.2);
    \node[font=\scriptsize\bfseries] at (117.5,74.4) {Body Workers};

    \draw[draw=msgctrlline, fill=msgctrl!80, rounded corners=1.5pt, line width=0.55pt]
      (87.2,58.3) rectangle (147.8,67.7);
    \node[font=\fontsize{5.1}{5.6}\selectfont\bfseries, anchor=west] at (89.0,63.0) {Variable Handler};
    \node[font=\fontsize{4.9}{5.3}\selectfont\ttfamily, fill=white, draw=msgctrlline, rounded corners=0.8pt, inner xsep=1.5pt, inner ysep=0.7pt] (bw_k) at (140.5,63.0) {\$K};

    \draw[draw=msgdataline, fill=msgdata!80, rounded corners=1.5pt, line width=0.55pt]
      (87.2,46.7) rectangle (147.8,56.1);
    \node[font=\fontsize{5.1}{5.6}\selectfont\bfseries, anchor=west] at (89.0,51.4) {Data Operator};
    \node[miniop, minimum size=6.2pt] (bw_op) at (140.5,51.4) {};
    \draw[-{Stealth[length=2.8pt]}, line width=0.6pt, msgctrlline!80!black] (bw_k.south) -- (bw_op.north);

    \begin{scope}
      \clip[rounded corners=2pt] (179,44.5) rectangle (233,79.2);
      \fill[white] (179,44.5) rectangle (233,79.2);
      \fill[black!12] (179,69.7) rectangle (233,79.2);
      \draw[black!65, line width=0.45pt] (179,69.7) -- (233,69.7);
    \end{scope}
    \draw[wbox, fill=none] (179,44.5) rectangle (233,79.2);
    \node[font=\scriptsize\bfseries] at (206,74.4) {\loopend};
    \draw[submod] (182.5,47.5) rectangle (229.5,67.2);
    \node[font=\fontsize{5.4}{6.0}\selectfont\bfseries] at (206,63.0) {Python Runtime};
    \node[font=\fontsize{4.4}{5.2}\selectfont\ttfamily, text=black!85, align=center] at (206,54.2) {update()\\checkCondition()};

    \draw[mainarr] (59,53) -- (84,53);
    \node[sbox] (m1c) at (74.2,59.7) {$K{=}2$};
    \node[tbox, left=0pt of m1c] {$t$};

    \draw[mainarr] (151,53) -- (179,53);
    \node[sbox] (m2c) at (169,59.7) {$K{=}2$};
    \node[tbox, left=0pt of m2c] {$s$};

    \node[cylinder, shape border rotate=90, draw=black!75, fill=white, line width=0.65pt,
          aspect=0.10, minimum width=102pt, minimum height=17pt, align=center,
          font=\fontsize{5.5}{6.2}\selectfont] (store) at (119,20.8)
          {\textbf{Loop Storage (\S\ref{sec:state-code})}\\[-0.3pt]input $T$, loop vars, outputs};

    \draw[mainarr] (store.west) -| (32,44.5);
    \node[font=\fontsize{5.3}{5.8}\selectfont, anchor=west, inner sep=1pt] at (34,35.5) {restore};
    \node[sbox, minimum height=7pt, font=\fontsize{4.7}{5.0}\selectfont] (r_k) at (51.5,25.5) {$K{=}3$};
    \node[tbox, minimum height=7pt, minimum width=6pt, font=\fontsize{4.7}{5.0}\selectfont, left=0pt of r_k] {$T$};

    \draw[mainarr] (206,44.5) |- (store.east);
    \node[font=\fontsize{5.3}{5.8}\selectfont, anchor=east, inner sep=1pt] at (203.5,35.5) {save};
    \node[sbox, minimum height=7pt, font=\fontsize{4.7}{5.0}\selectfont] at (190,25.5) {$K{=}3$};

    \draw[{Stealth[length=3.3pt]}-{Stealth[length=3.3pt]}, thin, black!65] (117.5,44.5) -- (117.5,34.8);
    \node[font=\fontsize{4.8}{5.2}\selectfont, anchor=west, text=black!75] at (119.5,39.8) {edge tables};

    \draw[black!35, line width=0.45pt] (5,10.6) -- (233,10.6);
    \foreach \mx/\mlbl in {44/Machine 1, 119/Machine 2, 194/Machine 3} {
      \draw[draw=black!65, fill=black!6, rounded corners=1.2pt, line width=0.5pt] (\mx-28,2.0) rectangle (\mx+28,8.5);
      \fill[black!65] (\mx-23.5,5.25) circle (0.95pt);
      \node[font=\fontsize{5.2}{5.6}\selectfont\sffamily, text=black!85] at (\mx+2,5.25) {\mlbl};
    }

    \node[sbox, minimum width=8pt, anchor=west] (lg1) at (22,-8.8) {};
    \node[font=\fontsize{5.7}{6.3}\selectfont, anchor=west, inner sep=1.3pt] (lg1t) at (lg1.east) {control msg};
    \node[tbox, minimum width=8pt, anchor=west] (lg2) at ([xshift=4.5pt]lg1t.east) {};
    \node[font=\fontsize{5.7}{6.3}\selectfont, anchor=west, inner sep=1.3pt] (lg2t) at (lg2.east) {data tuple};
    \draw[minimat] ([xshift=4.5pt]lg2t.east) -- ++(10pt,0) coordinate (lg3e);
    \node[font=\fontsize{5.7}{6.3}\selectfont, anchor=west, inner sep=1.3pt] (lg3t) at (lg3e) {materialized};
    \draw[ctrlarr] ([xshift=4.5pt]lg3t.east) -- ++(10pt,0) coordinate (lg4e);
    \node[font=\fontsize{5.7}{6.3}\selectfont, anchor=west, inner sep=1.3pt] at (lg4e) {control};
  \end{tikzpicture}}
  \caption{System architecture of \sys{} across authoring, compilation, scheduling, and distributed execution.}
  \label{fig:waffle-architecture}
  \Description{A three-layer component architecture of WAFFLE. Top: Workflow Frontend (Section 3) where a User or Agent builds a workflow DAG on the Visual Canvas with LoopStart (init, provideData), a dashed loop body referencing dollar K, and LoopEnd (update, checkCondition). Middle: double-bordered Coordinator (Sections 4 and 6) containing two side-by-side components: Workflow Compiler (Section 6), illustrating either a materialized or a hierarchical pipelined execution plan separated by an explicit or divider, passing the plan to Execution Scheduler (Sections 4 and 6.1), which waits for all loop operators and repeats the loop or exits downstream. Bottom: Distributed Execution Engine (Sections 4 and 5) over Machine 1 to Machine 3 containing LoopStart and LoopEnd Python Runtime workers, stacked Body Workers with a yellow Variable Handler binding dollar K to a blue Data Operator, Fries-style data tuple and control message chips on worker channels, and a Loop Storage cylinder saving K equals 3 from LoopEnd and restoring input T and K equals 3 to LoopStart across iterations.}
\end{figure}

Figure~\ref{fig:waffle-architecture} shows the system architecture of \sys{}. A user or AI agent encloses a loop body between \loopstart{} and \loopend{} on the workflow frontend. Inside the coordinator, the workflow compiler builds a materialized or hierarchical pipelined plan (\S\ref{sec:scheduling}), and the execution scheduler launches fresh workers per iteration, waits for all loop operators to finish, and repeats the loop or advances downstream (\S\ref{sec:state}, \S\ref{sec:scheduling-reexec}). Distributed workers exchange data tuples and control messages across machines while loop storage carries saved loop variables and input data across iterations (\S\ref{sec:state-code}, \S\ref{sec:state-lifecycle}).

\sys{} is guided by three requirements and corresponding design principles:

{\em (1) Expressive programmable boundaries.} To match a programming language's expressiveness for at-least-once \texttt{do-while} updates and data-dependent stopping rules beyond fixed catalogs, such as stopping at a target score (Example~\ref{ex:kmeans}) or handling an unknown file count (Example~\ref{ex:files}), \sys{} decomposes a loop into four primitives (initialization, per-iteration input, update, and condition) exposed on two \emph{loop boundary operators}, \loopstart{} and \loopend{}, enclosing the repeated sub-DAG (\emph{body}) on the canvas (\S\ref{sec:framework-boundaries}).

{\em (2) Distributed boundary execution.} Because control logic must run on different workers at different times and exchange values such as $K$ and \texttt{score} without shared memory, \sys{} executes these primitives at the two boundaries: \loopstart{} initializes state and supplies iteration input before the body, while \loopend{} updates state and tests the condition after body results arrive, so the engine schedules boundary and body workers separately (\S\ref{sec:state}).

{\em (3) Runtime control variables.} To bind otherwise static operator properties to values from loop primitives or upstream data at runtime, such as \texttt{\$K} in Example~\ref{ex:kmeans} or \texttt{\$file} in Example~\ref{ex:files}, \sys{} introduces \emph{control variables}\footnote{Named after the loop control variable of an imperative \texttt{for} loop.} that travel along data edges or enter through an operator's \emph{control port} (\S\ref{sec:framework-statevars}).

\subsection{Configuring Loops in \sys}
\label{sec:framework-boundaries}
\label{sec:framework-code}

\begin{figure}[!htbp]
  \centering
  \begin{tikzpicture}[
      opl/.style={font=\footnotesize\sffamily, align=center},
      fld/.style={font=\footnotesize, inner sep=0pt}]
    \setlength{\fboxsep}{1.2pt}%
    \node[op, label={[opl]below:Dataset}] (src) {};
    \node[ctrlop, font=\footnotesize, right=10pt of src] (ls) {\loopstart};
    \node[op, right=14pt of ls,
          label={[opl, name=kmlbl]below:{K-means\\ (\texttt{\$K})}}] (km) {};
    \node[op, right=15pt of km, label={[opl, name=fllbl]below:Filter}] (fl) {};
    \node[op, right=15pt of fl, label={[opl, name=evlbl]below:Evaluate}] (ev) {};
    \node[ctrlop, font=\footnotesize, right=13pt of ev] (le) {\loopend};
    \coordinate[right=28pt of le.east] (out);
    \draw[flow] (src) -- (ls);
    \draw[flow] (ls) -- (km);
    \draw[flow] (km) -- (fl);
    \draw[flow] (fl) -- (ev);
    \draw[flow] (ev) -- (le);
    \draw[flow] (le) -- node[opl, below=4pt, inner xsep=0pt, pos=0.68] {$(K,\mathrm{score})$} (out);
    \node[fld, anchor=south] at ([yshift=12pt]ls.north)
      {\begin{tabular}{@{}r@{\,}l@{}}
         \primname{init()}: & \fbox{\texttt{K = 2}}\\[1pt]
         \primname{provideData()}: & \fbox{\texttt{D}}
       \end{tabular}};
    \node[fld, anchor=south] at ([yshift=12pt]le.north)
      {\begin{tabular}{@{}r@{\,}l@{}}
         \primname{update()}: & \fbox{\texttt{K += 1}}\\[1pt]
         \primname{checkCondition()}: & \fbox{\texttt{K <= 10}}
       \end{tabular}};
    \begin{scope}[on background layer]
      \node[blockbody, fit=(km)(ev)(kmlbl)(fllbl)(evlbl),
            label={[font=\footnotesize]below:loop body}] {};
    \end{scope}
  \end{tikzpicture}
  \caption{K-means loop for Example~\ref{ex:kmeans}, reusing the dataset with a different $K$ in each iteration.}
  \label{fig:loop-kmeans}
  \Description{A source feeds LoopStart, whose fields read init K equals 2 and provideData D. The dashed body holds K-means, whose number of clusters is dollar K, Filter, and Evaluate. LoopEnd's fields read update K plus equals 1 and condition K at most 10, and its output rows pair each K with its score.}
\end{figure}
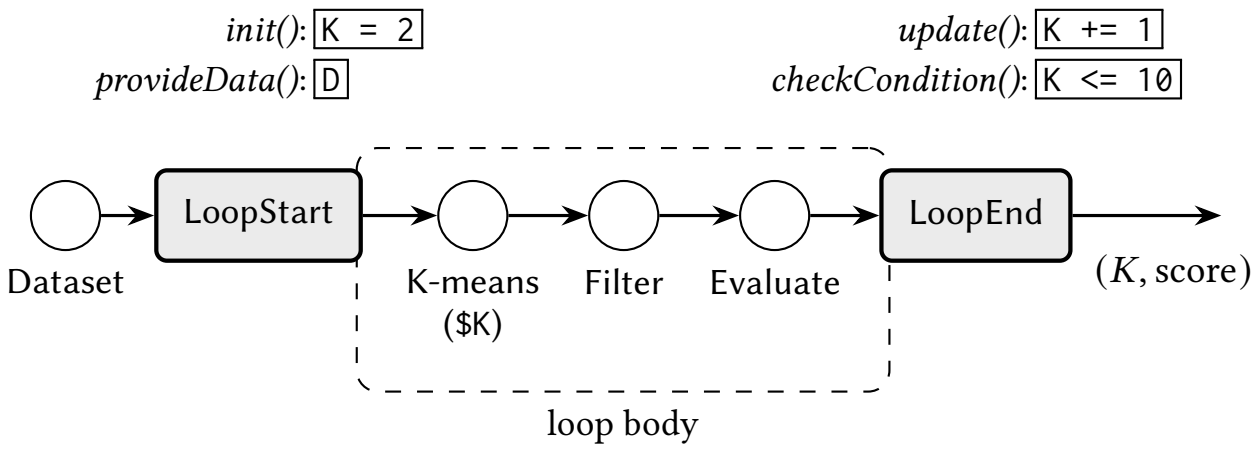

To build a loop, a user encloses a visible sub-DAG between \loopstart{} and \loopend{} on the canvas and fills in four Python primitives on their configuration panels (Figure~\ref{fig:loop-kmeans}, which omits Figure~\ref{fig:clustering-workflow}'s direct original-records edge until \S\ref{sec:state-branching}). We use Python as an example because it is a commonly used language that makes \sys{} easier to use, though \sys{} is not specific to Python. The primitives split across the boundaries by data availability: \loopstart{} runs \primname{init()} and \primname{provideData()} before the body with the loop's input table $T$ available as Pandas DataFrame \texttt{D} (\S\ref{sec:state-code}), and \loopend{} runs \primname{update()} and \primname{checkCondition()} once all iteration inputs arrive.

\primname{init()}, on \loopstart{} (e.g., \prim{K = 2}).\hspace{0.75em}It declares loop variables, such as \texttt{K = 2} in Example~\ref{ex:kmeans} or \texttt{i = 0} in Example~\ref{ex:files}. Although \primname{init()} runs each iteration, saved updates overwrite modified values after iteration~1 (\S\ref{sec:state-code}); loop variables assigned in \primname{init()} or \primname{update()} persist across iterations for downstream body operators (\S\ref{sec:framework-state}).

\primname{provideData()}, on \loopstart{} (e.g., \prim{D}).\hspace{0.75em}This is the only data-producing primitive: it emits tuples to the body each iteration, and each assigned variable becomes a control variable. Ending with an expression like \texttt{D} sends $T$ (Example~\ref{ex:kmeans}), while Python's \texttt{None} (no value) or an assignment sends variables without tuples. In Example~\ref{ex:files} (Figure~\ref{fig:pipelined-regions}, \S\ref{sec:scheduling}), \opname{ListFiles} outputs \texttt{path} for a nonempty directory, so \texttt{file = D.path[i]} sends \texttt{file} without tuples to \opname{ReadFile}'s control port (\S\ref{sec:framework-port}) to set \texttt{\$file}. \opname{Average} averages prices and \opname{Add path} labels rows with \texttt{\$file} before \loopend{}.

\primname{update()}, on \loopend{} (e.g., \prim{K += 1}).\hspace{0.75em}Once all inputs to \loopend{} arrive, this primitive updates loop variables using \texttt{D} and received control variables rather than the iteration's output rows directly.

\primname{checkCondition()}, on \loopend{} (e.g., \prim{K <= 10}).\hspace{0.75em}It tests \texttt{D} and updated control variables after \primname{update()} to decide whether to repeat; checking before the update would run the body once more at $K = 11$. Because the test follows the body, the body runs at least once, for $K = 2, \dots, 10$ (Example~\ref{ex:kmeans}) or until \texttt{i < len(D)} is false after \texttt{i += 1} (Example~\ref{ex:files}); Figure~\ref{fig:loop-flow} (\S\ref{sec:framework-state}) traces this order.

\begin{example}
\label{ex:stopping}
To stop when the clustering score reaches 0.8 or after $K = 10$, \opname{Evaluate} exposes \texttt{score} as a control variable, and the user keeps \prim{K = 2}, \prim{D}, and \prim{K += 1} from Figure~\ref{fig:loop-kmeans} while changing only \primname{checkCondition()} to \prim{score < 0.8 and K <= 10}.
\end{example}

Changing a loop rule edits only the boundary fields without adding operators or edges. Because \loopend{} appends result rows into one output table without iteration tags (\S\ref{sec:framework-state}), body operators include $K$ in \opname{Evaluate} or \texttt{file} via \opname{Add path}; after the loop, the top-scoring row gives the best $K$.

\subsection{Control Variables and Control Ports}
\label{sec:framework-statevars}
\label{sec:framework-port}

\begin{definition}[Control variable]
\label{def:control-variable}
A \emph{control variable} is a variable that an operator exposes to its downstream operators in the same loop and whose value can change their computation logic.
\end{definition}

Whereas tuples carry schema-fixed data and $T$ is emitted via \primname{provideData()}, a control variable holds a single value configuring operator properties without changing code (e.g., data points determine \opname{K-means} centroids while $K$ sets the cluster count). Any property, including those of sources and \emph{user-defined functions} (UDFs), can hold a constant or a \texttt{\$}-prefixed reference to one variable such as \texttt{\$K} in \opname{K-means}; derived values must first be assigned to a variable. When a reference such as \texttt{\$file} on \opname{ReadFile} leaves an output schema unknown at compile time, the property retains an \emph{example value} such as \texttt{sales/sales\_jan.csv} solely for compile-time schema inference, and the engine reports a runtime error if an iteration reads a file with a different schema.

Each UDF reads control variables in Python from an engine dictionary (\texttt{self.control\_variable["K"]}) and exposes new variables to downstream operators by adding entries such as \texttt{score} in Example~\ref{ex:stopping}. To run setup logic once per iteration rather than per tuple, a UDF can define an optional \emph{arrival handler} invoked when its worker first receives a variable, such as loading a model once when \texttt{model\_path} arrives.

Every operator also has a \emph{control port} serving two needs ordinary data inputs cannot meet: supplying variables to a source without data inputs, such as \texttt{file} to \opname{ReadFile} in Example~\ref{ex:files}, and converting data tuples into control variables, such as turning a \texttt{threshold} column into \texttt{\$threshold} for \opname{Filter}. By default, the port converts all columns of the first arriving row on each edge and warns on extra rows. Column names become variable names and cells supply their values. Users may select columns or another row by its position in arrival order. The operator waits for all incoming port edges to finish before binding its properties, exposes converted variables locally and downstream in the loop, ignores equal duplicates within an iteration, and reports conflicts.

\subsection{Well-Formed Loops}
\label{sec:framework-wellformed}

Because \loopstart{} and \loopend{} sit directly on a flat DAG, \emph{well-formedness} adds graph conditions making each loop self-contained and schedulable as one unit (\S\ref{sec:scheduling}). \sys{} identifies a loop's body from depth~1 at \loopstart{}, propagating each operator's depth along directed edges in topological order (adding~1 at an inner \loopstart{}, subtracting~1 at a \loopend{}, and stopping at depth~0). The unique \loopend{} at depth~0 pairs with that \loopstart{}, and every operator reached at positive depth, including side-branch sinks, forms the loop's \emph{body}. A loop is \emph{well-formed} if there is at least one path from \loopstart{} through the body to its paired \loopend{} and the loop is \emph{sealed}: every edge entering it goes into \loopstart{}, with at most one incoming data edge after merging multiple upstream inputs if needed, and every edge leaving it comes out of \loopend{}.

Edges that \emph{bypass} a loop from before \loopstart{} to after \loopend{} are allowed, and a body branch may end at a sink with no path to \loopend{} provided another branch reaches \loopend{}; that sink still runs every iteration. Two side edges violate sealing: an outside-to-body edge bypasses \loopstart{}, which cannot control that input across iterations, and a body-to-outside edge bypasses \loopend{}, which collects results until termination (\S\ref{sec:framework-state}). A body source such as \opname{ReadFile} lies on the $\loopstart{} \leadsto \loopend{}$ path via its edge from \loopstart{}, whereas an unconnected source feeding \loopend{} lies outside and violates sealing. Across multiple loops, any two loops are disjoint or one lies entirely inside the other's body, sharing no boundary operator so each inner loop has a unique nearest enclosing loop. We assume well-formed loops below.

\section{Executing Loops}
\label{sec:state}

This section explains how \sys{} runs a loop across workers that share no memory: \S\ref{sec:framework-state} describes coordinator-driven iteration control and forward control-variable transport, and \S\ref{sec:state-code} details how boundary workers execute the four primitives and persist loop variables for fresh workers in the next iteration.

\subsection{Iteration Lifecycle and Coordination}
\label{sec:framework-state}

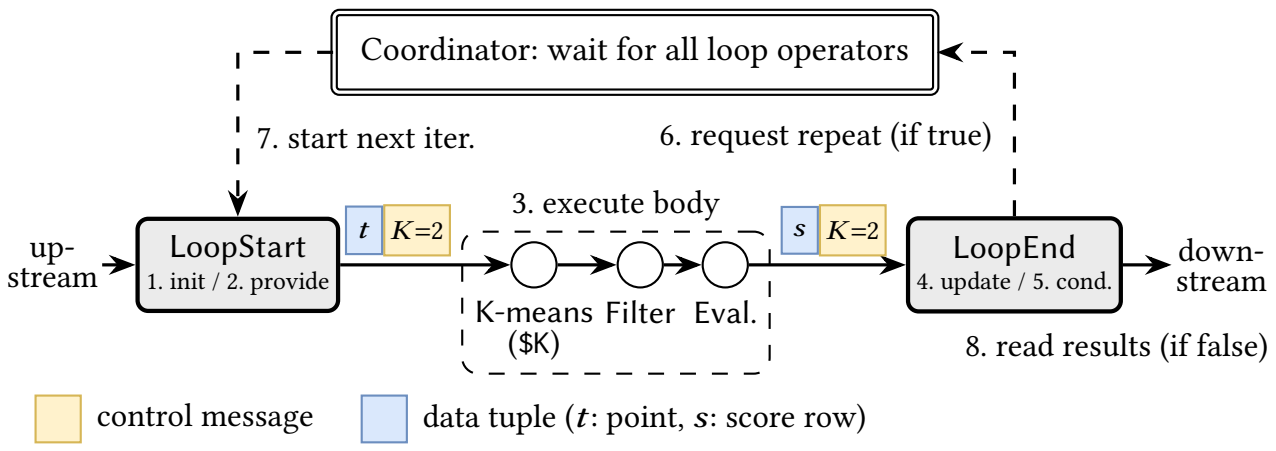
\begin{figure}[!htbp]
  \centering
  \begin{tikzpicture}[x=1pt, y=1pt,
      lbl/.style={font=\fontsize{6.2}{6.8}\selectfont, inner sep=0.6pt, align=center},
      sbox/.style={statebox, minimum height=8.8pt, inner xsep=1.2pt, font=\fontsize{5.2}{5.6}\selectfont},
      tbox/.style={tuplebox, minimum height=8.8pt, minimum width=6.8pt, inner xsep=0.9pt, font=\fontsize{5.2}{5.6}\selectfont},
      cb/.style={ctrlop, font=\fontsize{6.4}{7.0}\selectfont, inner xsep=1.6pt, minimum height=13pt, align=center}]
    \node[coord, align=center, font=\fontsize{6.4}{7.0}\selectfont] (co) at (119,40) {Coordinator: wait for all loop operators};
    \node[lbl, anchor=west] (up) at (0,0) {up-\\[-1pt]stream};
    \node[cb, anchor=west] (ls) at (25,0) {\loopstart\\[-1pt]{\fontsize{4.8}{5.2}\selectfont 1. init / 2. provide}};
    \node[op, minimum size=8.5pt] (km) at (100,0) {};
    \node[lbl, below=1.5pt of km] (kml) {\opname{K-means}\\[-1pt](\texttt{\$K})};
    \node[op, minimum size=8.5pt] (fl) at (120,0) {};
    \node[lbl, below=1.5pt of fl] (fll) {\opname{Filter}};
    \node[op, minimum size=8.5pt] (ev) at (136,0) {};
    \node[lbl, below=1.5pt of ev] (evl) {\opname{Eval.}};
    \node[cb, anchor=west] (le) at (170,0) {\loopend\\[-1pt]{\fontsize{4.8}{5.2}\selectfont 4. update / 5. cond.}};
    \node[lbl, anchor=west] (dn) at (220,0) {down-\\[-1pt]stream};
    \begin{scope}[on background layer]
      \node[subdag, fit=(km)(fl)(ev)(kml)(fll)(evl), inner xsep=1.5pt, inner ysep=1.8pt] (bodybox) {};
    \end{scope}
    \node[lbl, above=1pt of bodybox.north] {3. execute body};
    \draw[flow] (up.east) -- (ls.west);
    \draw[flow] (ls.east) -- (km.west);
    \draw[flow] (km) -- (fl);
    \draw[flow] (fl) -- (ev);
    \draw[flow] (ev.east) -- (le.west);
    \draw[flow] (le.east) -- (dn.west);
    \node[sbox] (m1s) at (78,6.5) {$K{=}2$};
    \node[tbox, left=0pt of m1s] {$t$};
    \node[sbox] (m2s) at (160,6.5) {$K{=}2$};
    \node[tbox, left=0pt of m2s] {$s$};
    \draw[flow, dashed] (le.north) |- (co.east);
    \draw[flow, dashed] (co.west) -| (ls.north);
    \node[lbl, anchor=east] at (187,24) {6. request repeat (if true)};
    \node[lbl, anchor=west] at (47,24) {7. start next iter.};
    \node[lbl, anchor=north east] at (239,-12) {8. read results (if false)};
    \node[sbox, minimum width=8.5pt, anchor=west] (lg1) at (6,-29) {};
    \node[lbl, anchor=west] (lg1t) at ([xshift=2pt]lg1.east) {control message};
    \node[tbox, minimum width=8.5pt, anchor=west] (lg2) at ([xshift=8pt]lg1t.east) {};
    \node[lbl, anchor=west] at ([xshift=2pt]lg2.east) {data tuple ($t$: point, $s$: score row)};
  \end{tikzpicture}
  \caption{First iteration of the loop in Figure~\ref{fig:loop-kmeans} across boundary workers (each with its own Python namespace) and the coordinator (nearest box on each edge arrives first).}
  \label{fig:loop-flow}
  \Description{Upstream feeds LoopStart (steps 1 init and 2 provideData), which sends yellow control message K equals 2 ahead of blue tuple t into the dashed body (step 3: K-means, Filter, Evaluate). Evaluate sends K equals 2 and score tuple s to LoopEnd (steps 4 update and 5 checkCondition), which requests the next iteration if true (step 6) from the Coordinator. The Coordinator waits for all loop operators before starting the next iteration at LoopStart (step 7) or releasing stored results to downstream if false (step 8).}
\end{figure}

Unlike a program loop that shares one memory space and jumps backward, a distributed DAG engine imposes three constraints: (i) the workflow must stay acyclic, (ii) \loopstart{}, \loopend{}, and body operators run on separate workers with no shared memory, and (iii) across iterations the engine must retain updated loop variables while discarding single-iteration variables so the next iteration does not read a stale value before the body computes its replacement. \sys{} therefore separates within-iteration execution from cross-iteration control (Figure~\ref{fig:loop-flow}).

To repeat without adding a cycle from \loopend{} to \loopstart{}, \loopend{} saves updated loop variables to storage (\S\ref{sec:state-code}) and asks the coordinator to start the next iteration, keeping the DAG acyclic and variable values off the coordinator. Because body operators run concurrently and may expose a variable after their last tuple, \loopend{} waits for all incoming tuples and control messages before running \primname{update()} and \primname{checkCondition()} (steps~4--5) and, if true, requesting a repeat (step~6). Because a well-formed body may include side-branch sinks, the coordinator waits for every loop operator to finish before starting the next iteration (step~7) or downstream operators (step~8, \S\ref{sec:scheduling-reexec}). Meanwhile, \loopend{} appends output tuples to storage and releases one table after termination, so downstream operators run once; in Example~\ref{ex:stopping}, \loopend{} waits for \opname{Evaluate}'s tuple and \texttt{score} before testing \texttt{score < 0.8 and K <= 10}.

Running primitives on boundary workers keeps large input tables from \primname{provideData()} off the coordinator and exposes body operators to the flat-DAG scheduler (\S\ref{sec:scheduling}), unlike a composite operator. Within an iteration, control variables travel forward from \loopstart{} to \loopend{} in engine control messages~\cite{texera,stateretrieval} alongside tuples: \loopstart{} emits initial variables ahead of tuples, body operators and control ports emit additional variables downstream, merge workers deduplicate copies (\S\ref{sec:state-branching}), and \loopend{} consumes the loop's own messages at exit ($K=2$ in Figure~\ref{fig:loop-flow}; \texttt{score} in Example~\ref{ex:stopping}).

To avoid reading stale values before the next iteration recomputes them, \sys{} persists only \emph{loop variables}, defined by assignments in \primname{init()} or \primname{update()}. Variables created only in \primname{provideData()}, a body operator, or a control port last one iteration unless \primname{update()} copies them into a loop variable (\S\ref{sec:state-code}); in Example~\ref{ex:stopping}, \loopend{} saves $K=3$ while discarding \texttt{score}.

\subsection{Executing the Four Primitives}
\label{sec:state-code}

Because \loopstart{} and \loopend{} run on separate workers, \sys{} assigns one worker with its own Python process to each boundary so each primitive runs once per iteration without coordination, trading boundary parallelism for simplicity. At each boundary, its two primitives share a local Python \emph{namespace}. At \loopstart{}, \primname{provideData()} reads variables set by \primname{init()}, and the engine exports only top-level assignments outside functions and classes into the outgoing control message. At \loopend{}, the worker loads \texttt{D} and received control variables rather than output rows directly before running \primname{update()} and \primname{checkCondition()}, incrementing $K=2$ to $3$ in Figure~\ref{fig:loop-flow}.

Rather than requiring every operator to implement a reset step, \sys{} starts fresh workers each iteration so run-to-completion operators such as \opname{Average} in Example~\ref{ex:files} never mix files. Because upstream operators run once before iteration~1, the engine stores $T$ beforehand and passes its storage location to \loopstart{} and \loopend{}, which read $T$ as Pandas DataFrame \texttt{D}~\cite{pandas} instead of shipping tables in control messages. When \primname{checkCondition()} returns true, \loopend{} saves updated loop variables beside $T$. The next iteration's fresh \loopstart{} runs \primname{init()} to identify declared loop variables and initialize unmodified ones, then overwrites loop variables declared in \primname{init()} or assigned in \primname{update()} with saved values while discarding body-only variables before \primname{provideData()}, restoring $K=3$ over $K=2$. Loops whose working table changes across iterations, such as the recursive and BFS tasks in \S\ref{sec:eval-cases} and \S\ref{sec:eval-agent}, serialize small intermediate state as JSON loop variables in \primname{update()} and reconstruct inputs in \primname{provideData()}, subject to JSON size limits. For nested loops, the engine stores enclosing control messages beside the inner loop's $T$ so each fresh inner \loopstart{} replays them while the inner \loopend{} consumes only inner variables (\S\ref{sec:state-nested}).

\Needspace{4\baselineskip}
\section{Handling Control Variables}
\label{sec:state-lifecycle}

Inside a loop body, operators use control variables on asynchronous workers with no shared memory or global clock. We next explain how each worker obtains consistent iteration values before using them without stalling: \S\ref{sec:state-order} begins with one loop, one worker per operator, and non-rejoining paths, and \S\ref{sec:state-branching}--\S\ref{sec:state-nested} extend this to rejoining paths, parallel workers, and nested loops.

\subsection{Binding Control Variables in Operators}
\label{sec:state-order}

Because control variables arrive at runtime on asynchronous workers, setting a referenced property at startup fails if the message arrives later, while changing it mid-iteration mixes configurations across tuples. At compile time, \sys{} leaves each variable reference such as \texttt{\textdollar{}K} on \opname{K-means} as an unresolved \emph{placeholder}. At runtime, each worker starts with an empty local variable map and records arriving control messages. When its first data tuple is ready, the worker looks up each referenced variable and fixes the property for the iteration, a step called \emph{binding}. A missing variable triggers an error rather than unbounded buffering, and a conflicting value arriving later also raises an error.

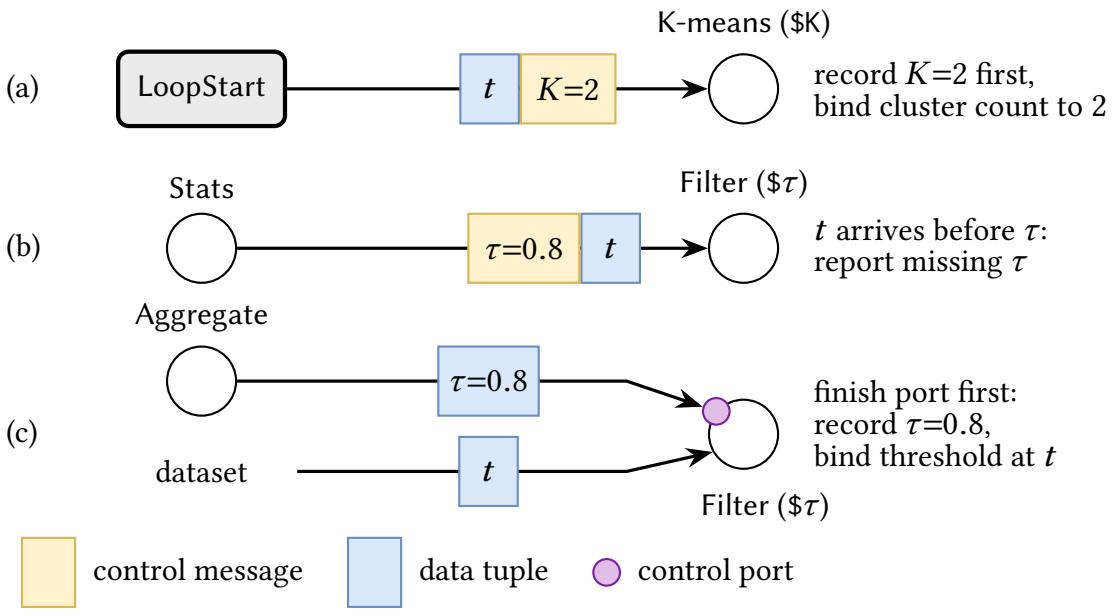
\begin{figure}[!htbp]
  \centering
  \begin{tikzpicture}[x=1pt,y=1pt,lbl/.style={font=\scriptsize,inner sep=1pt,align=center},outlbl/.style={font=\scriptsize,inner sep=1pt,align=left,anchor=west}]
    \node[lbl,anchor=west] at (0,0) {(a)};
    \node[ctrlop,font=\scriptsize,inner xsep=3.5pt,minimum height=14pt] (lsa) at (38,0) {\loopstart};
    \node[op] (kma) at (140,0) {};
    \node[lbl,above=1.5pt of kma] {\opname{K-means} (\texttt{\$K})};
    \node[statebox] (sa) at (107,0) {$K{=}2$};
    \node[tuplebox,left=0pt of sa] (ta) {$t$};
    \begin{scope}[on background layer]
      \draw[flow] (lsa.east) -- (kma.west);
    \end{scope}
    \node[outlbl] at (152,0) {record $K{=}2$ first,\\[-1pt]bind cluster count to $2$};

    \node[lbl,anchor=west] at (0,-30) {(b)};
    \node[op] (stb) at (38,-30) {};
    \node[lbl,above=1.5pt of stb] {\opname{Stats}};
    \node[op] (flb) at (140,-30) {};
    \node[lbl,above=1.5pt of flb] {\opname{Filter} (\texttt{\$}$\tau$)};
    \node[tuplebox] (tb) at (115,-30) {$t$};
    \node[statebox,left=0pt of tb] (sb) {$\tau{=}0.8$};
    \begin{scope}[on background layer]
      \draw[flow] (stb.east) -- (flb.west);
    \end{scope}
    \node[outlbl] at (152,-30) {$t$ arrives before $\tau$:\\[-1pt]report missing $\tau$};

    \node[lbl,anchor=west] at (0,-65) {(c)};
    \node[op] (aggc) at (38,-55) {};
    \node[lbl,above=1.5pt of aggc] {\opname{Aggregate}};
    \node[lbl] at (38,-72) {dataset};
    \node[op] (flc) at (140,-65) {};
    \node[cport] (cp) at (flc.140) {};
    \node[lbl,below=3pt of flc,xshift=4pt] {\opname{Filter} (\texttt{\$}$\tau$)};
    \node[tuplebox] (tc1) at (92,-55) {$\tau{=}0.8$};
    \node[tuplebox] (tc2) at (92,-72) {$t$};
    \begin{scope}[on background layer]
      \draw[flow] (aggc.east) -- (118,-55) -- (cp);
      \draw[flow] (56,-72) -- (118,-72) -- (flc.210);
    \end{scope}
    \node[outlbl] at (152,-63) {finish port first:\\[-1pt]record $\tau{=}0.8$,\\[-1pt]bind threshold at $t$};

    \node[statebox,minimum width=10pt,anchor=west] (lg1) at (4,-91) {};
    \node[lbl,anchor=west] (lg1t) at ([xshift=2pt]lg1.east) {control message};
    \node[tuplebox,minimum width=10pt,anchor=west] (lg2) at ([xshift=7pt]lg1t.east) {};
    \node[lbl,anchor=west] (lg2t) at ([xshift=2pt]lg2.east) {data tuple};
    \node[cport,anchor=west] (lg3) at ([xshift=7pt]lg2t.east) {};
    \node[lbl,anchor=west] at ([xshift=2pt]lg3.east) {control port};
  \end{tikzpicture}
  \caption{Property binding in \sys{} on (a, b) an ordinary data edge versus (c) a control port (nearest box arrives first).}
  \label{fig:edge-vs-port}
  \Description{Three rows compare arrival order for property binding in WAFFLE, with the nearest box on each edge arriving first. Row (a) sends yellow control message K equals 2 from LoopStart ahead of blue tuple t to K-means, whose worker binds its cluster count to 2. Next, row (b) sends tuple t from Stats ahead of yellow message tau equals 0.8 to Filter, whose worker reports missing tau at t. Finally, row (c) sends tuple tau equals 0.8 from Aggregate into Filter's purple control port, so the worker records tau equals 0.8 before reading data and binds its threshold at t.}
\end{figure}

On an ordinary data edge, control messages share the point-to-point FIFO channel with data tuples~\cite{texera,stateretrieval}, unlike coordinator-to-worker messages, enabling first-tuple binding without cross-worker barriers whenever the sender emits variables ahead of tuples. In Figure~\ref{fig:edge-vs-port}(a), \loopstart{} sends $K=2$ ahead of tuple $t$, so \opname{K-means} records $K=2$ first, binds its cluster count to $2$ at $t$, and fresh workers in the next iteration bind $K=3$. A body UDF sends each variable it exposes by the end of its output, and its tuples can precede that variable. In Figure~\ref{fig:edge-vs-port}(b), \opname{Stats} emits $\tau=0.8$ after its tuples, so \opname{Filter} (\texttt{\textdollar{}}$\tau$) receives $t$ first and reports missing $\tau$. Post-tuple messages remain usable outside property binding: on arrival, a worker records them for UDF reads and runs any arrival handler, and \loopend{} reads \texttt{score} after all inputs end (Example~\ref{ex:stopping}).

When a source lacks data inputs, or a variable arrives as data, trails tuples, or travels on another branch, the operator uses its control port. The worker reads every port edge to completion before accessing ordinary data, recording messages and converting one selected row per edge, then binds properties before opening a source or at its first tuple and reports any missing variable. In Example~\ref{ex:files}, \opname{ReadFile} has no ordinary data input, so its worker waits for \texttt{file} from \loopstart{} before setting its file-name property and opening the file. Similarly, in Figure~\ref{fig:edge-vs-port}(c), \opname{Aggregate} sends row $\tau=0.8$ to the control port of \opname{Filter}, whose worker converts that row first and binds \texttt{\textdollar{}}$\tau$ to $0.8$ at $t$.

\subsection{Control Variables on Splitting and Merging Paths}
\label{sec:state-branching}

Relaxing the non-rejoining assumption, a worker with multiple outgoing edges copies every control message onto each branch so downstream operators can read it. At a multi-input \emph{merge worker}, each channel is FIFO, but messages from different branches can interleave~\cite{lamport}, as in Example~\ref{ex:split-merge}.

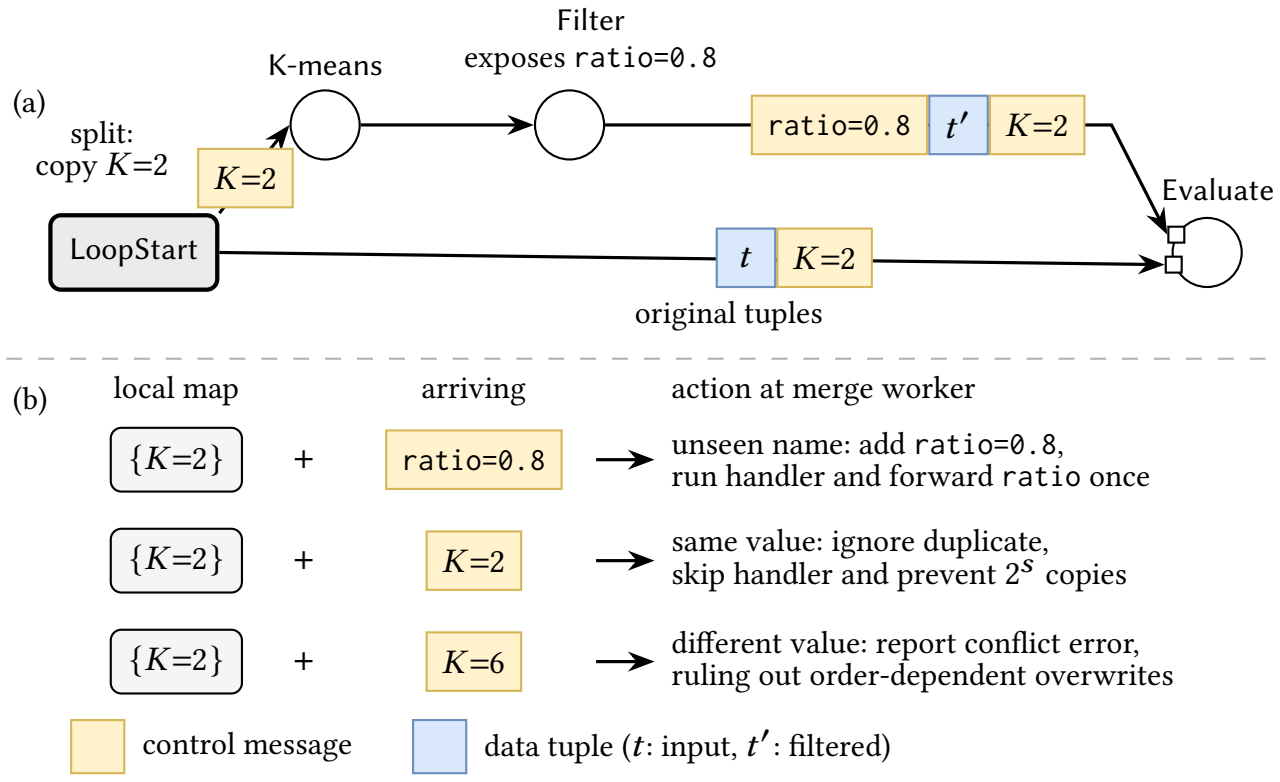
\begin{figure}[!htbp]
  \centering
  \begin{tikzpicture}[x=1pt,y=1pt,
      lbl/.style={font=\scriptsize,inner sep=1pt,align=center},
      outlbl/.style={font=\scriptsize,inner sep=1pt,align=left,anchor=west},
      mapbox/.style={draw,rounded corners=2pt,fill=black!4,font=\scriptsize,inner xsep=3pt,inner ysep=1.5pt,minimum height=12pt}]
    \node[lbl,anchor=west] at (0,24) {(a)};
    \node[ctrlop,font=\scriptsize,inner xsep=3.5pt,minimum height=14pt] (ls) at (24,-4) {\loopstart};
    \node[op] (km) at (60,20) {};
    \node[lbl,above=1.5pt of km] {\opname{K-means}};
    \node[op] (fl) at (106,20) {};
    \node[lbl,above=1.5pt of fl,xshift=4pt] {\opname{Filter}\\exposes \texttt{ratio=0.8}};
    \node[op] (ev) at (226,-4) {};
    \node[draw,fill=white,rectangle,minimum size=3pt,inner sep=0pt] (ef) at (ev.150) {};
    \node[draw,fill=white,rectangle,minimum size=3pt,inner sep=0pt] (ep) at (ev.200) {};
    \node[lbl,above=2pt of ev,xshift=2pt] {\opname{Evaluate}};
    \begin{scope}[on background layer]
      \draw[flow] (ls.north east) -- (km.west);
      \draw[flow] (km.east) -- (fl.west);
      \draw[flow] (fl.east) -- (208,20) -- (ef.west);
      \draw[flow] (ls.east) -- (ep.west);
    \end{scope}
    \node[lbl,anchor=south,align=center] at (18,8) {split:\\[-1pt]copy $K{=}2$};
    \node[statebox,minimum height=11pt] at (45,10) {$K{=}2$};
    \node[statebox,minimum height=11pt] (su) at (194,20) {$K{=}2$};
    \node[tuplebox,minimum height=11pt,left=0pt of su] (tu) {$t'$};
    \node[statebox,minimum height=11pt,left=0pt of tu] (sr) {\texttt{ratio=0.8}};
    \node[statebox,minimum height=11pt] (sl) at (154,-5) {$K{=}2$};
    \node[tuplebox,minimum height=11pt,left=0pt of sl] (tl) {$t$};
    \node[lbl] at (136,-16) {original tuples};

    \draw[dashed,black!30] (0,-24) -- (238,-24);

    \node[lbl,anchor=west] at (0,-32) {(b)};
    \node[lbl,anchor=south] at (32,-34) {local map};
    \node[lbl,anchor=south] at (88,-34) {arriving};
    \node[lbl,anchor=south west] at (124,-34) {action at merge worker};

    \node[mapbox] (m1) at (32,-43) {$\{K{=}2\}$};
    \node[lbl] at (56,-43) {$+$};
    \node[statebox,minimum height=11pt] (a1) at (88,-43) {\texttt{ratio=0.8}};
    \draw[flow] (111,-43) -- (122,-43);
    \node[outlbl] at (124,-43) {unseen name: add \texttt{ratio=0.8},\\[-1pt]run handler and forward \texttt{ratio} once};

    \node[mapbox] (m2) at (32,-62) {$\{K{=}2\}$};
    \node[lbl] at (56,-62) {$+$};
    \node[statebox,minimum height=11pt] (a2) at (88,-62) {$K{=}2$};
    \draw[flow] (111,-62) -- (122,-62);
    \node[outlbl] at (124,-62) {same value: ignore duplicate,\\[-1pt]skip handler and prevent $2^s$ copies};

    \node[mapbox] (m3) at (32,-81) {$\{K{=}2\}$};
    \node[lbl] at (56,-81) {$+$};
    \node[statebox,minimum height=11pt] (a3) at (88,-81) {$K{=}6$};
    \draw[flow] (111,-81) -- (122,-81);
    \node[outlbl] at (124,-81) {different value: report conflict error,\\[-1pt]ruling out order-dependent overwrites};

    \node[statebox,minimum width=10pt,minimum height=10pt,anchor=west] (lg1) at (12,-97) {};
    \node[lbl,anchor=west] (lg1t) at ([xshift=2pt]lg1.east) {control message};
    \node[tuplebox,minimum width=10pt,minimum height=10pt,anchor=west] (lg2) at ([xshift=10pt]lg1t.east) {};
    \node[lbl,anchor=west] at ([xshift=2pt]lg2.east) {data tuple ($t$: input, $t'$: filtered)};
  \end{tikzpicture}
  \caption{Merging in \sys{} (Example~\ref{ex:split-merge}): (a) interleaved arrivals (nearest arrives first), and (b) write-once rules.}
  \label{fig:split-merge}
  \Description{Two panels illustrate control messages on splitting and rejoining paths. Panel (a) shows LoopStart copying yellow message K equals 2 ahead of blue tuples onto two branches that meet at Evaluate. The upper branch runs K-means and Filter, sending K equals 2, kept tuples t prime, and ratio equals 0.8, while the lower edge carries K equals 2 and original tuples t. Panel (b) lists WAFFLE's three rules when a merge worker holding K equals 2 receives a message. An unseen name ratio equals 0.8 is added, runs the arrival handler once, and forwards ratio once. A matching K equals 2 duplicate is ignored without repeating the handler or creating 2 to the s copies, while a conflicting K equals 6 reports an error.}
\end{figure}

\begin{example}
\label{ex:split-merge}
In Figure~\ref{fig:split-merge}(a), extending Example~\ref{ex:kmeans}, \loopstart{} copies $K=2$ ahead of $t$ onto two branches meeting at \opname{Evaluate}: the upper runs \opname{K-means} and \opname{Filter} (exposing \texttt{ratio=0.8} after $t'$), while the lower edge carries $K=2$ ahead of $t$. Either that copy of $K=2$ or \texttt{ratio=0.8} can reach \opname{Evaluate} first.
\end{example}

Naive merging fails in Figure~\ref{fig:split-merge}(a): keeping only the first message drops \texttt{ratio=0.8}, replacing the whole map on each arrival lets a late lower-branch $K=2$ erase \texttt{ratio=0.8}, and acting on every copy repeats arrival handlers and creates $2^s$ copies across $s$ split-and-merge stages. To stay independent of arrival order without stalling branches or tracking causal histories, \sys{} makes each control variable \emph{write-once} within an iteration of its originating loop: \loopstart{} emits initial variables, body workers introduce agreeing values per name, and \primname{update()} revises loop variables for the next iteration. As Figure~\ref{fig:split-merge}(b) shows, each worker checks arrivals immediately per name while \loopend{} consumes its loop's messages, letting \opname{Evaluate} process tuples immediately while retaining $K=2$ and \texttt{ratio=0.8} and forwarding each once.

Accordingly, a body worker exposes a fresh name rather than overwriting a variable mid-iteration. Moreover, because tuples on another branch can arrive before a single-branch or post-tuple variable such as \texttt{ratio}, a merge operator whose property references such a variable connects that producer to its control port.

\subsection{Operators with Multiple Workers}
\label{sec:state-alignment}

Relaxing the single-worker assumption, all $N$ parallel workers of a body operator must share identical variable values so no partition misses $K=2$ or applies an inconsistent \texttt{\textdollar{}}$\tau$. Parallelism adds three challenges beyond single-worker merging: partitioned edges reach only one worker, unordered port rows can yield differing bindings, and parallel partitions can expose conflicting values.

Between $M$ upstream and $N$ downstream workers across up to $M \times N$ FIFO channels~\cite{amber}, each upstream worker broadcasts every control message on all outgoing channels. Because \loopstart{} emits $K$ before its tuples, whichever channel delivers a worker's first tuple also delivers $K$ beforehand, and write-once deduplication forwards each variable once rather than $M$ times, avoiding $M^s$ copies across $s$ all-to-all stages.

Partitioning a single $\tau=0.8$ port tuple starves $N-1$ workers, while independent conversion of unordered rows can bind different values. Before any worker reads ordinary data, \sys{} therefore funnels each port edge through a single conversion point that waits for all channels to end, converts one row once (by default the first arriving row, warning on extra rows), and broadcasts the variables to all $N$ workers. All workers receive one selection per run; unordered inputs can vary by index across runs, so supplying one row per edge ensures repeatability.

When parallel workers expose a variable, each broadcasts its value on all outgoing channels for write-once checks: equal values deduplicate, while differing values such as \texttt{ratio=0.75} and \texttt{0.85} conflict at \opname{Evaluate}, so workflows aggregate partitions first.

\subsection{Nested Loops}
\label{sec:state-nested}

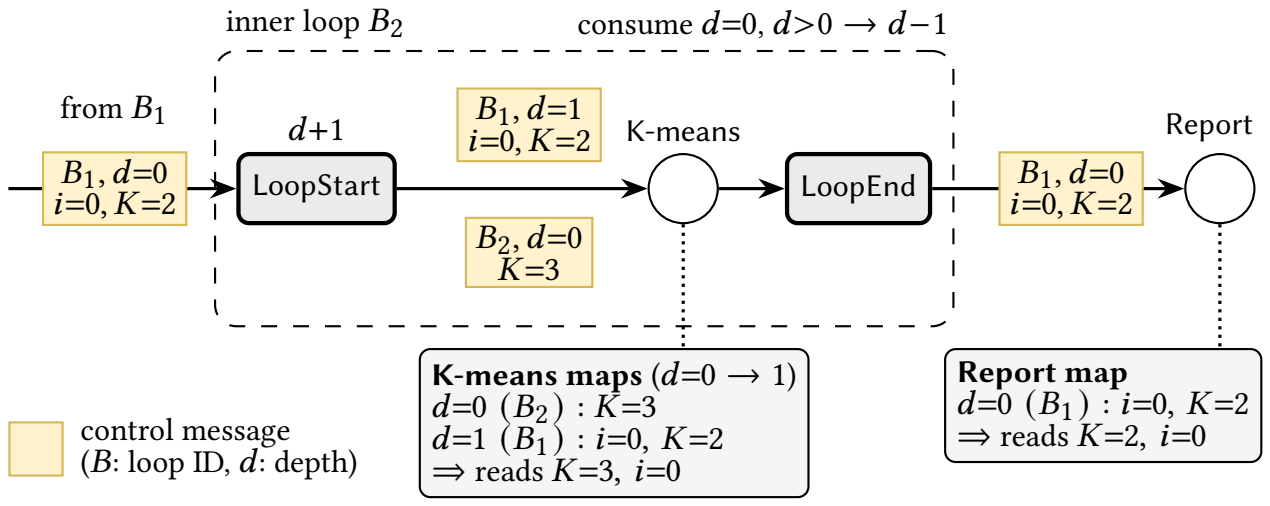
\begin{figure}[!htbp]
  \centering
  \begin{tikzpicture}[x=1pt,y=1pt,
      lbl/.style={font=\scriptsize,inner sep=1pt,align=center},
      sbox/.style={statebox,inner xsep=1.8pt,inner ysep=1.1pt,align=center},
      mapbox/.style={draw,rounded corners=2pt,fill=black!4,font=\scriptsize,inner sep=2.2pt,align=left}]
    \coordinate (in) at (0,0);
    \node[ctrlop,font=\scriptsize,inner xsep=2.5pt,minimum height=13pt] (ils) at (58,0) {\loopstart};
    \node[op] (km) at (127,0) {};
    \node[lbl,above=1pt of km] {\opname{K-means}};
    \node[ctrlop,font=\scriptsize,inner xsep=2.5pt,minimum height=13pt] (ile) at (160,0) {\loopend};
    \node[op] (rep) at (228,0) {};
    \node[lbl,above=1pt of rep,xshift=-2pt] {\opname{Report}};
    \begin{scope}[on background layer]
      \draw[flow] (in) -- (ils.west);
      \draw[flow] (ils.east) -- (km.west);
      \draw[flow] (km.east) -- (ile.west);
      \draw[flow] (ile.east) -- (rep.west);
      \node[blockbody,fit=(ils)(km)(ile),inner ysep=19pt,inner xsep=4pt] (ib) {};
    \end{scope}
    \node[lbl,anchor=south west] at ([xshift=1pt,yshift=1pt]ib.north west) {inner loop $B_2$};
    \node[lbl,anchor=south east] at ([yshift=1pt]ib.north east) {consume $d{=}0$, $d{>}0 \to d{-}1$};
    \node[lbl,anchor=south] at (20,11) {from $B_1$};
    \node[sbox] at (20,0) {$B_1,d{=}0$\\[-1pt]$i{=}0,K{=}2$};
    \node[lbl,anchor=south] at (58,8) {$d{+}1$};
    \node[sbox] at (98,12) {$B_1,d{=}1$\\[-1pt]$i{=}0,K{=}2$};
    \node[sbox] at (98,-12) {$B_2,d{=}0$\\[-1pt]$K{=}3$};
    \node[sbox] at (200,0) {$B_1,d{=}0$\\[-1pt]$i{=}0,K{=}2$};

    \node[mapbox,anchor=north] (kmap) at (114,-30) {%
      \textbf{\opname{K-means} maps} ($d{=}0 \to 1$)\\[-1pt]
      $d{=}0\;(B_2): K{=}3$\\[-1pt]
      $d{=}1\;(B_1): i{=}0,\,K{=}2$\\[-1pt]
      $\Rightarrow$ reads $K{=}3,\,i{=}0$};
    \node[mapbox,anchor=north east] (rmap) at (236,-30) {%
      \textbf{\opname{Report} map}\\[-1pt]
      $d{=}0\;(B_1): i{=}0,\,K{=}2$\\[-1pt]
      $\Rightarrow$ reads $K{=}2,\,i{=}0$};
    \draw[densely dotted,semithick] (km.south) -- (km.south |- kmap.north);
    \draw[densely dotted,semithick] (rep.south) -- (rep.south |- rmap.north);

    \node[statebox,minimum width=10pt,minimum height=10pt,anchor=west] (key) at (0,-49) {};
    \node[lbl,anchor=west,align=left] at ([xshift=2pt]key.east) {control message\\[-1pt]($B$: loop ID, $d$: depth)};
  \end{tikzpicture}
  \caption{Message tags, depth changes, and per-loop maps in \sys{} with outer loop $B_1$ enclosing inner loop $B_2$.}
  \label{fig:nested-blocks}
  \Description{An incoming edge from outer loop B1 carries a yellow message tagged B1 and depth 0 with i equals 0 and K equals 2 into the inner LoopStart of loop B2. Inside B2, the inner LoopStart increments depth to 1 on B1 and emits B2 at depth 0 carrying K equals 3. Dotted lines connect K-means and Report to the per-loop maps below. At K-means, B2 at depth 0 holds K equals 3 while B1 at depth 1 holds i equals 0 and K equals 2, yielding K equals 3 and i equals 0. At exit, the inner LoopEnd consumes B2 messages and decrements B1 back to depth 0, so the Report worker reads K equals 2 and i equals 0.}
\end{figure}

Relaxing the single-loop assumption, an inner loop may lie inside an outer loop's body, such as testing $K$ (Example~\ref{ex:kmeans}) per file (Example~\ref{ex:files}). Nested loops follow \emph{lexical scoping}: inner operators read enclosing variables unless shadowed by a same-named inner variable, and outer bindings remain intact after exit. A single untagged map fails on three issues: same-named variables trigger false conflicts, inner \loopend{} must consume inner variables while forwarding outer ones, and replayed outer messages exit inner \loopend{} repeatedly (Figure~\ref{fig:nested-blocks}).

\phantomsection\label{sec:state-message}\sys{} tags each control message with its originating \emph{loop ID} $B$ and \emph{depth} $d$, counting loops inside $B$ that enclose the current edge, and each worker keeps one write-once map per loop ID. Operators know their innermost loop ID at compile time, so variables exposed or converted there enter and travel at $d=0$. Lookups search from $d=0$ outward for the first match. If an inner variable shadows an outer one already bound to a property, \sys{} reports an error. The control port can deliver the inner value before binding. An inner \loopstart{} increments $d$ on incoming outer messages and emits inner variables at $d=0$. Its paired \loopend{} reads from $d=0$ outward, updates only its own loop variables, consumes $d=0$ messages, and decrements $d$ on $d>0$ messages before forwarding. Because replayed outer messages carry the outer ID at the same depth after exit, downstream workers deduplicate them and forward each variable once. In Figure~\ref{fig:nested-blocks}, outer loop $B_1$ sends $i=0, K=2$ into inner loop $B_2$, which emits $K=3$ ($d=0$); \opname{K-means} reads $K=3$ ($d=0$) and $i=0$ ($d=1$), while \opname{Report} reads $K=2$ from $B_1$ ($d=0$).

\makeatletter\@secpenalty=0\makeatother
\section{Scheduling Loops}\makeatletter\@secpenalty=-300\makeatother
\label{sec:scheduling}

We next address how \sys{} schedules loops across execution modes: storing messages, finishing side branches, and repeating loops in materialized execution (\S\ref{sec:scheduling-reexec}), and enforcing forced materialization rules with hierarchical plan search in pipelined execution (\S\ref{sec:scheduling-xy}).

\Needspace{4\baselineskip}
\subsection{Materialized Execution of Loops}
\label{sec:scheduling-reexec}\label{sec:scheduling-background}

Under \emph{materialized execution}, each worker writes its output to storage and exits before its consumer starts, so repeating a loop requires preserving control messages across writer exits, waiting for side branches, and rerunning only the loop.

To preserve messages after writer exit without altering fixed tuple schemas (appending variables as columns would break downstream schemas), \sys{} writes messages and tuples to separate tables per edge; on startup, the reader replays the message table in write order before reading tuples. In Figure~\ref{fig:edge-vs-port}(b), replay therefore delivers the threshold before the first tuple and lets \opname{Filter} bind, whereas live streaming delivers the tuple first and binding fails. Connecting the producer to the control port declares the dependency and ensures delivery before binding in both modes.

Because a well-formed body may contain side-branch sinks or nested loops, acting right after \loopend{} checks its condition could skip a side write or start downstream operators early. \sys{} enforces a \emph{completion barrier}, recording \loopend{}'s decision and waiting for all body operators, including \opname{Evaluate} and any side sink.

Rather than replanning outside operators, \sys{} reuses the loop's topological order and restarts at \loopstart{} at the barrier, repeating only the inner loop when nested. Each iteration allocates fresh tables, restores saved variables, accumulates \loopend{} rows, and resets inner \loopend{} per outer run.

\Needspace{4\baselineskip}
\subsection{Pipelined Execution of Loops}
\label{sec:scheduling-xy}\label{sec:scheduling-equiv}

Writing and rereading every table adds storage I/O and delays downstream work. \emph{Pipelined execution} runs connected operators concurrently and streams tuples as produced~\cite{volcano,graefe}: in Example~\ref{ex:files}, \opname{Average} updates its sum and count as \opname{ReadFile} emits rows instead of waiting for a full table write and read, cutting intermediate I/O and yielding earlier results~\cite{mronline}. Extending pipelining to loops must finish control ports before ordinary data and isolate repeated iterations from outside operators, so \sys{} extends Pasta~\cite{pasta} by materializing port and boundary edges.

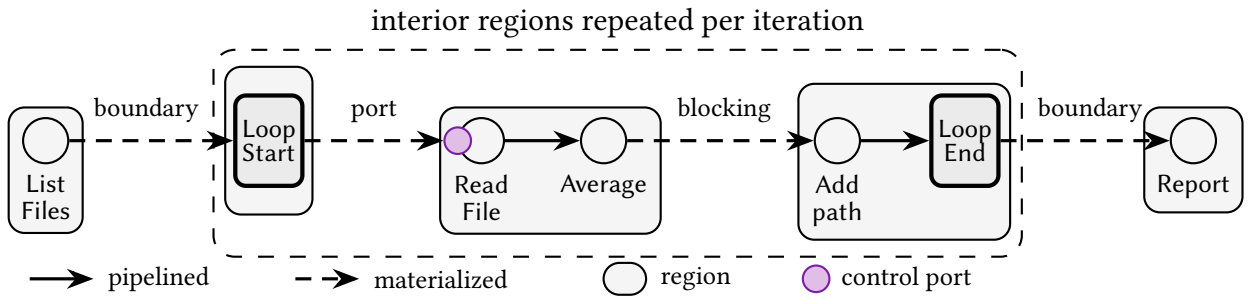
\begin{figure}[!htbp]
  \centering
  \begin{tikzpicture}[x=1pt, y=1pt,
      wop/.style={op, minimum size=8.5pt, inner sep=0pt, font=\scriptsize},
      cb/.style={ctrlop, font=\tiny\sffamily, inner xsep=1.2pt, inner ysep=1pt, align=center},
      reg/.style={draw, rounded corners=3pt, fill=black!4, inner sep=2.5pt},
      mat/.style={flow, densely dashed},
      lbl/.style={font=\scriptsize, inner sep=1pt, align=center},
      elbl/.style={font=\tiny, inner sep=0.6pt, align=center}]
    \node[wop] (lf) at (9,0) {};
    \node[elbl, name=lfl, below=1.2pt of lf] {\opname{List}\\[-1pt]\opname{Files}};
    \node[cb] (lsb) at (51,0) {Loop\\[-1.5pt]Start};
    \node[wop] (rf) at (91,0) {};
    \node[cport] (rfp) at (rf.west) {};
    \node[elbl, name=rfl, below=1.2pt of rf] {\opname{Read}\\[-1pt]\opname{File}};
    \node[wop] (av) at (114,0) {};
    \node[elbl, name=avl, below=1.2pt of av] {\opname{Average}};
    \node[wop] (ap) at (158,0) {};
    \node[elbl, name=apl, below=1.2pt of ap] {\opname{Add}\\[-1pt]\opname{path}};
    \node[cb] (leb) at (182,0) {Loop\\[-1.5pt]End};
    \node[wop] (rp) at (225,0) {};
    \node[elbl, name=rpl, below=1.2pt of rp] {\opname{Report}};
    \begin{scope}[on background layer]
      \node[reg, fit=(lf)(lfl), inner xsep=1.5pt, inner ysep=1.8pt] (ru) {};
      \node[reg, fit=(lsb), inner xsep=1.5pt, inner ysep=5pt] (ri1) {};
      \node[reg, fit=(rf)(rfl)(av)(avl), inner xsep=1.8pt, inner ysep=1.8pt] (ri2) {};
      \node[reg, fit=(ap)(apl)(leb), inner xsep=1.8pt, inner ysep=1.8pt] (ri3) {};
      \node[reg, fit=(rp)(rpl), inner xsep=1.5pt, inner ysep=1.8pt] (rd) {};
      \node[blockbody, fit=(ri1)(ri2)(ri3), inner xsep=2pt, inner ysep=3pt] (lbox) {};
    \end{scope}
    \node[lbl, anchor=south] at ([yshift=1pt]lbox.north) {interior regions repeated per iteration};
    \draw[mat] (lf.east) -- node[elbl, pos=0.47, above=2.5pt] {boundary} (lsb.west);
    \draw[mat] (lsb.east) -- node[elbl, pos=0.50, above=2.5pt] {port} (rfp.west);
    \draw[flow] (rf.east) -- (av.west);
    \draw[mat] (av.east) -- node[elbl, pos=0.52, above=2.5pt] {blocking} (ap.west);
    \draw[flow] (ap.east) -- (leb.west);
    \draw[mat] (leb.east) -- node[elbl, pos=0.53, above=2.5pt] {boundary} (rp.west);

    \draw[flow] (6,-26) -- (18,-26);
    \node[elbl, anchor=west] at (20,-26) {pipelined};
    \draw[mat] (56,-26) -- (68,-26);
    \node[elbl, anchor=west] at (70,-26) {materialized};
    \node[reg, minimum width=8pt, minimum height=6pt, inner sep=0pt] (lgr) at (118,-26) {};
    \node[elbl, anchor=west] at (124,-26) {region};
    \node[cport] (lgp) at (154,-26) {};
    \node[elbl, anchor=west] at (158,-26) {control port};
  \end{tikzpicture}
  \caption{Forced materialization in \sys{} on Example~\ref{ex:files}: materializing boundary, control-port, and blocking edges isolates interior loop regions from outside regions while pipelining remaining interior edges.}
  \label{fig:pipelined-regions}
  \Description{Workflow for Example 2.2 from ListFiles through LoopStart, ReadFile with its purple control port, Average, Add path, and LoopEnd to Report. Materializing boundary edges, the control-port edge, and Average's blocking edge isolates three interior regions inside the dashed loop boundary while pipelining ReadFile to Average and Add path to LoopEnd.}
\end{figure}

\begin{figure}[!htbp]
  \centering
  \begin{tikzpicture}[x=1pt, y=1pt,
      wop/.style={op, minimum size=8.5pt, inner sep=0pt},
      opl/.style={font=\fontsize{6.2}{6.7}\selectfont\sffamily, inner sep=0.8pt, align=center},
      cb/.style={ctrlop, font=\fontsize{6.2}{6.7}\selectfont, inner xsep=1.5pt, minimum height=11.5pt},
      mat/.style={flow, densely dashed},
      sbox/.style={draw, dashed, rounded corners=3pt, inner sep=2pt},
      sl/.style={font=\scriptsize, inner sep=1pt, anchor=south west},
      ml/.style={font=\tiny, inner sep=0.5pt}]
    \node[wop] (xd) at (11,0) {};
    \node[opl, name=xdl, above=1.2pt of xd] {Data};
    \node[wop] (xc) at (33,0) {};
    \node[opl, name=xcl, above=1.2pt of xc] {Clean};
    \node[cb] (xls) at (69,0) {\loopstart};
    \node[wop] (xkm) at (100,10) {};
    \node[opl, name=xkml, above=1pt of xkm, xshift=-5pt] {K-means};
    \node[wop] (xfl) at (136,10) {};
    \node[opl, name=xfll, above=1pt of xfl] {Filter};
    \node[wop] (xev) at (136,-8) {};
    \node[opl, name=xevl, below=1pt of xev, xshift=-8pt] {Evaluate};
    \node[cb] (xle) at (170,0) {\loopend};
    \node[wop] (xfm) at (203,0) {};
    \node[opl, name=xfml, above=1.2pt of xfm, xshift=-1.5pt] {Format};
    \node[wop] (xrp) at (227,0) {};
    \node[opl, name=xrpl, above=1.2pt of xrp, xshift=1pt] {Report};
    \draw[flow] (xd.east) -- (xc.west);
    \draw[mat] (xc.east) -- node[ml, pos=0.45, above=1.5pt] {mat.} (xls.west);
    \draw[flow] (xls.north east) -- (xkm.west);
    \draw[mat] (xkm.east) -- node[ml, above=1.2pt] {blocking} (xfl.west);
    \draw[flow] (xfl.south) -- (xev.north);
    \draw[flow] (xls.south east) -- (xev.west);
    \draw[mat] (xev.east) -- node[ml, pos=0.62, below=2.8pt] {blocking} (xle.south west);
    \draw[mat] (xle.east) -- node[ml, pos=0.52, above=1.5pt] {mat.} (xfm.west);
    \draw[flow] (xfm.east) -- (xrp.west);
    \draw[flow] (xc.south) -- (33,-24) -- node[ml, name=xbyp, below=0.8pt] {bypass} (203,-24) -- (xfm.south);
    \begin{scope}[on background layer]
      \node[sbox, fit=(xdl)(xd)(xrpl)(xrp)(xkml)(xbyp), inner xsep=1.5pt, inner ysep=1.5pt] (xbox) {};
    \end{scope}
    \node[sl] at ([xshift=1pt, yshift=1pt]xbox.north west) {X: one flat search ($m_1{+}m_2{=}6$ selectable edges)};

    \node[cb] (yls) at (69,-68) {\loopstart};
    \node[wop] (ykm) at (100,-58) {};
    \node[opl, name=ykml, above=1pt of ykm, xshift=-5pt] {K-means};
    \node[wop] (yfl) at (136,-58) {};
    \node[opl, name=yfll, above=1pt of yfl] {Filter};
    \node[wop] (yev) at (136,-76) {};
    \node[opl, name=yevl, below=1pt of yev, xshift=-8pt] {Evaluate};
    \node[cb] (yle) at (170,-68) {\loopend};
    \draw[flow] (yls.north east) -- (ykm.west);
    \draw[mat] (ykm.east) -- node[ml, above=1.2pt] {blocking} (yfl.west);
    \draw[flow] (yfl.south) -- (yev.north);
    \draw[flow] (yls.south east) -- (yev.west);
    \draw[mat] (yev.east) -- node[ml, pos=0.62, below=2.8pt] {blocking} (yle.south west);
    \begin{scope}[on background layer]
      \node[sbox, fit=(yls)(yle)(ykml)(yevl), inner xsep=3.5pt, inner ysep=1.5pt] (ybox1) {};
    \end{scope}
    \node[sl] at ([xshift=1pt, yshift=1pt]ybox1.north west) {Y, search 1: loop alone ($m_1{=}3$ selectable)};

    \node[wop] (zd) at (11,-118) {};
    \node[opl, name=zdl, above=1.2pt of zd] {Data};
    \node[wop] (zc) at (33,-118) {};
    \node[opl, name=zcl, above=1.2pt of zc] {Clean};
    \node[cb, minimum width=94pt] (zb) at (119,-118) {collapsed loop $B$};
    \node[wop] (zfm) at (203,-118) {};
    \node[opl, name=zfml, above=1.2pt of zfm, xshift=-1.5pt] {Format};
    \node[wop] (zrp) at (227,-118) {};
    \node[opl, name=zrpl, above=1.2pt of zrp, xshift=1pt] {Report};
    \draw[flow] (zd.east) -- (zc.west);
    \draw[mat] (zc.east) -- node[ml, above=1.5pt] {mat.} (zb.west);
    \draw[mat] (zb.east) -- node[ml, above=1.5pt] {mat.} (zfm.west);
    \draw[flow] (zfm.east) -- (zrp.west);
    \draw[flow] (zc.south) -- (33,-129) -- node[ml, name=zbyp, below=0.8pt] {bypass} (203,-129) -- (zfm.south);
    \begin{scope}[on background layer]
      \node[sbox, fit=(zdl)(zd)(zrpl)(zrp)(zbyp), inner xsep=1.5pt, inner ysep=1.5pt] (ybox2) {};
    \end{scope}
    \node[sl] at ([xshift=1pt, yshift=1pt]ybox2.north west) {Y, search 2: outer workflow ($m_2{=}3$ selectable)};

    \draw[flow] (6,-144) -- (20,-144);
    \node[ml, anchor=west] at (23,-144) {selectable edge};
    \draw[mat] (96,-144) -- (110,-144);
    \node[ml, anchor=west] at (113,-144) {forced materialized (mat.)};
  \end{tikzpicture}
  \caption{Plan search in \sys{}: flat search (X) considers six selectable edges together, whereas hierarchical search (Y) considers three inside the loop and three outside. Dashed edges are materialized in both searches.}
  \label{fig:xy}
  \Description{Three dashed boxes compare flat search X and hierarchical search Y on a workflow with upstream Data to Clean, the diamond-shaped K-means/Filter/Evaluate loop, downstream Format to Report, and a bypass edge from Clean to Format. Approach X searches all six selectable solid edges together, while dashed edges mark the two loop-boundary edges and edges leaving the assumed blocking outputs of K-means and Evaluate. Approach Y searches the loop alone with three selectable edges and the collapsed outer workflow with three selectable edges, then flattens the two plans for the coordinator.}
\end{figure}
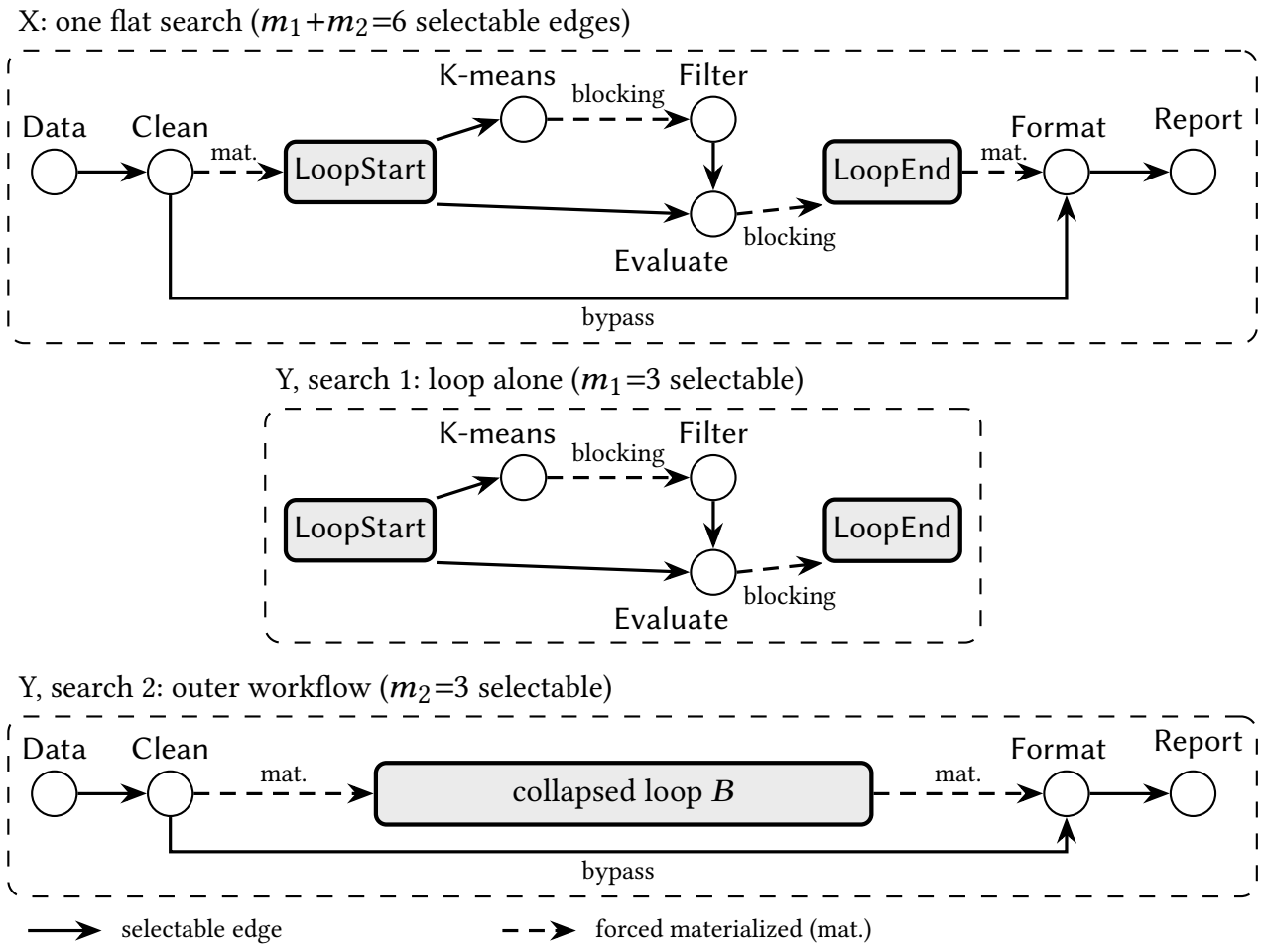

\sys{} adopts Pasta's \emph{region plan}~\cite{dalvi,pasta}, marking each edge pipelined or materialized to avoid deadlock cycles between concurrent groups. Undirected connected components of pipelined edges form concurrent \emph{regions}, and each materialized edge adds a directed dependency in the \emph{region graph} so its upstream region finishes first. A plan is \emph{schedulable} if and only if its region graph is acyclic, and Pasta finds a minimum-cost schedulable plan while materializing every edge leaving a \emph{blocking output port}, which consumes all input before emitting tuples (such as \opname{Average} in Figure~\ref{fig:pipelined-regions} or \opname{K-means} and \opname{Evaluate} in Figure~\ref{fig:xy}). Even one materialized edge in a diamond can cause a cycle: in Figure~\ref{fig:xy}'s diamond (\loopstart{}, \opname{K-means}, \opname{Filter}, \opname{Evaluate}), \opname{K-means} $\to$ \opname{Filter} is blocking, so pipelining the other three diamond edges collapses all four into one region $R_1$ with a self-loop $R_1 \to R_1$, whereas also materializing \loopstart{} $\to$ \opname{Evaluate} yields acyclic regions $R_1 = \{\loopstart{}, \opname{K-means}\} \to R_2 = \{\opname{Filter}, \opname{Evaluate}\}$.

First, to enforce the startup wait on a control port without stalling a region mid-execution, \sys{} materializes every control-port edge so its producer finishes in an earlier region, reusing Pasta unchanged while ordinary edges pipeline, as on \opname{ReadFile} $\to$ \opname{Average} in Figure~\ref{fig:pipelined-regions}. Second, to avoid tying fresh \loopstart{} workers to a finished upstream worker or holding downstream consumers open across iterations, \sys{} materializes every edge entering \loopstart{} or leaving \loopend{}. By well-formedness, every region then lies strictly inside or outside the loop (Figure~\ref{fig:pipelined-regions}): interior regions stream variables on FIFO channels while materialized interior edges replay message tables, and the completion barrier waits for all interior regions before repeating or advancing.

\boldstart{Flat search (X).} Once control-port, blocking, and boundary edges are materialized, searching the remaining \emph{selectable} edges doubles candidates per edge before pruning. Both search methods enforce the same forced materialized edges. The baseline, \emph{flat search (X)}, runs Pasta once on the full DAG to produce a flat plan $P$ (Figure~\ref{fig:xy}, top), exploring up to $2^{m_1+m_2}$ combinations across loop boundaries.

\boldstart{Hierarchical search (Y).} Materialized boundaries let \sys{} search each loop and the outer DAG separately (Figure~\ref{fig:xy}). \sys{}'s \emph{hierarchical search (Y)} runs Pasta bottom-up on an innermost well-formed loop alone for $P_b$ (middle), then collapses it into one operator $B$ with materialized boundaries to plan $P_r$ (bottom). Working innermost first, a \emph{flattener} replaces each $B$ with $P_b$ to form $P$, splitting Figure~\ref{fig:xy}'s six selectable edges into $m_1=3$ inside and $m_2=3$ outside ($2^3+2^3=16$ versus $2^6=64$). We next establish when hierarchical search preserves the schedulable plans and minimum estimated cost of flat search.

Hierarchical search is safe only if it \emph{admits} the same schedulable plans as flat search: admitting invalid plans deadlocks, while rejecting valid ones misses optima. Separate checks fail on ill-formed sub-DAGs: unsealed side edges let a region cross the loop into a missed cycle, while omitting a $\loopstart \leadsto \loopend$ path lets Y reject a valid plan when Figure~\ref{fig:xy}'s bypass merges \opname{Clean} ($u$) and \opname{Format} ($w$) into region $R$, turning $u \to \loopstart$ and $\loopend \to w$ into a false cycle $R \to B \to R$ in $P_r$ although, writing $R(v)$ for $v$'s region, $R(\loopstart)$ and $R(\loopend)$ never connect. In a well-formed loop, sealing isolates regions and $\loopstart \leadsto \loopend$ expands any cycle through $B$ into $P$ (Theorem~\ref{thm:xy}).

\begin{theorem}\label{thm:xy} For a workflow with disjoint or properly nested well-formed loops, flat search (X) and hierarchical search (Y) admit the exact same set of schedulable region plans.
\end{theorem}

\begin{proof}[Proof sketch] For one well-formed loop, materialized boundaries $u \to \loopstart$ and $\loopend \to w$ pair each flat plan $P$ bijectively with $(P_b, P_r)$. Sealing isolates interior and exterior regions, so any cycle in $P_b$ or outside $B$ in $P_r$ lies in $P$, while a cycle through $B$ expands in $P$ via the region walk induced by $\loopstart \leadsto \loopend$ (even if $R(\loopstart) = R(\loopend)$, both boundary edges remain). Conversely, contracting each interior segment of a crossing cycle in $P$ to $B$ yields a cycle in $P_r$. Induction on loop count covers disjoint and nested loops, as collapsing an innermost loop preserves acyclicity and well-formedness.\end{proof}

\begingroup
\setlength{\emergencystretch}{1em}
Beyond preserving schedulable plans, under Pasta's static additive cost model~\cite{pasta}, which sums independent per-region and materialized-edge costs across the DAG, Y also attains X's minimum estimated cost. For this cost comparison, assume that every candidate plan completes the same finite number of iterations $N \ge 1$ on the given input. With $C_b(P_b)$ as one iteration's cost and $C_r(P_r)$ as outer cost with $B$ at zero, total cost up to fixed boundary costs is $C_r(P_r) + N C_b(P_b)$. Scaling by $N \ge 1$ preserves loop-plan order, so minimizing $C_r$ and $C_b$ independently matches X at $N=1$ and minimizes $C_r + N C_b$ without knowing $N$; coupled costs such as cross-boundary caching require flat search.
\par\endgroup

\section{Experiments}
\label{sec:eval}

We evaluate which loops \sys{} can express (\S\ref{sec:eval-cases}), loop construction by analysts (\S\ref{sec:eval-users}) and LLM agents (\S\ref{sec:eval-agent}), control-variable merging and parallel binding (\S\ref{sec:eval-control-messages}), materialized loop overhead (\S\ref{sec:eval-exec}), and hierarchical plan search scalability (\S\ref{sec:eval-states}).

\makeatletter\@secpenalty=0\makeatother\subsection{Experimental Setup}\makeatletter\@secpenalty=-300\makeatother
\label{sec:eval-setup}

\boldstart{Datasets and workflows.} We use published workflows to examine existing loop designs and generated graphs to vary branch structure, input size, and loop policy (Table~\ref{tab:eval-workloads}). The workloads combine ten published System-A workflows manually translated into Python UDF bodies with long ranges capped at five iterations, twelve loop-control tasks covering six $k$-means policies on precomputed score tables from 16-point runs, \textsf{6K-Set}~\cite{pasta}, 7,303 single-loop items from System-A's public catalog, Zachary's karate club graph~\cite{zachary1977}, branching DAGs adapted from~\cite{stateretrieval}, and three synthetic suites: all 16,104 split-and-rejoin topologies over 1--4 stages of 11 branch-length pairs, 2D Gaussian clustering datasets of 200 to 20,000 tuples, and parameterized branching or filter-chain planning graphs of 12 to 52 operators. Each subsection details its protocol.

\begin{table}[!htbp]
  \centering
  \caption{Workload suites used in the evaluation.}
  \label{tab:eval-workloads}
  \scriptsize
  \setlength{\tabcolsep}{3.0pt}
  \renewcommand{\arraystretch}{1.05}
  \begin{tabular*}{\columnwidth}{@{\extracolsep{\fill}}lrl@{}}
    \toprule
    \textbf{Workload} & \textbf{Workflow \#} & \textbf{Purpose} \\
    \midrule
    Clustering workflows & 2 & Configure and revise a loop in each tool \\
    Execution strategies & 2 & Time a loop and explicit copies \\
    Agent tasks & 7 & Build six numeric loops and one graph traversal \\
    Control delivery & 8 & Check seven branching workflows and one parallel filter \\
    Published loops & 10 & Match the reference output of each loop \\
    Policy workflows & 24 & Implement six policies in four systems \\
    Planning graphs & 8 & Vary branch count and filter-chain length \\
    Archived plans & 6,191 & Measure how often paths rejoin in \textsf{6K-Set}~\cite{pasta} \\
    Public catalog & 7,303 & Measure how often paths rejoin in System-A loops \\
    Generated graphs & 16,104 & Check outputs across distinct split-and-rejoin topologies \\
    \bottomrule
  \end{tabular*}
\end{table}

\boldstart{Comparison systems and baselines.} For expressiveness, we compared \sys{} against three visual workflow systems from Table~\ref{tab:loop-comparison}, denoted System-A (a desktop data-analytics platform with specialized loop-start and loop-end nodes driven by flow variables), System-B (a visual automation tool using item batching and conditional \opname{If} feedback edges), and System-C (a data-mining platform with loop containers controlled via macros), with System-A also serving as the baseline for the user study. To isolate \sys{}'s runtime and planning mechanisms, we also evaluated three internal baselines: \emph{WAFFLE-ID} (which ignores repeat deliveries of the same message ID and replaces its variable map on each new ID, \S\ref{sec:eval-control-messages}), \emph{Static Unrolling} (running $N$ explicit body copies, \S\ref{sec:eval-exec}), and \emph{Flat Search (X)} (planning the full DAG jointly, \S\ref{sec:eval-states}).

\boldstart{Implementation and hardware.} We implemented \sys{} in \sysname{}~\cite{texera}, an open-source distributed workflow system built on the Amber actor-based dataflow engine~\cite{amber}. We chose \sysname{} because it combines a visual drag-and-drop DAG canvas and Python UDFs~\cite{udon} with an in-engine control-message channel between the coordinator and workers, allowing us to realize programmable boundaries, control-variable propagation, and Pasta plan search~\cite{pasta} in one engine. All automated benchmarks used one Windows~11 workstation (16-core AMD Ryzen~9 9950X, 192\,GiB RAM, Java~17, Python~3.12, scikit-learn~1.7~\cite{scikit}). Even the 32-worker runs stayed on that machine, so the evaluation did not test cross-machine message ordering.

\subsection{Loop Expressiveness}
\label{sec:eval-cases}
\label{sec:eval-size}

\boldstart{Evaluation methodology.} Existing visual workflow systems split iteration across specialized catalogs (Table~\ref{tab:loop-comparison}), so rule changes can require another loop construct or extra nodes. We evaluate whether \sys{}'s single \loopstart{}/\loopend{} pair reproduces published loop outputs and expresses policy changes using only loop operators via three checks. First, we checked row-for-row equivalence across the ten translated System-A workflows spanning chunk, group, counting, parameter-row, condition, interval, collection, and recursive loops whose intermediate tables change size across iterations. Second, we evaluated twelve tasks across four categories of three: input selection (3-row chunk, class group, parameter row), next-$K$ update (sequential, adaptive doubling, Python selector), stopping rule (target score, diminishing gain, Python stop), and result collection (row append, variable recording, stopping row), measuring loop-operator coverage and total operators across six $k$-means policies on precomputed score tables (\opname{CSV File Scan} $\to$ \loopstart{} $\to$ \loopend{} in \sys{}). Third, we compared graph size against Static Unrolling through 131,072 candidates and checked 16,104 generated DAGs across parameter-search, data-dependent-stopping, and grouped-aggregation families against an oracle in 48,312 in-process runs on three fixtures. Amber's coordinator and workers also ran eight selected graphs on one fixture using materialized edges.

\begin{figure}[!htbp]
  \centering
  \includegraphics[width=\columnwidth]{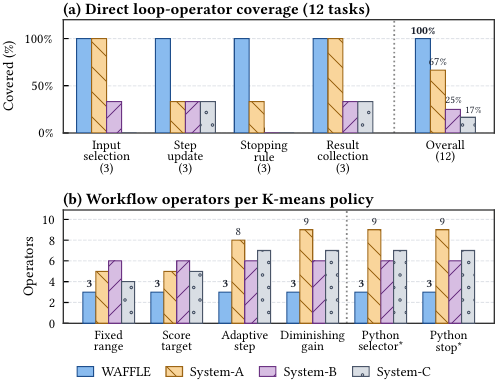}
  \caption{Loop expressiveness across \sys{} and System-A through System-C ($^{*}$System-A through System-C translate supplied Python policies into native nodes).}
  \label{fig:eval-expressiveness}
  \Description{Two-panel bar chart comparing WAFFLE with System-A, System-B, and System-C. Panel (a) shows direct loop-operator coverage across 12 tasks: WAFFLE covers 100\% (12/12), System-A 67\% (8/12), System-B 25\% (3/12), and System-C 17\% (2/12). Panel (b) shows total operators in runnable k-means loop workflows across six policies: WAFFLE stays constant at 3 operators across all six policies, whereas System-A rises from 5 to 8 and 9 operators, System-B stays at 6, and System-C rises from 4 to 7.}
\end{figure}

\boldstart{Coverage, compactness, and oracle equivalence.} On the published benchmarks, \sys{}'s single \loopstart{}/\loopend{} pair expressed all ten System-A loops without changing constructs, and \sys{}, System-B, and System-C reproduced all 292 reference rows identically. On adaptive policies, Figure~\ref{fig:eval-expressiveness}(a) shows that loop operators alone covered 100\% of tasks (12 of 12) in \sys{}, compared with 67\% in System-A, 25\% in System-B, and 17\% in System-C; excluding the two supplied-Python tasks, direct coverage remained 10 of 10 in \sys{} versus 8, 3, and 2 in System-A, System-B, and System-C. Figure~\ref{fig:eval-expressiveness}(b) illustrates the effect on workflow complexity: \sys{} ran all six $k$-means policies on a constant 3-operator score-table graph, whereas adaptive doubling or diminishing-gain stopping forced System-A to expand from 5 to 8--9 operators (adding formula and row-filter nodes) and System-C from 4 to 7 (adding macro and filter nodes), while \sys{} changed only boundary fields. Two boundary caveats surfaced: System-B and System-C document batch-size options implemented upstream in our tested workflows, and outside the 12-task count, column-append collection required a post-loop pivot in \sys{}, System-B, and System-C rather than System-A's dedicated loop end. For the 5-operator clustering loop, graph size stayed constant at 5 operators and 4 edges through 131,072 candidates, whereas Static Unrolling grew linearly and cannot express data-dependent stopping. All 48,312 in-process runs and all 26 rows from eight native runs matched the oracle.

\subsection{User Study with Analysts}
\label{sec:eval-users}

We evaluated how readily analysts could configure a clustering loop and revise its stopping rule in \sys{} and System-A.

\boldstart{Study protocol.} Ten participants from our lab performed both tasks in \sys{} and in System-A, whose loop nodes support both tasks. Each participant ran System-A locally and \sys{} in a browser, starting in both tools from an equivalent working single-iteration clustering workflow ($K=2$). Participants had five minutes per task first to configure a fixed $K=2,3,4$ range and report the best $K$ (Task~1), and then to add an early-stopping score threshold while retaining the terminal row (Task~2). To prevent memorizing answers across tools, each participant saw a different dataset and target score in their second tool, with both datasets balanced across both tools. Seven participants started with System-A and three with \sys{}, and prior experience with either tool was not recorded. We measured self-reported independent completion (finishing within five minutes without extra help or a fallback workflow), elapsed task time, post-study ease ratings on a 1--7 scale, and overall preference.

\begin{figure}[!htbp]
  \centering
  \includegraphics[width=\columnwidth]{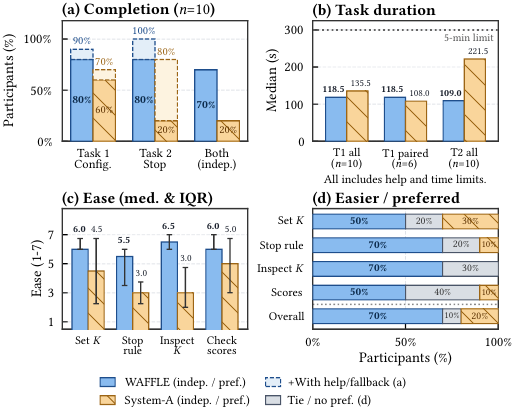}
  \caption{User-study outcomes ($n{=}10$). The paired bars in (b) show Task~1 medians for participants who finished independently in both tools.}
  \label{fig:eval-users}
  \Description{Four-panel chart comparing WAFFLE and System-A across 10 user-study participants. Panel (a) shows completion: Task 1 independent 80\% (90\% total with help) vs 60\% (70\% total), Task 2 independent 80\% (100\% total with help) vs 20\% (80\% total with help or fallback), and both tasks independent 70\% vs 20\%. Panel (b) shows median seconds for Task 1 across all ten attempts per tool (118.5 vs 135.5), Task 1 for the six independent pairs (118.5 vs 108.0), and Task 2 across all ten attempts per tool (109.0 vs 221.5). All-attempt groups include assisted and time-limited attempts. Panel (c) shows median ease ratings on a 1 to 7 scale with IQR: 6.0 vs 4.5 for setting K range, 5.5 vs 3.0 for changing the stopping rule, 6.5 vs 3.0 for inspecting which K values ran, and 6.0 vs 5.0 for checking scores. Panel (d) shows head-to-head comparison percentages: WAFFLE easier or preferred vs tie vs System-A easier or preferred for Set K (50/20/30), Stop rule (70/20/10), Inspect K (70/30/0), Scores (50/40/10), and Overall preference (70/10/20).}
\end{figure}

\boldstart{Completion rate, task time, and ease ratings.} Eight of ten participants reported finishing Task~1 independently in \sys{} and six in System-A (Figure~\ref{fig:eval-users}(a)). For the six independent pairs, Task~1 took a median 10.5\,s longer in \sys{}. Three participants were faster in each tool. On Task~2, eight participants reported changing the stopping rule independently in \sys{} and two in System-A. Across all attempts, including assisted and time-limited attempts, median times were 109.0\,s and 221.5\,s, respectively (Figure~\ref{fig:eval-users}(b)). Among System-A-first participants, 6/7 reported completing both tasks independently in \sys{} versus 2/7 in System-A. Among \sys{}-first participants, the counts were 1/3 and 0/3. Ten lab members self-reported completion, and the small, uneven groups cannot establish an order effect. Across all 20 task attempts per tool, System-A incurred five time-limit expirations and three fallback uses, and \sys{} had one time limit and no fallbacks. Participant ease ratings and head-to-head preferences echoed these outcomes (Figure~\ref{fig:eval-users}(c)--(d)): \sys{} achieved its largest gains on changing the stopping rule (median 5.5 vs.\ 3.0, with 7 of 10 rating \sys{} easier) and inspecting which $K$ values ran (6.5 vs.\ 3.0, with 7 rating \sys{} easier and none favoring System-A), and 70\% preferred \sys{} overall versus 20\% for System-A and 10\% with no preference. In separate feedback, eight of ten participants mentioned both the effort of learning the primitives and the flexibility of configuring different loop rules.

\subsection{Loop Construction by LLM Agents}
\label{sec:eval-agent}

\boldstart{Benchmark and protocol.} We tested whether one agent could build loops that generalize to unseen inputs. We used the four-bit Qwen3.8-\allowbreak{}Flash-\allowbreak{}Next-\allowbreak{}Uncensored checkpoint (W4A16) with thinking disabled. Each session allowed three JSON graph submissions with public-example feedback. After the first public pass, the native engine ran the graph on two unseen inputs. Using seeds 397 and 811 in all four systems, we tested six numeric tasks under 14 prompt conditions (168 sessions per system, including 12 with documentation alone) and breadth-first search (BFS) on Zachary's karate club graph~\cite{zachary1977} under six conditions (12 sessions per system). Prompts described each system's operators. Native reference workflows solved every task in all four systems. Pass@$k$ is the percentage of sessions with a workflow that passed all held-out inputs within the first $k$ attempts.

\begin{table}[!htbp]
  \centering
  \caption{Percentage of agent sessions passing both held-out inputs within each attempt limit.}
  \label{tab:eval-agent-baseline}
  \scriptsize
  \setlength{\tabcolsep}{3.0pt}
  \renewcommand{\arraystretch}{1.05}
  \begin{tabular}{@{}llrrr@{}}
    \toprule
    \textbf{Benchmark (Sessions / Sys.)} & \textbf{System} & \textbf{Pass@1} & \textbf{Pass@2} & \textbf{Pass@3} \\
    \midrule
    Numeric, all 14 prompts (168) & \sys{} & \textbf{62.5\%} & \textbf{72.0\%} & \textbf{76.2\%} \\
                                  & System-A & 1.2\% & 4.8\% & 11.9\% \\
                                  & System-B & 26.2\% & 37.5\% & 41.7\% \\
                                  & System-C & 11.3\% & 17.9\% & 25.0\% \\
    \addlinespace[2pt]
    Numeric, baseline docs (12) & \sys{} & \textbf{50.0\%} & \textbf{66.7\%} & \textbf{83.3\%} \\
                                & System-A & 0.0\% & 0.0\% & 0.0\% \\
                                & System-B & 25.0\% & 41.7\% & 41.7\% \\
                                & System-C & 0.0\% & 8.3\% & 8.3\% \\
    \addlinespace[2pt]
    Karate-club BFS, 6 prompts (12) & \sys{} & 0.0\% & \textbf{8.3\%} & \textbf{16.7\%} \\
                                    & System-A & 0.0\% & 0.0\% & 0.0\% \\
                                    & System-B & 0.0\% & 0.0\% & 0.0\% \\
                                    & System-C & 0.0\% & 0.0\% & 0.0\% \\
    \bottomrule
  \end{tabular}
\end{table}

\boldstart{Pass rates and structural failure modes.} With documentation alone, the agent produced correct workflows in 10 of 12 numeric sessions in \sys{}, compared with 0 in System-A, 5 in System-B, and 1 in System-C (Table~\ref{tab:eval-agent-baseline}). Across all 14 conditions, the corresponding Pass@3 rates were 76.2\%, 11.9\%, 41.7\%, and 25.0\%. Prompts 6 and 10--14 added System-A wiring hints while repeating \sys{}'s earlier prompt. In \sys{}, the agent filled boundary expressions in a fixed five-operator chain. All 12 baseline sessions and 92.9\% overall passed public validation. System-A required distinct collection and feedback edges. Invalid node references and nonterminating loops left only 1 of 12 baseline sessions ready for held-out checks. On karate-club BFS, only \sys{} produced correct layers (2/12 sessions, both with seed~397).

\subsection{Control-Variable Delivery}
\label{sec:eval-control-messages}

\boldstart{Reconverging paths and write-once merging.} Once a loop executes across distributed workers, control messages often traverse multiple branches that rejoin downstream or cross nested loops. We evaluate how often reconverging paths arise in real workflows and whether \sys{}'s write-once per-loop merging (\S\ref{sec:state-branching}) eliminates arrival-order bugs compared with WAFFLE-ID. We measured reconverging-path prevalence across \textsf{6K-Set} (excluding joins of independent inputs) and System-A's public catalog (one loop pair per workflow or component), replayed twelve controlled arrival-order traces spanning six cases (duplicate bindings, distinct names, conflicting values, rejoining copies, nested scopes, and partial or conflicting updates), and executed seven native branching workflows adapted from~\cite{stateretrieval}.

Across \textsf{6K-Set}, 50.3\% of graphs (3,115 of 6,191) contain splitting-and-rejoining paths, climbing from 27.7\% on small graphs (0--10 operators) to 63.5\% (11--20), 80.4\% (21--50), and 94.0\% on large graphs (51+ operators), while 59.2\% of System-A single-loop workflows (4,320 of 7,303 eligible workflows) exhibit the same structure. WAFFLE-ID failed all 12 controlled traces and invoked the arrival handler 25 times: replacing the map on each new ID discarded distinct variables, accepted conflicts, repeated callbacks, or let an outer value overwrite an inner binding. \sys{} passed all 12 traces with the expected 19 arrival-handler calls. In seven native workflows, four compatible runs and one multi-iteration run completed, and both conflicting assignments raised the expected error.

\boldstart{Parallel broadcast and first-tuple binding.} Beyond branching paths, every parallel partition of a loop-body operator must receive the iteration's control variable before processing its first tuple. To verify \sys{}'s multi-partition broadcast delivery and first-tuple binding alignment as parallelism scales, we executed a native parallel \opname{Filter} ($x \ge \texttt{\textdollar{}K}$) inside a two-iteration loop ($K=2$, then $K=3$) across 1, 2, 4, 8, 16, and 32 workers (three runs each, 18 runs total) on materialized edges where readers replay the message table before tuples, logging each worker's first-tuple binding and checking all 8,187 output rows per run. All 378 first-tuple bindings (100\%) and all 147,366 output rows matched exactly, with boundary tuples ($x=2$) switching cleanly from pass to filter across iterations at every worker count.

\subsection{Runtime Overhead in Materialized Execution}
\label{sec:eval-exec}

\boldstart{Measurement protocol.} Static Unrolling works only for fixed, predetermined iteration counts and expands the DAG linearly, measuring the cost of the same body on the same engine without boundary workers. To quantify the runtime overhead of dynamic \loopstart{}/\loopend{} workers under materialized execution (\S\ref{sec:scheduling-reexec}) and isolate its root causes, we tested 1, 4, and 8 candidate $K$ values on 200 and 2,000 synthetic 2D Gaussian tuples, and 1 candidate on 20,000 tuples. We compared a 5-operator loop against Static Unrolling running identical scikit-learn $k$-means bodies sequentially on materialized edges with one worker per operator and without JVM coverage instrumentation, timing five alternating measured pairs after one warm-up pair from region planning through result retrieval. At 20,000 tuples, we also timed Python worker startup and output-table writes. A traced rerun timed \loopstart{} tuple processing.

\begin{figure}[!htbp]
  \centering
  \includegraphics[width=\columnwidth]{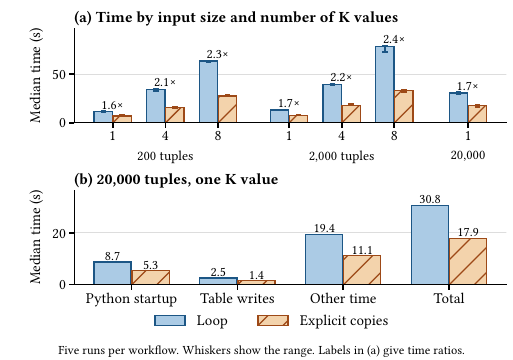}
  \caption{Materialized loop boundary overhead versus Static Unrolling (explicit copies) on identical clustering bodies returning matching scores.}
  \label{fig:eval-exec}
  \Description{Median execution latencies for the loop and Static Unrolling without coverage instrumentation. For one, four, and eight candidate values, the paired bars show 11.6 vs. 7.1, 33.9 vs. 15.8, 63.7 vs. 27.5 seconds at 200 tuples and 13.1 vs. 7.9, 39.2 vs. 18.1, 78.4 vs. 33.3 seconds at 2,000 tuples. At 20,000 tuples and one candidate, the medians were 30.8 and 17.9 seconds. Panel (b) shows worker startup (8.7 and 5.3 seconds), table writes (2.5 and 1.4 seconds), time outside those phases (19.4 and 11.1 seconds), and total latency.}
\end{figure}

\boldstart{Latency overhead and root-cause breakdown.} Across all seven configurations (Figure~\ref{fig:eval-exec}(a)), both workflows matched reference scores within $10^{-9}$, and median loop latency was $1.6$--$2.4\times$ that of Static Unrolling. At 20,000 tuples, medians were 30.8\,s and 17.9\,s, with a median paired gap of 12.8\,s. Figure~\ref{fig:eval-exec}(b) breaks down this gap: across matched pairs, median differences were 3.3\,s for Python startup (five workers versus three), 1.1\,s for output-table writes, and 8.3\,s outside both phases. Specifically, a median 8.1\,s elapsed across \loopstart{}'s write window alone. In a separate traced run, the residual gap was 16.6\,s and \loopstart{} spent 13.5\,s processing tuples. Eight matched tracing-on/off comparisons did not reproduce that increase: the largest widening was 3.7\,s. For a fixed iteration count, Static Unrolling saves boundary-worker startup and an extra pass over the input, whereas a materialized loop pays that cost to let a runtime score decide whether the body repeats.

\subsection{Planning Time in Pipelined Execution}
\label{sec:eval-states}
\label{sec:eval-equiv}

\begin{figure}[!htbp]
  \centering
  \includegraphics[width=\columnwidth]{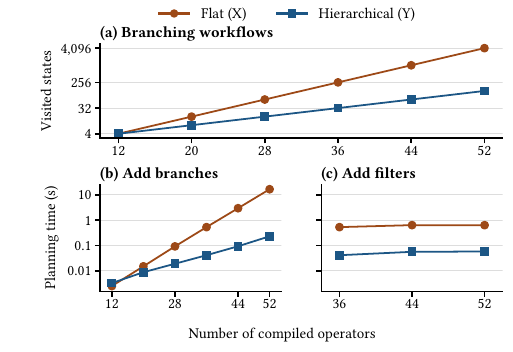}
  \caption{Flat and hierarchical search on branching workflows and filter chains.}
  \label{fig:eval-states}
  \label{fig:xy-planning-time}
  \Description{Panels (a) and (b) show branching workflows. At 52 operators, flat and hierarchical search visit 4,096 and 128 states, and their median planning times are 16.5 and 0.23 seconds. Panel (c) shows filter chains. At 52 operators, the corresponding medians are 0.63 and 0.058 seconds.}
\end{figure}

\boldstart{Planning workloads and setup.} For pipelined execution, Section~\ref{sec:scheduling-equiv} proved that on well-formed loops, \sys{}'s \emph{hierarchical search (Y)} admits the exact same schedulable plans as \emph{flat search (X)} (Theorem~\ref{thm:xy}). X searches the whole workflow at once. Y searches each loop body and the outer workflow separately, then combines their plans. In this experiment, we want to evaluate how much search space and planning time hierarchical search saves in practice, and whether its decomposition overhead hurts on small graphs or linear chains. To test both scaling dimensions, we constructed two synthetic DAG families containing a well-formed loop: \emph{branching groups} (12--52 operators in the compiled graph, with equal numbers of aggregate-join groups inside and outside the loop) and \emph{linear filter chains} (36--52 operators with four branch groups per side). To isolate graph topology from data-specific statistics, each original operator received unit cost and each region received the maximum cost of its operators, summing region costs across the DAG with collapsed $B$ at zero, and both planners ran with Pasta's pruning~\cite{pasta}. For each graph, we ran both planners in three fresh JVMs. Each JVM ran three warm-up pairs and seven timed pairs, alternating planner order. Figure~\ref{fig:eval-states} shows the median of the 21 timings per planner and the range of the three JVM medians. Timings measure planning alone, as \sys{} runs loops on materialized edges.

\boldstart{Branching speedups and boundary regimes.} On all eight graphs, X and Y returned the same independently verified minimum estimated cost (Theorem~\ref{thm:xy} and the additive cost analysis). On branching workflows (Figure~\ref{fig:eval-states}(a)--(b)), the two methods separate exponentially: X multiplies selectable edges across the boundary ($2^{m_1+m_2}$), whereas Y sums independent sub-DAG searches ($2^{m_1}+2^{m_2}$). At 52 operators, X visited 4,096 states and Y visited 128. Their median planning times were 16.5\,s and 0.23\,s, respectively, a $72\times$ speedup including Y's decomposition and composition. On the smallest graph (12 operators), both planners visited four states. X took 2.5\,ms and Y took 3.3\,ms, including the time to split and recombine the graph. On linear filter chains (Figure~\ref{fig:eval-states}(c)), Pasta's chain pruning kept visited states flat (256 for X and 32 for Y) as the graph grew from 36 to 52 operators. At 52 operators, median planning time was 0.63\,s for X and 0.058\,s for Y.

\section{Related Work}
\label{sec:related}

\boldstart{Workflow systems.} Existing systems vary in how authors express repetition, trading generality for fixed constructs or leaving the canvas. Formal workflow patterns distinguish cycles from multiple-instance activities~\cite{patterns}. Scientific visual systems rely on execution directors~\cite{kepler}, implicit list iteration~\cite{taverna}, or provenance-tracked parameter sweeps~\cite{vtevolution,vistrails}, while distributed scripting tools loop over files, match filename rules, or map static task graphs to resources~\cite{swiftwf,snakemake,pegasus}. Visual analytics tools (\S\ref{sec:prelim-existing}) split loops across node catalogs and flow variables~\cite{knimeloopref,knimeflow} or single-machine containers with initialization, test, and update fields~\cite{ssisforloop}. Scattering rules across catalogs, omitting per-iteration data selection, or assuming one machine forces restructuring on rule changes. \sys{} unifies them on a distributed canvas using one \loopstart{} and \loopend{} pair with four primitives over any well-formed sub-DAG, covering all 12 tasks across selection, updates, stopping, and collection.

\boldstart{Distributed dataflow systems.} General engines differ in managing iteration state and control signals. Driver-based engines such as Spark~\cite{spark} keep loop state in host code, pushing custom loops off visual canvases like Databricks Lakeflow Designer~\cite{lakeflow-designer} and Dataiku~\cite{dataiku-visual-spark}. Shared-state engines such as Piccolo~\cite{piccolo} and parameter servers~\cite{paramserver} expose mutable global tables, whereas general dataflow engines link operators via data channels~\cite{dryad} or actors~\cite{agha1986actors,amber}. Prior engines use in-band signals for snapshots~\cite{markers,absnapshots}, stream progress via punctuations and watermarks~\cite{punctuations,watermarks}, or runtime reconfiguration~\cite{chi,fries}. Building on \sysname{}'s ordered per-edge control messages~\cite{stateretrieval,texera}, \sys{} propagates iteration-scoped variables without shared memory, adding first-tuple binding, control ports, write-once merging, and persistent boundary saves. Spark- or Flink-backed canvases~\cite{spark,flink} could adopt this model.

\boldstart{Iterative data-processing systems.} Iterative engines diverge in executing repetition and detecting completion. Domain-specific engines restrict iteration to fixed models, such as vertex-centric graph processing~\cite{pregel,graphx} or recursive Datalog and relational evaluation~\cite{bigdatalog,rex}, rather than arbitrary black-box sub-DAGs. General engines either spawn dynamic task graphs from scripts~\cite{ciel} or embed cycles in the physical graph using step functions, logical timestamps, or in-graph control operators~\cite{flinkiter,naiad,tfcontrolflow,mitos}, while classical termination protocols~\cite{termination,credittermination} detect quiescence over arbitrary topologies. \sys{} instead keeps the workflow acyclic and runs fresh workers per iteration without operator reset logic, using well-formed boundaries so the coordinator waits for every body worker before repeating or exiting.

\boldstart{Dataflow optimizers and schedulers.} Prior optimizers exploit iterative structure mainly for data reuse, incremental updates, or fusion. Iterative MapReduce systems cache fixed partitions or keep tasks alive~\cite{haloop,twister}, differential dataflow updates nested-loop results incrementally~\cite{differential}, cross-run optimizers reuse shared intermediates~\cite{restore,reuse}, and FlumeJava fuses pipeline operators~\cite{flumejava}. These optimizations complement \sys{}'s boundaries. Closest to \sys{}'s planner is Pasta~\cite{pasta}, which selects materialized edges for deadlock-free pipelining on acyclic DAGs; \sys{} extends it to well-formed loops by sealing boundaries and decomposing search.

\section{Conclusion}
\label{sec:conclusion}

\sys{} lets authors change how a loop selects inputs or stops while keeping its body visible on the canvas. Four Python primitives run at loop boundaries, and control messages deliver iteration-specific values to workers without shared memory. Those boundaries also let the planner optimize each loop independently. Translations matched published outputs, parallel workers bound expected values, and hierarchical planning accelerated branching workflows.

\begin{acks}
This work was supported by the U.S. National Science Foundation under award 2609582 (BRIDGE) and by the National Institute of Diabetes and Digestive and Kidney Diseases of the National Institutes of Health (NIH) under award 2U24DK097771-11 (dkNET). The content is solely the responsibility of the authors and does not necessarily represent the official views of the NIH.
\end{acks}
\clearpage

\makeatletter
\patchcmd{\@BAlancecol}
  {\setbox\@leftcolumn=\vbox to \@tempdima}
  {\setbox2=\vbox{\unvcopy1\vfil}%
   \ifdim\ht2>\@tempdima \@tempdima=\ht2\relax\fi
   \ifdim\@tempdima>\oldvsize \@tempdima=\oldvsize\relax\fi
   \setbox\@leftcolumn=\vbox to \@tempdima}
  {}{\PackageError{waffle}{Cannot patch bibliography balancing}{Check balance.sty before continuing.}}
\makeatother
\bibliographystyle{ACM-Reference-Format}
\begingroup
\appto\bibfont{\advance\baselineskip by 0pt minus .04\baselineskip}
\bibliography{refs}


\begin{thebibliography}{75}


\ifx \showCODEN    \undefined \def \showCODEN     #1{\unskip}     \fi
\ifx \showDOI      \undefined \def \showDOI       #1{#1}\fi
\ifx \showISBNx    \undefined \def \showISBNx     #1{\unskip}     \fi
\ifx \showISBNxiii \undefined \def \showISBNxiii  #1{\unskip}     \fi
\ifx \showISSN     \undefined \def \showISSN      #1{\unskip}     \fi
\ifx \showLCCN     \undefined \def \showLCCN      #1{\unskip}     \fi
\ifx \shownote     \undefined \def \shownote      #1{#1}          \fi
\ifx \showarticletitle \undefined \def \showarticletitle #1{#1}   \fi
\ifx \showURL      \undefined \def \showURL       {\relax}        \fi
\providecommand\bibfield[2]{#2}
\providecommand\bibinfo[2]{#2}
\providecommand\natexlab[1]{#1}
\providecommand\showeprint[2][]{arXiv:#2}

\bibitem[\protect\citeauthoryear{Agha}{Agha}{1986}]%
        {agha1986actors}
\bibfield{author}{\bibinfo{person}{Gul Agha}.} \bibinfo{year}{1986}\natexlab{}.
\newblock \bibinfo{booktitle}{\emph{Actors: A Model of Concurrent Computation
  in Distributed Systems}}.
\newblock \bibinfo{publisher}{The MIT Press}, \bibinfo{address}{Cambridge, MA,
  USA}.
\newblock
\urldef\tempurl%
\url{https://doi.org/10.7551/mitpress/1086.001.0001}
\showDOI{\tempurl}


\bibitem[\protect\citeauthoryear{Akidau, Begoli, Chernyak, Hueske, Knight,
  Knowles, Mills, and Sotolongo}{Akidau et~al\mbox{.}}{2021}]%
        {watermarks}
\bibfield{author}{\bibinfo{person}{Tyler Akidau}, \bibinfo{person}{Edmon
  Begoli}, \bibinfo{person}{Slava Chernyak}, \bibinfo{person}{Fabian Hueske},
  \bibinfo{person}{Kathryn Knight}, \bibinfo{person}{Kenneth Knowles},
  \bibinfo{person}{Daniel Mills}, {and} \bibinfo{person}{Dan Sotolongo}.}
  \bibinfo{year}{2021}\natexlab{}.
\newblock \showarticletitle{{Watermarks in stream processing systems: semantics
  and comparative analysis of Apache Flink and Google Cloud Dataflow}}.
\newblock \bibinfo{journal}{\emph{Proc. {VLDB} Endow.}} \bibinfo{volume}{14},
  \bibinfo{number}{12} (\bibinfo{year}{2021}), \bibinfo{pages}{3135--3147}.
\newblock
\urldef\tempurl%
\url{https://doi.org/10.14778/3476311.3476389}
\showDOI{\tempurl}


\bibitem[\protect\citeauthoryear{{Altair RapidMiner}}{{Altair
  RapidMiner}}{2026a}]%
        {rapidminerloops}
\bibfield{author}{\bibinfo{person}{{Altair RapidMiner}}.}
  \bibinfo{year}{2026}\natexlab{a}.
\newblock \bibinfo{title}{Operator Manual}.
\newblock
  \bibinfo{howpublished}{\url{https://docs.rapidminer.com/latest/studio/operators/index.html}}.
\newblock
\newblock
\shownote{Utility / Process Control / Loops. Accessed November 6, 2026.}


\bibitem[\protect\citeauthoryear{{Altair RapidMiner}}{{Altair
  RapidMiner}}{2026b}]%
        {rapidminercustom}
\bibfield{author}{\bibinfo{person}{{Altair RapidMiner}}.}
  \bibinfo{year}{2026}\natexlab{b}.
\newblock \bibinfo{title}{{RapidMiner} Documentation}.
\newblock \bibinfo{howpublished}{{\Urlmuskip=0mu plus 2mu Loop (While)
  (\url{https://docs.rapidminer.com/latest/studio/operators/extensions/Operator\%20Toolbox/utility/loop_while.html}),
  Execute Python
  (\url{https://docs.rapidminer.com/latest/python/extension/use.html}), and
  \href{https://docs.rapidminer.com/latest/studio/getting-started/run-a-process.html}{Run
  a Process}}}.
\newblock
\newblock
\shownote{Accessed December 1, 2026.}


\bibitem[\protect\citeauthoryear{{Alteryx}}{{Alteryx}}{2026}]%
        {alteryx}
\bibfield{author}{\bibinfo{person}{{Alteryx}}.}
  \bibinfo{year}{2026}\natexlab{}.
\newblock \bibinfo{title}{{Alteryx Designer} Documentation}.
\newblock \bibinfo{howpublished}{Macros
  (\url{https://help.alteryx.com/designer/current/en/apps-and-macros/macros.html})
  and Formula Tool
  (\url{https://help.alteryx.com/designer/current/en/tools/preparation/formula-tool.html})}.
\newblock
\newblock
\shownote{Accessed November 1, 2026.}


\bibitem[\protect\citeauthoryear{Bai, Huang, and Li}{Bai
  et~al\mbox{.}}{2026a}]%
        {bobflow}
\bibfield{author}{\bibinfo{person}{Jiadong Bai}, \bibinfo{person}{Yicong
  Huang}, {and} \bibinfo{person}{Chen Li}.} \bibinfo{year}{2026}\natexlab{a}.
\newblock \bibinfo{title}{{BobFlow}: Towards Human-Agent Collaborative Data
  Science Using Dataflows}.
\newblock \bibinfo{howpublished}{arXiv:2611.05761}.
\newblock
\urldef\tempurl%
\url{https://doi.org/10.48550/arXiv.2611.05761}
\showDOI{\tempurl}


\bibitem[\protect\citeauthoryear{Bai, Huang, and Li}{Bai
  et~al\mbox{.}}{2026b}]%
        {bobflowdemo}
\bibfield{author}{\bibinfo{person}{Jiadong Bai}, \bibinfo{person}{Yicong
  Huang}, {and} \bibinfo{person}{Chen Li}.} \bibinfo{year}{2026}\natexlab{b}.
\newblock \showarticletitle{Demonstration of {BobFlow}: Human-Agent
  Collaboration Using Dataflows on Data Science Tasks}.
\newblock \bibinfo{journal}{\emph{Proc. {VLDB} Endow.}} \bibinfo{volume}{19},
  \bibinfo{number}{12} (\bibinfo{year}{2026}), \bibinfo{pages}{4718--4721}.
\newblock
\urldef\tempurl%
\url{https://doi.org/10.14778/3827998.3828105}
\showDOI{\tempurl}


\bibitem[\protect\citeauthoryear{Berthold, Cebron, Dill, Gabriel, K{\"o}tter,
  Meinl, Ohl, Thiel, and Wiswedel}{Berthold et~al\mbox{.}}{2009}]%
        {knime}
\bibfield{author}{\bibinfo{person}{Michael~R. Berthold},
  \bibinfo{person}{Nicolas Cebron}, \bibinfo{person}{Fabian Dill},
  \bibinfo{person}{Thomas~R. Gabriel}, \bibinfo{person}{Tobias K{\"o}tter},
  \bibinfo{person}{Thorsten Meinl}, \bibinfo{person}{Peter Ohl},
  \bibinfo{person}{Kilian Thiel}, {and} \bibinfo{person}{Bernd Wiswedel}.}
  \bibinfo{year}{2009}\natexlab{}.
\newblock \showarticletitle{{KNIME} - the {Konstanz} Information Miner: Version
  2.0 and Beyond}.
\newblock \bibinfo{journal}{\emph{{SIGKDD} Explorations}} \bibinfo{volume}{11},
  \bibinfo{number}{1} (\bibinfo{year}{2009}), \bibinfo{pages}{26--31}.
\newblock
\urldef\tempurl%
\url{https://doi.org/10.1145/1656274.1656280}
\showDOI{\tempurl}


\bibitem[\protect\citeauthoryear{Borkar, Carey, Grover, Onose, and
  Vernica}{Borkar et~al\mbox{.}}{2011}]%
        {hyracks}
\bibfield{author}{\bibinfo{person}{Vinayak Borkar}, \bibinfo{person}{Michael
  Carey}, \bibinfo{person}{Raman Grover}, \bibinfo{person}{Nicola Onose}, {and}
  \bibinfo{person}{Rares Vernica}.} \bibinfo{year}{2011}\natexlab{}.
\newblock \showarticletitle{{Hyracks: A flexible and extensible foundation for
  data-intensive computing}}. In \bibinfo{booktitle}{\emph{2011 IEEE 27th
  International Conference on Data Engineering}}. \bibinfo{publisher}{IEEE},
  \bibinfo{address}{Piscataway, NJ, USA}, \bibinfo{pages}{1151--1162}.
\newblock
\urldef\tempurl%
\url{https://doi.org/10.1109/icde.2011.5767921}
\showDOI{\tempurl}


\bibitem[\protect\citeauthoryear{Bu, Howe, Balazinska, and Ernst}{Bu
  et~al\mbox{.}}{2010}]%
        {haloop}
\bibfield{author}{\bibinfo{person}{Yingyi Bu}, \bibinfo{person}{Bill Howe},
  \bibinfo{person}{Magdalena Balazinska}, {and} \bibinfo{person}{Michael~D.
  Ernst}.} \bibinfo{year}{2010}\natexlab{}.
\newblock \showarticletitle{{HaLoop}: Efficient Iterative Data Processing on
  Large Clusters}.
\newblock \bibinfo{journal}{\emph{Proc. {VLDB} Endow.}} \bibinfo{volume}{3},
  \bibinfo{number}{1} (\bibinfo{year}{2010}), \bibinfo{pages}{285--296}.
\newblock
\urldef\tempurl%
\url{https://doi.org/10.14778/1920841.1920881}
\showDOI{\tempurl}


\bibitem[\protect\citeauthoryear{Callahan, Freire, Santos, Scheidegger, Silva,
  and Vo}{Callahan et~al\mbox{.}}{2006}]%
        {vtevolution}
\bibfield{author}{\bibinfo{person}{Steven~P. Callahan},
  \bibinfo{person}{Juliana Freire}, \bibinfo{person}{Emanuele Santos},
  \bibinfo{person}{Carlos~E. Scheidegger}, \bibinfo{person}{Cl{\'{a}}udio~T.
  Silva}, {and} \bibinfo{person}{Huy~T. Vo}.} \bibinfo{year}{2006}\natexlab{}.
\newblock \showarticletitle{{Managing the Evolution of Dataflows with
  VisTrails}}. In \bibinfo{booktitle}{\emph{22nd International Conference on
  Data Engineering Workshops}}. \bibinfo{publisher}{IEEE},
  \bibinfo{address}{Los Alamitos, CA, USA}, \bibinfo{pages}{71}.
\newblock
\urldef\tempurl%
\url{https://doi.org/10.1109/ICDEW.2006.75}
\showDOI{\tempurl}


\bibitem[\protect\citeauthoryear{Carbone, F{\'o}ra, Ewen, Haridi, and
  Tzoumas}{Carbone et~al\mbox{.}}{2015a}]%
        {absnapshots}
\bibfield{author}{\bibinfo{person}{Paris Carbone}, \bibinfo{person}{Gyula
  F{\'o}ra}, \bibinfo{person}{Stephan Ewen}, \bibinfo{person}{Seif Haridi},
  {and} \bibinfo{person}{Kostas Tzoumas}.} \bibinfo{year}{2015}\natexlab{a}.
\newblock \bibinfo{title}{Lightweight Asynchronous Snapshots for Distributed
  Dataflows}.
\newblock \bibinfo{howpublished}{arXiv preprint arXiv:1506.08603}.
\newblock
\urldef\tempurl%
\url{https://doi.org/10.48550/arXiv.1506.08603}
\showDOI{\tempurl}


\bibitem[\protect\citeauthoryear{Carbone, Katsifodimos, Ewen, Markl, Haridi,
  and Tzoumas}{Carbone et~al\mbox{.}}{2015b}]%
        {flink}
\bibfield{author}{\bibinfo{person}{Paris Carbone}, \bibinfo{person}{Asterios
  Katsifodimos}, \bibinfo{person}{Stephan Ewen}, \bibinfo{person}{Volker
  Markl}, \bibinfo{person}{Seif Haridi}, {and} \bibinfo{person}{Kostas
  Tzoumas}.} \bibinfo{year}{2015}\natexlab{b}.
\newblock \showarticletitle{Apache Flink: Stream and Batch Processing in a
  Single Engine}.
\newblock \bibinfo{journal}{\emph{{IEEE} Data Engineering Bulletin}}
  \bibinfo{volume}{38}, \bibinfo{number}{4} (\bibinfo{year}{2015}),
  \bibinfo{pages}{28--38}.
\newblock


\bibitem[\protect\citeauthoryear{Chambers, Raniwala, Perry, Adams, Henry,
  Bradshaw, and Weizenbaum}{Chambers et~al\mbox{.}}{2010}]%
        {flumejava}
\bibfield{author}{\bibinfo{person}{Craig Chambers}, \bibinfo{person}{Ashish
  Raniwala}, \bibinfo{person}{Frances Perry}, \bibinfo{person}{Stephen Adams},
  \bibinfo{person}{Robert~R. Henry}, \bibinfo{person}{Robert Bradshaw}, {and}
  \bibinfo{person}{Nathan Weizenbaum}.} \bibinfo{year}{2010}\natexlab{}.
\newblock \showarticletitle{{FlumeJava: Easy, Efficient Data-Parallel
  Pipelines}}. In \bibinfo{booktitle}{\emph{Proceedings of the 31st ACM SIGPLAN
  Conference on Programming Language Design and Implementation}}.
  \bibinfo{publisher}{ACM}, \bibinfo{address}{New York, NY, USA},
  \bibinfo{pages}{363--375}.
\newblock
\urldef\tempurl%
\url{https://doi.org/10.1145/1806596.1806638}
\showDOI{\tempurl}


\bibitem[\protect\citeauthoryear{Chandy and Lamport}{Chandy and
  Lamport}{1985}]%
        {markers}
\bibfield{author}{\bibinfo{person}{K.~Mani Chandy} {and}
  \bibinfo{person}{Leslie Lamport}.} \bibinfo{year}{1985}\natexlab{}.
\newblock \showarticletitle{{Distributed snapshots: determining global states
  of distributed systems}}.
\newblock \bibinfo{journal}{\emph{ACM Transactions on Computer Systems}}
  \bibinfo{volume}{3}, \bibinfo{number}{1} (\bibinfo{year}{1985}),
  \bibinfo{pages}{63--75}.
\newblock
\urldef\tempurl%
\url{https://doi.org/10.1145/214451.214456}
\showDOI{\tempurl}


\bibitem[\protect\citeauthoryear{Condie, Conway, Alvaro, Hellerstein,
  Elmeleegy, and Sears}{Condie et~al\mbox{.}}{2010}]%
        {mronline}
\bibfield{author}{\bibinfo{person}{Tyson Condie}, \bibinfo{person}{Neil
  Conway}, \bibinfo{person}{Peter Alvaro}, \bibinfo{person}{Joseph~M.
  Hellerstein}, \bibinfo{person}{Khaled Elmeleegy}, {and}
  \bibinfo{person}{Russell Sears}.} \bibinfo{year}{2010}\natexlab{}.
\newblock \showarticletitle{{MapReduce Online}}. In
  \bibinfo{booktitle}{\emph{7th USENIX Symposium on Networked Systems Design
  and Implementation (NSDI 10)}}. \bibinfo{publisher}{USENIX Association},
  \bibinfo{address}{San Jose, CA, USA}, \bibinfo{pages}{313--328}.
\newblock
\urldef\tempurl%
\url{https://www.usenix.org/conference/nsdi10-0/mapreduce-online}
\showURL{%
\tempurl}


\bibitem[\protect\citeauthoryear{Dalvi, Sanghai, Roy, and Sudarshan}{Dalvi
  et~al\mbox{.}}{2001}]%
        {dalvi}
\bibfield{author}{\bibinfo{person}{Nilesh~N. Dalvi}, \bibinfo{person}{Sumit~K.
  Sanghai}, \bibinfo{person}{Prasan Roy}, {and} \bibinfo{person}{S.
  Sudarshan}.} \bibinfo{year}{2001}\natexlab{}.
\newblock \showarticletitle{{Pipelining in multi-query optimization}}. In
  \bibinfo{booktitle}{\emph{Proceedings of the twentieth ACM
  SIGMOD-SIGACT-SIGART symposium on Principles of database systems}}.
  \bibinfo{publisher}{ACM}, \bibinfo{address}{New York, NY, USA},
  \bibinfo{pages}{59--70}.
\newblock
\urldef\tempurl%
\url{https://doi.org/10.1145/375551.375561}
\showDOI{\tempurl}


\bibitem[\protect\citeauthoryear{{Databricks}}{{Databricks}}{2026}]%
        {lakeflow-designer}
\bibfield{author}{\bibinfo{person}{{Databricks}}.}
  \bibinfo{year}{2026}\natexlab{}.
\newblock \bibinfo{title}{The {Lakeflow Designer} Interface}.
\newblock
  \bibinfo{howpublished}{\url{https://docs.databricks.com/aws/en/designer/interface}}.
\newblock
\newblock
\shownote{Accessed November 29, 2026.}


\bibitem[\protect\citeauthoryear{{Dataiku}}{{Dataiku}}{2026a}]%
        {dataiku}
\bibfield{author}{\bibinfo{person}{{Dataiku}}.}
  \bibinfo{year}{2026}\natexlab{a}.
\newblock \bibinfo{title}{Dataiku {DSS}}.
\newblock \bibinfo{howpublished}{\url{https://www.dataiku.com}}.
\newblock
\newblock
\shownote{Accessed August 2026.}


\bibitem[\protect\citeauthoryear{{Dataiku}}{{Dataiku}}{2026b}]%
        {dataikuscenarios}
\bibfield{author}{\bibinfo{person}{{Dataiku}}.}
  \bibinfo{year}{2026}\natexlab{b}.
\newblock \bibinfo{title}{{Dataiku DSS} Documentation}.
\newblock \bibinfo{howpublished}{Custom Scenarios
  (\url{https://doc.dataiku.com/dss/latest/scenarios/custom_scenarios.html})
  and The Flow (\url{https://doc.dataiku.com/dss/latest/flow/index.html})}.
\newblock
\newblock
\shownote{Accessed November 2, 2026.}


\bibitem[\protect\citeauthoryear{{Dataiku}}{{Dataiku}}{2026c}]%
        {dataiku-visual-spark}
\bibfield{author}{\bibinfo{person}{{Dataiku}}.}
  \bibinfo{year}{2026}\natexlab{c}.
\newblock \bibinfo{title}{Usage of {Spark} in {DSS}}.
\newblock
  \bibinfo{howpublished}{\url{https://doc.dataiku.com/dss/latest/spark/usage.html}}.
\newblock
\newblock
\shownote{Accessed November 29, 2026.}


\bibitem[\protect\citeauthoryear{Deelman, Singh, Su, Blythe, Gil, Kesselman,
  Mehta, Vahi, Berriman, Good, Laity, Jacob, and Katz}{Deelman
  et~al\mbox{.}}{2005}]%
        {pegasus}
\bibfield{author}{\bibinfo{person}{Ewa Deelman}, \bibinfo{person}{Gurmeet
  Singh}, \bibinfo{person}{Mei-Hui Su}, \bibinfo{person}{James Blythe},
  \bibinfo{person}{Yolanda Gil}, \bibinfo{person}{Carl Kesselman},
  \bibinfo{person}{Gaurang Mehta}, \bibinfo{person}{Karan Vahi},
  \bibinfo{person}{G.~Bruce Berriman}, \bibinfo{person}{John Good},
  \bibinfo{person}{Anastasia Laity}, \bibinfo{person}{Joseph~C. Jacob}, {and}
  \bibinfo{person}{Daniel~S. Katz}.} \bibinfo{year}{2005}\natexlab{}.
\newblock \showarticletitle{{Pegasus: A Framework for Mapping Complex
  Scientific Workflows onto Distributed Systems}}.
\newblock \bibinfo{journal}{\emph{Scientific Programming}}
  \bibinfo{volume}{13}, \bibinfo{number}{3} (\bibinfo{year}{2005}),
  \bibinfo{pages}{219--237}.
\newblock
\urldef\tempurl%
\url{https://doi.org/10.1155/2005/128026}
\showDOI{\tempurl}


\bibitem[\protect\citeauthoryear{Dem{\v{s}}ar, Curk, Erjavec, Gorup,
  Ho{\v{c}}evar, Milutinovi{\v{c}}, Mo{\v{z}}ina, Polajnar, Toplak,
  Stari{\v{c}}, {\v{S}}tajdohar, Umek, {\v{Z}}agar, {\v{Z}}bontar,
  {\v{Z}}itnik, and Zupan}{Dem{\v{s}}ar et~al\mbox{.}}{2013}]%
        {orange}
\bibfield{author}{\bibinfo{person}{Janez Dem{\v{s}}ar},
  \bibinfo{person}{Toma{\v{z}} Curk}, \bibinfo{person}{Ale{\v{s}} Erjavec},
  \bibinfo{person}{{\v{C}}rt Gorup}, \bibinfo{person}{Toma{\v{z}}
  Ho{\v{c}}evar}, \bibinfo{person}{Mitar Milutinovi{\v{c}}},
  \bibinfo{person}{Martin Mo{\v{z}}ina}, \bibinfo{person}{Matija Polajnar},
  \bibinfo{person}{Marko Toplak}, \bibinfo{person}{An{\v{z}}e Stari{\v{c}}},
  \bibinfo{person}{Miha {\v{S}}tajdohar}, \bibinfo{person}{Lan Umek},
  \bibinfo{person}{Lan {\v{Z}}agar}, \bibinfo{person}{Jure {\v{Z}}bontar},
  \bibinfo{person}{Marinka {\v{Z}}itnik}, {and} \bibinfo{person}{Bla{\v{z}}
  Zupan}.} \bibinfo{year}{2013}\natexlab{}.
\newblock \showarticletitle{Orange: Data Mining Toolbox in {Python}}.
\newblock \bibinfo{journal}{\emph{Journal of Machine Learning Research}}
  \bibinfo{volume}{14}, \bibinfo{number}{71} (\bibinfo{year}{2013}),
  \bibinfo{pages}{2349--2353}.
\newblock
\urldef\tempurl%
\url{https://www.jmlr.org/papers/v14/demsar13a.html}
\showURL{%
\tempurl}


\bibitem[\protect\citeauthoryear{Derakhshan, Rezaei~Mahdiraji, Kaoudi, Rabl,
  and Markl}{Derakhshan et~al\mbox{.}}{2022}]%
        {reuse}
\bibfield{author}{\bibinfo{person}{Behrouz Derakhshan},
  \bibinfo{person}{Alireza Rezaei~Mahdiraji}, \bibinfo{person}{Zoi Kaoudi},
  \bibinfo{person}{Tilmann Rabl}, {and} \bibinfo{person}{Volker Markl}.}
  \bibinfo{year}{2022}\natexlab{}.
\newblock \showarticletitle{{Materialization and Reuse Optimizations for
  Production Data Science Pipelines}}. In \bibinfo{booktitle}{\emph{Proceedings
  of the 2022 International Conference on Management of Data}}.
  \bibinfo{publisher}{ACM}, \bibinfo{address}{New York, NY, USA},
  \bibinfo{pages}{1962--1976}.
\newblock
\urldef\tempurl%
\url{https://doi.org/10.1145/3514221.3526186}
\showDOI{\tempurl}


\bibitem[\protect\citeauthoryear{Dijkstra and Scholten}{Dijkstra and
  Scholten}{1980}]%
        {termination}
\bibfield{author}{\bibinfo{person}{Edsger~W. Dijkstra} {and}
  \bibinfo{person}{C.S. Scholten}.} \bibinfo{year}{1980}\natexlab{}.
\newblock \showarticletitle{{Termination detection for diffusing
  computations}}.
\newblock \bibinfo{journal}{\emph{Inform. Process. Lett.}}
  \bibinfo{volume}{11}, \bibinfo{number}{1} (\bibinfo{year}{1980}),
  \bibinfo{pages}{1--4}.
\newblock
\urldef\tempurl%
\url{https://doi.org/10.1016/0020-0190(80)90021-6}
\showDOI{\tempurl}


\bibitem[\protect\citeauthoryear{Ekanayake, Li, Zhang, Gunarathne, Bae, Qiu,
  and Fox}{Ekanayake et~al\mbox{.}}{2010}]%
        {twister}
\bibfield{author}{\bibinfo{person}{Jaliya Ekanayake}, \bibinfo{person}{Hui Li},
  \bibinfo{person}{Bingjing Zhang}, \bibinfo{person}{Thilina Gunarathne},
  \bibinfo{person}{Seung-Hee Bae}, \bibinfo{person}{Judy Qiu}, {and}
  \bibinfo{person}{Geoffrey Fox}.} \bibinfo{year}{2010}\natexlab{}.
\newblock \showarticletitle{{Twister}: A Runtime for Iterative {MapReduce}}. In
  \bibinfo{booktitle}{\emph{Proceedings of the 19th ACM International Symposium
  on High Performance Distributed Computing}}. \bibinfo{publisher}{ACM},
  \bibinfo{address}{New York, NY, USA}, \bibinfo{pages}{810--818}.
\newblock
\urldef\tempurl%
\url{https://doi.org/10.1145/1851476.1851593}
\showDOI{\tempurl}


\bibitem[\protect\citeauthoryear{Elghandour and Aboulnaga}{Elghandour and
  Aboulnaga}{2012}]%
        {restore}
\bibfield{author}{\bibinfo{person}{Iman Elghandour} {and}
  \bibinfo{person}{Ashraf Aboulnaga}.} \bibinfo{year}{2012}\natexlab{}.
\newblock \showarticletitle{{ReStore: Reusing Results of MapReduce Jobs}}.
\newblock \bibinfo{journal}{\emph{Proc. {VLDB} Endow.}} \bibinfo{volume}{5},
  \bibinfo{number}{6} (\bibinfo{year}{2012}), \bibinfo{pages}{586--597}.
\newblock
\urldef\tempurl%
\url{https://doi.org/10.14778/2168651.2168659}
\showDOI{\tempurl}


\bibitem[\protect\citeauthoryear{Ewen, Tzoumas, Kaufmann, and Markl}{Ewen
  et~al\mbox{.}}{2012}]%
        {flinkiter}
\bibfield{author}{\bibinfo{person}{Stephan Ewen}, \bibinfo{person}{Kostas
  Tzoumas}, \bibinfo{person}{Moritz Kaufmann}, {and} \bibinfo{person}{Volker
  Markl}.} \bibinfo{year}{2012}\natexlab{}.
\newblock \showarticletitle{Spinning Fast Iterative Data Flows}.
\newblock \bibinfo{journal}{\emph{Proc. {VLDB} Endow.}} \bibinfo{volume}{5},
  \bibinfo{number}{11} (\bibinfo{year}{2012}), \bibinfo{pages}{1268--1279}.
\newblock
\urldef\tempurl%
\url{https://doi.org/10.14778/2350229.2350245}
\showDOI{\tempurl}


\bibitem[\protect\citeauthoryear{G{\'e}vay, Rabl, Bre{\ss}, Madai-Tahy,
  Quian{\'e}-Ruiz, and Markl}{G{\'e}vay et~al\mbox{.}}{2021}]%
        {mitos}
\bibfield{author}{\bibinfo{person}{G{\'a}bor~E. G{\'e}vay},
  \bibinfo{person}{Tilmann Rabl}, \bibinfo{person}{Sebastian Bre{\ss}},
  \bibinfo{person}{Lor{\'a}nd Madai-Tahy}, \bibinfo{person}{Jorge-Arnulfo
  Quian{\'e}-Ruiz}, {and} \bibinfo{person}{Volker Markl}.}
  \bibinfo{year}{2021}\natexlab{}.
\newblock \showarticletitle{Efficient Control Flow in Dataflow Systems: When
  Ease-of-Use Meets High Performance}. In \bibinfo{booktitle}{\emph{{IEEE} 37th
  International Conference on Data Engineering ({ICDE})}}.
  \bibinfo{publisher}{IEEE}, \bibinfo{address}{Piscataway, NJ, USA},
  \bibinfo{pages}{1428--1439}.
\newblock
\urldef\tempurl%
\url{https://doi.org/10.1109/ICDE51399.2021.00127}
\showDOI{\tempurl}


\bibitem[\protect\citeauthoryear{Goecks, Nekrutenko, Taylor, and {The Galaxy
  Team}}{Goecks et~al\mbox{.}}{2010}]%
        {galaxy}
\bibfield{author}{\bibinfo{person}{Jeremy Goecks}, \bibinfo{person}{Anton
  Nekrutenko}, \bibinfo{person}{James Taylor}, {and} \bibinfo{person}{{The
  Galaxy Team}}.} \bibinfo{year}{2010}\natexlab{}.
\newblock \showarticletitle{{Galaxy: a comprehensive approach for supporting
  accessible, reproducible, and transparent computational research in the life
  sciences}}.
\newblock \bibinfo{journal}{\emph{Genome Biology}} \bibinfo{volume}{11},
  \bibinfo{number}{8} (\bibinfo{year}{2010}), \bibinfo{pages}{R86}.
\newblock
\urldef\tempurl%
\url{https://doi.org/10.1186/gb-2010-11-8-r86}
\showDOI{\tempurl}


\bibitem[\protect\citeauthoryear{Gonzalez, Xin, Dave, Crankshaw, Franklin, and
  Stoica}{Gonzalez et~al\mbox{.}}{2014}]%
        {graphx}
\bibfield{author}{\bibinfo{person}{Joseph~E. Gonzalez},
  \bibinfo{person}{Reynold~S. Xin}, \bibinfo{person}{Ankur Dave},
  \bibinfo{person}{Daniel Crankshaw}, \bibinfo{person}{Michael~J. Franklin},
  {and} \bibinfo{person}{Ion Stoica}.} \bibinfo{year}{2014}\natexlab{}.
\newblock \showarticletitle{{GraphX}: Graph Processing in a Distributed
  Dataflow Framework}. In \bibinfo{booktitle}{\emph{Proceedings of the 11th
  USENIX Symposium on Operating Systems Design and Implementation (OSDI '14)}}.
  \bibinfo{publisher}{USENIX Association}, \bibinfo{address}{Broomfield, CO},
  \bibinfo{pages}{599--613}.
\newblock
\urldef\tempurl%
\url{https://www.usenix.org/conference/osdi14/technical-sessions/presentation/gonzalez}
\showURL{%
\tempurl}


\bibitem[\protect\citeauthoryear{Graefe}{Graefe}{1990}]%
        {volcano}
\bibfield{author}{\bibinfo{person}{Goetz Graefe}.}
  \bibinfo{year}{1990}\natexlab{}.
\newblock \showarticletitle{{Encapsulation of parallelism in the Volcano query
  processing system}}. In \bibinfo{booktitle}{\emph{Proceedings of the 1990 ACM
  SIGMOD international conference on Management of data}}.
  \bibinfo{publisher}{ACM}, \bibinfo{address}{New York, NY, USA},
  \bibinfo{pages}{102--111}.
\newblock
\urldef\tempurl%
\url{https://doi.org/10.1145/93597.98720}
\showDOI{\tempurl}


\bibitem[\protect\citeauthoryear{Graefe}{Graefe}{1993}]%
        {graefe}
\bibfield{author}{\bibinfo{person}{Goetz Graefe}.}
  \bibinfo{year}{1993}\natexlab{}.
\newblock \showarticletitle{{Query evaluation techniques for large databases}}.
\newblock \bibinfo{journal}{\emph{Comput. Surveys}} \bibinfo{volume}{25},
  \bibinfo{number}{2} (\bibinfo{year}{1993}), \bibinfo{pages}{73--169}.
\newblock
\urldef\tempurl%
\url{https://doi.org/10.1145/152610.152611}
\showDOI{\tempurl}


\bibitem[\protect\citeauthoryear{Huang, Wang, and Li}{Huang
  et~al\mbox{.}}{2023}]%
        {udon}
\bibfield{author}{\bibinfo{person}{Yicong Huang}, \bibinfo{person}{Zuozhi
  Wang}, {and} \bibinfo{person}{Chen Li}.} \bibinfo{year}{2023}\natexlab{}.
\newblock \showarticletitle{{Udon: Efficient Debugging of User-Defined
  Functions in Big Data Systems with Line-by-Line Control}}.
\newblock \bibinfo{journal}{\emph{Proc. {ACM} Manag. Data}}
  \bibinfo{volume}{1}, \bibinfo{number}{4}, Article \bibinfo{articleno}{225}
  (\bibinfo{year}{2023}), \bibinfo{numpages}{26}~pages.
\newblock
\urldef\tempurl%
\url{https://doi.org/10.1145/3626712}
\showDOI{\tempurl}


\bibitem[\protect\citeauthoryear{Isard, Budiu, Yu, Birrell, and Fetterly}{Isard
  et~al\mbox{.}}{2007}]%
        {dryad}
\bibfield{author}{\bibinfo{person}{Michael Isard}, \bibinfo{person}{Mihai
  Budiu}, \bibinfo{person}{Yuan Yu}, \bibinfo{person}{Andrew Birrell}, {and}
  \bibinfo{person}{Dennis Fetterly}.} \bibinfo{year}{2007}\natexlab{}.
\newblock \showarticletitle{Dryad: Distributed Data-parallel Programs from
  Sequential Building Blocks}. In \bibinfo{booktitle}{\emph{Proceedings of the
  2nd ACM SIGOPS/EuroSys European Conference on Computer Systems (EuroSys)}}.
  \bibinfo{publisher}{ACM}, \bibinfo{address}{New York, NY, USA},
  \bibinfo{pages}{59--72}.
\newblock
\urldef\tempurl%
\url{https://doi.org/10.1145/1272996.1273005}
\showDOI{\tempurl}


\bibitem[\protect\citeauthoryear{{KNIME}}{{KNIME}}{2026a}]%
        {knimeflow}
\bibfield{author}{\bibinfo{person}{{KNIME}}.} \bibinfo{year}{2026}\natexlab{a}.
\newblock \bibinfo{title}{{KNIME} Documentation}.
\newblock \bibinfo{howpublished}{Flow Control
  (\url{https://docs.knime.com/latest/analytics_platform_flow_control_guide/index.html}),
  Python Scripting API
  (\url{https://docs.knime.com/ap/latest/python_installation_guide/reference/scripting-api}),
  and \href{https://www.knime.com/knime-hub-pricing}{local execution}}.
\newblock
\newblock
\shownote{Accessed December 1, 2026.}


\bibitem[\protect\citeauthoryear{{KNIME}}{{KNIME}}{2026b}]%
        {knimeloopref}
\bibfield{author}{\bibinfo{person}{{KNIME}}.} \bibinfo{year}{2026}\natexlab{b}.
\newblock \bibinfo{title}{Loop and Workflow Control: Node Reference}.
\newblock
  \bibinfo{howpublished}{\url{https://docs.knime.com/build/loops/reference}}.
\newblock
\newblock
\shownote{Accessed October 28, 2026.}


\bibitem[\protect\citeauthoryear{K{\"{o}}ster and Rahmann}{K{\"{o}}ster and
  Rahmann}{2012}]%
        {snakemake}
\bibfield{author}{\bibinfo{person}{Johannes K{\"{o}}ster} {and}
  \bibinfo{person}{Sven Rahmann}.} \bibinfo{year}{2012}\natexlab{}.
\newblock \showarticletitle{{Snakemake---a scalable bioinformatics workflow
  engine}}.
\newblock \bibinfo{journal}{\emph{Bioinformatics}} \bibinfo{volume}{28},
  \bibinfo{number}{19} (\bibinfo{year}{2012}), \bibinfo{pages}{2520--2522}.
\newblock
\urldef\tempurl%
\url{https://doi.org/10.1093/bioinformatics/bts480}
\showDOI{\tempurl}


\bibitem[\protect\citeauthoryear{Kumar, Wang, Ni, and Li}{Kumar
  et~al\mbox{.}}{2020}]%
        {amber}
\bibfield{author}{\bibinfo{person}{Avinash Kumar}, \bibinfo{person}{Zuozhi
  Wang}, \bibinfo{person}{Shengquan Ni}, {and} \bibinfo{person}{Chen Li}.}
  \bibinfo{year}{2020}\natexlab{}.
\newblock \showarticletitle{Amber: A Debuggable Dataflow System Based on the
  Actor Model}.
\newblock \bibinfo{journal}{\emph{Proc. {VLDB} Endow.}} \bibinfo{volume}{13},
  \bibinfo{number}{5} (\bibinfo{year}{2020}), \bibinfo{pages}{740--753}.
\newblock
\urldef\tempurl%
\url{https://doi.org/10.14778/3377369.3377381}
\showDOI{\tempurl}


\bibitem[\protect\citeauthoryear{Lamport}{Lamport}{1978}]%
        {lamport}
\bibfield{author}{\bibinfo{person}{Leslie Lamport}.}
  \bibinfo{year}{1978}\natexlab{}.
\newblock \showarticletitle{{Time, clocks, and the ordering of events in a
  distributed system}}.
\newblock \bibinfo{journal}{\emph{Commun. ACM}} \bibinfo{volume}{21},
  \bibinfo{number}{7} (\bibinfo{year}{1978}), \bibinfo{pages}{558--565}.
\newblock
\urldef\tempurl%
\url{https://doi.org/10.1145/359545.359563}
\showDOI{\tempurl}


\bibitem[\protect\citeauthoryear{Li, Andersen, Park, Smola, Ahmed, Josifovski,
  Long, Shekita, and Su}{Li et~al\mbox{.}}{2014}]%
        {paramserver}
\bibfield{author}{\bibinfo{person}{Mu Li}, \bibinfo{person}{David~G. Andersen},
  \bibinfo{person}{Jun~Woo Park}, \bibinfo{person}{Alexander~J. Smola},
  \bibinfo{person}{Amr Ahmed}, \bibinfo{person}{Vanja Josifovski},
  \bibinfo{person}{James Long}, \bibinfo{person}{Eugene~J. Shekita}, {and}
  \bibinfo{person}{Bor-Yiing Su}.} \bibinfo{year}{2014}\natexlab{}.
\newblock \showarticletitle{Scaling Distributed Machine Learning with the
  Parameter Server}. In \bibinfo{booktitle}{\emph{11th USENIX Symposium on
  Operating Systems Design and Implementation (OSDI 14)}}.
  \bibinfo{publisher}{USENIX Association}, \bibinfo{address}{Broomfield, CO},
  \bibinfo{pages}{583--598}.
\newblock
\urldef\tempurl%
\url{https://www.usenix.org/conference/osdi14/technical-sessions/presentation/li_mu}
\showURL{%
\tempurl}


\bibitem[\protect\citeauthoryear{Liu, Huang, Lin, Kumar, Alsudais, and Li}{Liu
  et~al\mbox{.}}{2024}]%
        {pasta}
\bibfield{author}{\bibinfo{person}{Xiaozhen Liu}, \bibinfo{person}{Yicong
  Huang}, \bibinfo{person}{Xinyuan Lin}, \bibinfo{person}{Avinash Kumar},
  \bibinfo{person}{Sadeem Alsudais}, {and} \bibinfo{person}{Chen Li}.}
  \bibinfo{year}{2024}\natexlab{}.
\newblock \showarticletitle{Pasta: A Cost-Based Optimizer for Generating
  Pipelining Schedules for Dataflow {DAGs}}.
\newblock \bibinfo{journal}{\emph{Proc. {ACM} Manag. Data}}
  \bibinfo{volume}{2}, \bibinfo{number}{6 (SIGMOD)}, Article
  \bibinfo{articleno}{248} (\bibinfo{year}{2024}),
  \bibinfo{numpages}{26}~pages.
\newblock
\urldef\tempurl%
\url{https://doi.org/10.1145/3698832}
\showDOI{\tempurl}


\bibitem[\protect\citeauthoryear{Lloyd}{Lloyd}{1982}]%
        {lloyd}
\bibfield{author}{\bibinfo{person}{S. Lloyd}.} \bibinfo{year}{1982}\natexlab{}.
\newblock \showarticletitle{{Least squares quantization in PCM}}.
\newblock \bibinfo{journal}{\emph{IEEE Transactions on Information Theory}}
  \bibinfo{volume}{28}, \bibinfo{number}{2} (\bibinfo{year}{1982}),
  \bibinfo{pages}{129--137}.
\newblock
\urldef\tempurl%
\url{https://doi.org/10.1109/tit.1982.1056489}
\showDOI{\tempurl}


\bibitem[\protect\citeauthoryear{Lud{\"{a}}scher, Altintas, Berkley, Higgins,
  Jaeger, Jones, Lee, Tao, and Zhao}{Lud{\"{a}}scher et~al\mbox{.}}{2006}]%
        {kepler}
\bibfield{author}{\bibinfo{person}{Bertram Lud{\"{a}}scher},
  \bibinfo{person}{Ilkay Altintas}, \bibinfo{person}{Chad Berkley},
  \bibinfo{person}{Dan Higgins}, \bibinfo{person}{Efrat Jaeger},
  \bibinfo{person}{Matthew Jones}, \bibinfo{person}{Edward~A. Lee},
  \bibinfo{person}{Jing Tao}, {and} \bibinfo{person}{Yang Zhao}.}
  \bibinfo{year}{2006}\natexlab{}.
\newblock \showarticletitle{{Scientific workflow management and the Kepler
  system}}.
\newblock \bibinfo{journal}{\emph{Concurrency and Computation: Practice and
  Experience}} \bibinfo{volume}{18}, \bibinfo{number}{10}
  (\bibinfo{year}{2006}), \bibinfo{pages}{1039--1065}.
\newblock
\urldef\tempurl%
\url{https://doi.org/10.1002/cpe.994}
\showDOI{\tempurl}


\bibitem[\protect\citeauthoryear{MacQueen}{MacQueen}{1967}]%
        {macqueen}
\bibfield{author}{\bibinfo{person}{J. MacQueen}.}
  \bibinfo{year}{1967}\natexlab{}.
\newblock \showarticletitle{{Some Methods for Classification and Analysis of
  Multivariate Observations}}. In \bibinfo{booktitle}{\emph{Proceedings of the
  Fifth Berkeley Symposium on Mathematical Statistics and Probability, Volume
  I: Statistics}}. \bibinfo{publisher}{University of California Press},
  \bibinfo{address}{Berkeley, CA, USA}, \bibinfo{pages}{281--297}.
\newblock
\urldef\tempurl%
\url{https://digicoll.lib.berkeley.edu/record/113015}
\showURL{%
\tempurl}


\bibitem[\protect\citeauthoryear{Mai, Zeng, Potharaju, Xu, Suh, Venkataraman,
  Costa, Kim, Muthukrishnan, Kuppa, Dhulipalla, and Rao}{Mai
  et~al\mbox{.}}{2018}]%
        {chi}
\bibfield{author}{\bibinfo{person}{Luo Mai}, \bibinfo{person}{Kai Zeng},
  \bibinfo{person}{Rahul Potharaju}, \bibinfo{person}{Le Xu},
  \bibinfo{person}{Steve Suh}, \bibinfo{person}{Shivaram Venkataraman},
  \bibinfo{person}{Paolo Costa}, \bibinfo{person}{Terry Kim},
  \bibinfo{person}{Saravanan Muthukrishnan}, \bibinfo{person}{Vamsi Kuppa},
  \bibinfo{person}{Sudheer Dhulipalla}, {and} \bibinfo{person}{Sriram Rao}.}
  \bibinfo{year}{2018}\natexlab{}.
\newblock \showarticletitle{{Chi: a scalable and programmable control plane for
  distributed stream processing systems}}.
\newblock \bibinfo{journal}{\emph{Proc. {VLDB} Endow.}} \bibinfo{volume}{11},
  \bibinfo{number}{10} (\bibinfo{year}{2018}), \bibinfo{pages}{1303--1316}.
\newblock
\urldef\tempurl%
\url{https://doi.org/10.14778/3231751.3231765}
\showDOI{\tempurl}


\bibitem[\protect\citeauthoryear{Malewicz, Austern, Bik, Dehnert, Horn, Leiser,
  and Czajkowski}{Malewicz et~al\mbox{.}}{2010}]%
        {pregel}
\bibfield{author}{\bibinfo{person}{Grzegorz Malewicz},
  \bibinfo{person}{Matthew~H. Austern}, \bibinfo{person}{Aart J.~C. Bik},
  \bibinfo{person}{James~C. Dehnert}, \bibinfo{person}{Ilan Horn},
  \bibinfo{person}{Naty Leiser}, {and} \bibinfo{person}{Grzegorz Czajkowski}.}
  \bibinfo{year}{2010}\natexlab{}.
\newblock \showarticletitle{{Pregel}: A System for Large-Scale Graph
  Processing}. In \bibinfo{booktitle}{\emph{Proceedings of the 2010 ACM SIGMOD
  International Conference on Management of Data}}. \bibinfo{publisher}{ACM},
  \bibinfo{address}{New York, NY, USA}, \bibinfo{pages}{135--146}.
\newblock
\urldef\tempurl%
\url{https://doi.org/10.1145/1807167.1807184}
\showDOI{\tempurl}


\bibitem[\protect\citeauthoryear{Mattern}{Mattern}{1989}]%
        {credittermination}
\bibfield{author}{\bibinfo{person}{Friedemann Mattern}.}
  \bibinfo{year}{1989}\natexlab{}.
\newblock \showarticletitle{{Global Quiescence Detection Based on Credit
  Distribution and Recovery}}.
\newblock \bibinfo{journal}{\emph{Inform. Process. Lett.}}
  \bibinfo{volume}{30}, \bibinfo{number}{4} (\bibinfo{year}{1989}),
  \bibinfo{pages}{195--200}.
\newblock
\urldef\tempurl%
\url{https://doi.org/10.1016/0020-0190(89)90212-3}
\showDOI{\tempurl}


\bibitem[\protect\citeauthoryear{McKinney}{McKinney}{2010}]%
        {pandas}
\bibfield{author}{\bibinfo{person}{Wes McKinney}.}
  \bibinfo{year}{2010}\natexlab{}.
\newblock \showarticletitle{Data Structures for Statistical Computing in
  Python}. In \bibinfo{booktitle}{\emph{Proceedings of the 9th Python in
  Science Conference}}. \bibinfo{publisher}{SciPy}, \bibinfo{address}{Austin,
  TX}, \bibinfo{pages}{56--61}.
\newblock
\urldef\tempurl%
\url{https://doi.org/10.25080/Majora-92bf1922-00a}
\showDOI{\tempurl}


\bibitem[\protect\citeauthoryear{McSherry, Murray, Isaacs, and Isard}{McSherry
  et~al\mbox{.}}{2013}]%
        {differential}
\bibfield{author}{\bibinfo{person}{Frank McSherry}, \bibinfo{person}{Derek~G.
  Murray}, \bibinfo{person}{Rebecca Isaacs}, {and} \bibinfo{person}{Michael
  Isard}.} \bibinfo{year}{2013}\natexlab{}.
\newblock \showarticletitle{Differential Dataflow}. In
  \bibinfo{booktitle}{\emph{Sixth Biennial Conference on Innovative Data
  Systems Research (CIDR)}}. \bibinfo{publisher}{CIDR},
  \bibinfo{address}{Asilomar, CA, USA}, \bibinfo{pages}{1--12}.
\newblock


\bibitem[\protect\citeauthoryear{{Microsoft}}{{Microsoft}}{2026}]%
        {ssisforloop}
\bibfield{author}{\bibinfo{person}{{Microsoft}}.}
  \bibinfo{year}{2026}\natexlab{}.
\newblock \bibinfo{title}{For Loop Container}.
\newblock
  \bibinfo{howpublished}{\url{https://learn.microsoft.com/en-us/sql/integration-services/control-flow/for-loop-container}}.
\newblock
\newblock
\shownote{Accessed October 2026.}


\bibitem[\protect\citeauthoryear{Mierswa, Wurst, Klinkenberg, Scholz, and
  Euler}{Mierswa et~al\mbox{.}}{2006}]%
        {rapidminer}
\bibfield{author}{\bibinfo{person}{Ingo Mierswa}, \bibinfo{person}{Michael
  Wurst}, \bibinfo{person}{Ralf Klinkenberg}, \bibinfo{person}{Martin Scholz},
  {and} \bibinfo{person}{Timm Euler}.} \bibinfo{year}{2006}\natexlab{}.
\newblock \showarticletitle{{YALE}: Rapid Prototyping for Complex Data Mining
  Tasks}. In \bibinfo{booktitle}{\emph{Proceedings of the 12th {ACM} {SIGKDD}
  International Conference on Knowledge Discovery and Data Mining ({KDD})}}.
  \bibinfo{publisher}{ACM}, \bibinfo{address}{New York, NY, USA},
  \bibinfo{pages}{935--940}.
\newblock
\urldef\tempurl%
\url{https://doi.org/10.1145/1150402.1150531}
\showDOI{\tempurl}


\bibitem[\protect\citeauthoryear{Mihaylov, Ives, and Guha}{Mihaylov
  et~al\mbox{.}}{2012}]%
        {rex}
\bibfield{author}{\bibinfo{person}{Svilen~R. Mihaylov},
  \bibinfo{person}{Zachary~G. Ives}, {and} \bibinfo{person}{Sudipto Guha}.}
  \bibinfo{year}{2012}\natexlab{}.
\newblock \showarticletitle{{REX: recursive, delta-based data-centric
  computation}}.
\newblock \bibinfo{journal}{\emph{Proc. {VLDB} Endow.}} \bibinfo{volume}{5},
  \bibinfo{number}{11} (\bibinfo{year}{2012}), \bibinfo{pages}{1280--1291}.
\newblock
\urldef\tempurl%
\url{https://doi.org/10.14778/2350229.2350246}
\showDOI{\tempurl}


\bibitem[\protect\citeauthoryear{Murray, McSherry, Isaacs, Isard, Barham, and
  Abadi}{Murray et~al\mbox{.}}{2013}]%
        {naiad}
\bibfield{author}{\bibinfo{person}{Derek~G. Murray}, \bibinfo{person}{Frank
  McSherry}, \bibinfo{person}{Rebecca Isaacs}, \bibinfo{person}{Michael Isard},
  \bibinfo{person}{Paul Barham}, {and} \bibinfo{person}{Mart{\'i}n Abadi}.}
  \bibinfo{year}{2013}\natexlab{}.
\newblock \showarticletitle{Naiad: A Timely Dataflow System}. In
  \bibinfo{booktitle}{\emph{Proceedings of the 24th {ACM} Symposium on
  Operating Systems Principles ({SOSP})}}. \bibinfo{publisher}{ACM},
  \bibinfo{address}{New York, NY, USA}, \bibinfo{pages}{439--455}.
\newblock
\urldef\tempurl%
\url{https://doi.org/10.1145/2517349.2522738}
\showDOI{\tempurl}


\bibitem[\protect\citeauthoryear{Murray, Schwarzkopf, Smowton, Smith,
  Madhavapeddy, and Hand}{Murray et~al\mbox{.}}{2011}]%
        {ciel}
\bibfield{author}{\bibinfo{person}{Derek~G. Murray}, \bibinfo{person}{Malte
  Schwarzkopf}, \bibinfo{person}{Christopher Smowton}, \bibinfo{person}{Steven
  Smith}, \bibinfo{person}{Anil Madhavapeddy}, {and} \bibinfo{person}{Steven
  Hand}.} \bibinfo{year}{2011}\natexlab{}.
\newblock \showarticletitle{{CIEL}: A Universal Execution Engine for
  Distributed {Data-Flow} Computing}. In \bibinfo{booktitle}{\emph{8th USENIX
  Symposium on Networked Systems Design and Implementation (NSDI 11)}}.
  \bibinfo{publisher}{USENIX Association}, \bibinfo{address}{Boston, MA},
  \bibinfo{pages}{113--126}.
\newblock
\urldef\tempurl%
\url{https://www.usenix.org/conference/nsdi11/ciel-universal-execution-engine-distributed-data-flow-computing}
\showURL{%
\tempurl}


\bibitem[\protect\citeauthoryear{{n8n}}{{n8n}}{2026}]%
        {n8nloops}
\bibfield{author}{\bibinfo{person}{{n8n}}.} \bibinfo{year}{2026}\natexlab{}.
\newblock \bibinfo{title}{Loop}.
\newblock
  \bibinfo{howpublished}{\url{https://docs.n8n.io/flow-logic/looping/}}.
\newblock
\newblock
\shownote{Accessed November 1, 2026.}


\bibitem[\protect\citeauthoryear{Ni, Huang, Wang, and Li}{Ni
  et~al\mbox{.}}{2024}]%
        {icedtea}
\bibfield{author}{\bibinfo{person}{Shengquan Ni}, \bibinfo{person}{Yicong
  Huang}, \bibinfo{person}{Zuozhi Wang}, {and} \bibinfo{person}{Chen Li}.}
  \bibinfo{year}{2024}\natexlab{}.
\newblock \showarticletitle{IcedTea: Efficient and Responsive Time-Travel
  Debugging in Dataflow Systems}.
\newblock \bibinfo{journal}{\emph{Proc. {VLDB} Endow.}} \bibinfo{volume}{18},
  \bibinfo{number}{3} (\bibinfo{year}{2024}), \bibinfo{pages}{902--914}.
\newblock
\urldef\tempurl%
\url{https://doi.org/10.14778/3712221.3712251}
\showDOI{\tempurl}


\bibitem[\protect\citeauthoryear{Ni and Li}{Ni and Li}{2025}]%
        {stateretrieval}
\bibfield{author}{\bibinfo{person}{Shengquan Ni} {and} \bibinfo{person}{Chen
  Li}.} \bibinfo{year}{2025}\natexlab{}.
\newblock \showarticletitle{Responsive Retrieval of Consistent States in
  Pipelined Executions of Dataflows}. In \bibinfo{booktitle}{\emph{Workshop on
  Human-In-the-Loop Data Analytics ({HILDA} @ {SIGMOD})}}.
  \bibinfo{publisher}{ACM}, \bibinfo{address}{New York, NY, USA},
  \bibinfo{pages}{1--7}.
\newblock
\urldef\tempurl%
\url{https://doi.org/10.1145/3736733.3736743}
\showDOI{\tempurl}


\bibitem[\protect\citeauthoryear{Oinn, Greenwood, Addis, Alpdemir, Ferris,
  Glover, Goble, Goderis, Hull, Marvin, Li, Lord, Pocock, Senger, Stevens,
  Wipat, and Wroe}{Oinn et~al\mbox{.}}{2006}]%
        {taverna}
\bibfield{author}{\bibinfo{person}{Tom Oinn}, \bibinfo{person}{Mark Greenwood},
  \bibinfo{person}{Matthew Addis}, \bibinfo{person}{M.~Nedim Alpdemir},
  \bibinfo{person}{Justin Ferris}, \bibinfo{person}{Kevin Glover},
  \bibinfo{person}{Carole Goble}, \bibinfo{person}{Antoon Goderis},
  \bibinfo{person}{Duncan Hull}, \bibinfo{person}{Darren Marvin},
  \bibinfo{person}{Peter Li}, \bibinfo{person}{Phillip Lord},
  \bibinfo{person}{Matthew~R. Pocock}, \bibinfo{person}{Martin Senger},
  \bibinfo{person}{Robert Stevens}, \bibinfo{person}{Anil Wipat}, {and}
  \bibinfo{person}{Chris Wroe}.} \bibinfo{year}{2006}\natexlab{}.
\newblock \showarticletitle{{Taverna}: Lessons in Creating a Workflow
  Environment for the Life Sciences}.
\newblock \bibinfo{journal}{\emph{Concurrency and Computation: Practice and
  Experience}} \bibinfo{volume}{18}, \bibinfo{number}{10}
  (\bibinfo{year}{2006}), \bibinfo{pages}{1067--1100}.
\newblock
\urldef\tempurl%
\url{https://doi.org/10.1002/cpe.993}
\showDOI{\tempurl}


\bibitem[\protect\citeauthoryear{Pedregosa, Varoquaux, Gramfort, Michel,
  Thirion, Grisel, Blondel, Prettenhofer, Weiss, Dubourg, Vanderplas, Passos,
  Cournapeau, Brucher, Perrot, and {{\'E}}douard Duchesnay}{Pedregosa
  et~al\mbox{.}}{2011}]%
        {scikit}
\bibfield{author}{\bibinfo{person}{Fabian Pedregosa},
  \bibinfo{person}{Ga{{\"e}}l Varoquaux}, \bibinfo{person}{Alexandre Gramfort},
  \bibinfo{person}{Vincent Michel}, \bibinfo{person}{Bertrand Thirion},
  \bibinfo{person}{Olivier Grisel}, \bibinfo{person}{Mathieu Blondel},
  \bibinfo{person}{Peter Prettenhofer}, \bibinfo{person}{Ron Weiss},
  \bibinfo{person}{Vincent Dubourg}, \bibinfo{person}{Jake Vanderplas},
  \bibinfo{person}{Alexandre Passos}, \bibinfo{person}{David Cournapeau},
  \bibinfo{person}{Matthieu Brucher}, \bibinfo{person}{Matthieu Perrot}, {and}
  \bibinfo{person}{{{\'E}}douard Duchesnay}.} \bibinfo{year}{2011}\natexlab{}.
\newblock \showarticletitle{Scikit-learn: Machine Learning in {Python}}.
\newblock \bibinfo{journal}{\emph{Journal of Machine Learning Research}}
  \bibinfo{volume}{12}, \bibinfo{number}{85} (\bibinfo{year}{2011}),
  \bibinfo{pages}{2825--2830}.
\newblock
\urldef\tempurl%
\url{https://www.jmlr.org/papers/v12/pedregosa11a.html}
\showURL{%
\tempurl}


\bibitem[\protect\citeauthoryear{Power and Li}{Power and Li}{2010}]%
        {piccolo}
\bibfield{author}{\bibinfo{person}{Russell Power} {and}
  \bibinfo{person}{Jinyang Li}.} \bibinfo{year}{2010}\natexlab{}.
\newblock \showarticletitle{Piccolo: Building Fast, Distributed Programs with
  Partitioned Tables}. In \bibinfo{booktitle}{\emph{9th USENIX Symposium on
  Operating Systems Design and Implementation (OSDI 10)}}.
  \bibinfo{publisher}{USENIX Association}, \bibinfo{address}{Vancouver, BC},
  \bibinfo{pages}{293--306}.
\newblock
\urldef\tempurl%
\url{https://www.usenix.org/conference/osdi10/piccolo-building-fast-distributed-programs-partitioned-tables}
\showURL{%
\tempurl}


\bibitem[\protect\citeauthoryear{Rousseeuw}{Rousseeuw}{1987}]%
        {silhouettes}
\bibfield{author}{\bibinfo{person}{Peter~J. Rousseeuw}.}
  \bibinfo{year}{1987}\natexlab{}.
\newblock \showarticletitle{{Silhouettes: A graphical aid to the interpretation
  and validation of cluster analysis}}.
\newblock \bibinfo{journal}{\emph{J. Comput. Appl. Math.}}
  \bibinfo{volume}{20} (\bibinfo{year}{1987}), \bibinfo{pages}{53--65}.
\newblock
\urldef\tempurl%
\url{https://doi.org/10.1016/0377-0427(87)90125-7}
\showDOI{\tempurl}


\bibitem[\protect\citeauthoryear{Scheidegger, Koop, Santos, Vo, Callahan,
  Freire, and Silva}{Scheidegger et~al\mbox{.}}{2008}]%
        {vistrails}
\bibfield{author}{\bibinfo{person}{Carlos Scheidegger}, \bibinfo{person}{David
  Koop}, \bibinfo{person}{Emanuele Santos}, \bibinfo{person}{Huy Vo},
  \bibinfo{person}{Steven Callahan}, \bibinfo{person}{Juliana Freire}, {and}
  \bibinfo{person}{Cl{\'{a}}udio Silva}.} \bibinfo{year}{2008}\natexlab{}.
\newblock \showarticletitle{{Tackling the Provenance Challenge one layer at a
  time}}.
\newblock \bibinfo{journal}{\emph{Concurrency and Computation: Practice and
  Experience}} \bibinfo{volume}{20}, \bibinfo{number}{5}
  (\bibinfo{year}{2008}), \bibinfo{pages}{473--483}.
\newblock
\urldef\tempurl%
\url{https://doi.org/10.1002/cpe.1237}
\showDOI{\tempurl}


\bibitem[\protect\citeauthoryear{Shkapsky, Yang, Interlandi, Chiu, Condie, and
  Zaniolo}{Shkapsky et~al\mbox{.}}{2016}]%
        {bigdatalog}
\bibfield{author}{\bibinfo{person}{Alexander Shkapsky}, \bibinfo{person}{Mohan
  Yang}, \bibinfo{person}{Matteo Interlandi}, \bibinfo{person}{Hsuan Chiu},
  \bibinfo{person}{Tyson Condie}, {and} \bibinfo{person}{Carlo Zaniolo}.}
  \bibinfo{year}{2016}\natexlab{}.
\newblock \showarticletitle{{Big Data Analytics with Datalog Queries on
  Spark}}. In \bibinfo{booktitle}{\emph{Proceedings of the 2016 International
  Conference on Management of Data}}. \bibinfo{publisher}{ACM},
  \bibinfo{address}{New York, NY, USA}, \bibinfo{pages}{1135--1149}.
\newblock
\urldef\tempurl%
\url{https://doi.org/10.1145/2882903.2915229}
\showDOI{\tempurl}


\bibitem[\protect\citeauthoryear{Taylor, Huang, Hao, Lin, Chen, Wang, and
  Li}{Taylor et~al\mbox{.}}{2024}]%
        {scriptsvsgui}
\bibfield{author}{\bibinfo{person}{Alexander~K. Taylor},
  \bibinfo{person}{Yicong Huang}, \bibinfo{person}{Junheng Hao},
  \bibinfo{person}{Xinyuan Lin}, \bibinfo{person}{Xiusi Chen},
  \bibinfo{person}{Wei Wang}, {and} \bibinfo{person}{Chen Li}.}
  \bibinfo{year}{2024}\natexlab{}.
\newblock \showarticletitle{Data Science Tasks Implemented with Scripts versus
  {GUI}-Based Workflows: The Good, the Bad, and the Ugly}. In
  \bibinfo{booktitle}{\emph{2024 {IEEE} 40th International Conference on Data
  Engineering Workshops ({ICDEW})}}. \bibinfo{publisher}{IEEE},
  \bibinfo{address}{Piscataway, NJ, USA}, \bibinfo{pages}{267--277}.
\newblock
\urldef\tempurl%
\url{https://doi.org/10.1109/ICDEW61823.2024.00040}
\showDOI{\tempurl}


\bibitem[\protect\citeauthoryear{Tibshirani, Walther, and Hastie}{Tibshirani
  et~al\mbox{.}}{2001}]%
        {gapstat}
\bibfield{author}{\bibinfo{person}{Robert Tibshirani},
  \bibinfo{person}{Guenther Walther}, {and} \bibinfo{person}{Trevor Hastie}.}
  \bibinfo{year}{2001}\natexlab{}.
\newblock \showarticletitle{{Estimating the Number of Clusters in a Data Set
  via the Gap Statistic}}.
\newblock \bibinfo{journal}{\emph{Journal of the Royal Statistical Society
  Series B: Statistical Methodology}} \bibinfo{volume}{63}, \bibinfo{number}{2}
  (\bibinfo{year}{2001}), \bibinfo{pages}{411--423}.
\newblock
\urldef\tempurl%
\url{https://doi.org/10.1111/1467-9868.00293}
\showDOI{\tempurl}


\bibitem[\protect\citeauthoryear{Tucker, Maier, Sheard, and Fegaras}{Tucker
  et~al\mbox{.}}{2003}]%
        {punctuations}
\bibfield{author}{\bibinfo{person}{Peter~A. Tucker}, \bibinfo{person}{David
  Maier}, \bibinfo{person}{Tim Sheard}, {and} \bibinfo{person}{Leonidas
  Fegaras}.} \bibinfo{year}{2003}\natexlab{}.
\newblock \showarticletitle{Exploiting Punctuation Semantics in Continuous Data
  Streams}.
\newblock \bibinfo{journal}{\emph{{IEEE} Transactions on Knowledge and Data
  Engineering}} \bibinfo{volume}{15}, \bibinfo{number}{3}
  (\bibinfo{year}{2003}), \bibinfo{pages}{555--568}.
\newblock
\urldef\tempurl%
\url{https://doi.org/10.1109/TKDE.2003.1198390}
\showDOI{\tempurl}


\bibitem[\protect\citeauthoryear{van~der Aalst, ter Hofstede, Kiepuszewski, and
  Barros}{van~der Aalst et~al\mbox{.}}{2003}]%
        {patterns}
\bibfield{author}{\bibinfo{person}{W.M.P. van~der Aalst},
  \bibinfo{person}{A.H.M. ter Hofstede}, \bibinfo{person}{B. Kiepuszewski},
  {and} \bibinfo{person}{A.P. Barros}.} \bibinfo{year}{2003}\natexlab{}.
\newblock \showarticletitle{{Workflow Patterns}}.
\newblock \bibinfo{journal}{\emph{Distributed and Parallel Databases}}
  \bibinfo{volume}{14}, \bibinfo{number}{1} (\bibinfo{year}{2003}),
  \bibinfo{pages}{5--51}.
\newblock
\urldef\tempurl%
\url{https://doi.org/10.1023/a:1022883727209}
\showDOI{\tempurl}


\bibitem[\protect\citeauthoryear{Wang, Lee, Drucker, Marshall, and Gao}{Wang
  et~al\mbox{.}}{2025}]%
        {formulator}
\bibfield{author}{\bibinfo{person}{Chenglong Wang}, \bibinfo{person}{Bongshin
  Lee}, \bibinfo{person}{Steven~M. Drucker}, \bibinfo{person}{Dan Marshall},
  {and} \bibinfo{person}{Jianfeng Gao}.} \bibinfo{year}{2025}\natexlab{}.
\newblock \showarticletitle{{Data Formulator 2: Iterative Creation of Data
  Visualizations, with AI Transforming Data Along the Way}}. In
  \bibinfo{booktitle}{\emph{Proceedings of the 2025 CHI Conference on Human
  Factors in Computing Systems}}. \bibinfo{publisher}{ACM},
  \bibinfo{address}{New York, NY, USA}, Article \bibinfo{articleno}{677},
  \bibinfo{numpages}{17}~pages.
\newblock
\urldef\tempurl%
\url{https://doi.org/10.1145/3706598.3713296}
\showDOI{\tempurl}


\bibitem[\protect\citeauthoryear{Wang, Huang, Ni, Kumar, Alsudais, Liu, Lin,
  Ding, and Li}{Wang et~al\mbox{.}}{2024}]%
        {texera}
\bibfield{author}{\bibinfo{person}{Zuozhi Wang}, \bibinfo{person}{Yicong
  Huang}, \bibinfo{person}{Shengquan Ni}, \bibinfo{person}{Avinash Kumar},
  \bibinfo{person}{Sadeem Alsudais}, \bibinfo{person}{Xiaozhen Liu},
  \bibinfo{person}{Xinyuan Lin}, \bibinfo{person}{Yunyan Ding}, {and}
  \bibinfo{person}{Chen Li}.} \bibinfo{year}{2024}\natexlab{}.
\newblock \showarticletitle{Texera: A System for Collaborative and Interactive
  Data Analytics Using Workflows}.
\newblock \bibinfo{journal}{\emph{Proc. {VLDB} Endow.}} \bibinfo{volume}{17},
  \bibinfo{number}{11} (\bibinfo{year}{2024}), \bibinfo{pages}{3580--3588}.
\newblock
\urldef\tempurl%
\url{https://doi.org/10.14778/3681954.3682022}
\showDOI{\tempurl}


\bibitem[\protect\citeauthoryear{Wang, Ni, Kumar, and Li}{Wang
  et~al\mbox{.}}{2022}]%
        {fries}
\bibfield{author}{\bibinfo{person}{Zuozhi Wang}, \bibinfo{person}{Shengquan
  Ni}, \bibinfo{person}{Avinash Kumar}, {and} \bibinfo{person}{Chen Li}.}
  \bibinfo{year}{2022}\natexlab{}.
\newblock \showarticletitle{{Fries: fast and consistent runtime reconfiguration
  in dataflow systems with transactional guarantees}}.
\newblock \bibinfo{journal}{\emph{Proc. {VLDB} Endow.}} \bibinfo{volume}{16},
  \bibinfo{number}{2} (\bibinfo{year}{2022}), \bibinfo{pages}{256--268}.
\newblock
\urldef\tempurl%
\url{https://doi.org/10.14778/3565816.3565827}
\showDOI{\tempurl}


\bibitem[\protect\citeauthoryear{Wilde, Hategan, Wozniak, Clifford, Katz, and
  Foster}{Wilde et~al\mbox{.}}{2011}]%
        {swiftwf}
\bibfield{author}{\bibinfo{person}{Michael Wilde}, \bibinfo{person}{Mihael
  Hategan}, \bibinfo{person}{Justin~M. Wozniak}, \bibinfo{person}{Ben
  Clifford}, \bibinfo{person}{Daniel~S. Katz}, {and} \bibinfo{person}{Ian
  Foster}.} \bibinfo{year}{2011}\natexlab{}.
\newblock \showarticletitle{{Swift: A language for distributed parallel
  scripting}}.
\newblock \bibinfo{journal}{\emph{Parallel Comput.}} \bibinfo{volume}{37},
  \bibinfo{number}{9} (\bibinfo{year}{2011}), \bibinfo{pages}{633--652}.
\newblock
\urldef\tempurl%
\url{https://doi.org/10.1016/j.parco.2011.05.005}
\showDOI{\tempurl}


\bibitem[\protect\citeauthoryear{Yu, Abadi, Barham, Brevdo, Burrows, Davis,
  Dean, Ghemawat, Harley, Hawkins, Isard, Kudlur, Monga, Murray, and Zheng}{Yu
  et~al\mbox{.}}{2018}]%
        {tfcontrolflow}
\bibfield{author}{\bibinfo{person}{Yuan Yu}, \bibinfo{person}{Mart{\'\i}n
  Abadi}, \bibinfo{person}{Paul Barham}, \bibinfo{person}{Eugene Brevdo},
  \bibinfo{person}{Mike Burrows}, \bibinfo{person}{Andy Davis},
  \bibinfo{person}{Jeff Dean}, \bibinfo{person}{Sanjay Ghemawat},
  \bibinfo{person}{Tim Harley}, \bibinfo{person}{Peter Hawkins},
  \bibinfo{person}{Michael Isard}, \bibinfo{person}{Manjunath Kudlur},
  \bibinfo{person}{Rajat Monga}, \bibinfo{person}{Derek~G. Murray}, {and}
  \bibinfo{person}{Xiaoqiang Zheng}.} \bibinfo{year}{2018}\natexlab{}.
\newblock \showarticletitle{Dynamic Control Flow in Large-Scale Machine
  Learning}. In \bibinfo{booktitle}{\emph{Proceedings of the Thirteenth EuroSys
  Conference}}. \bibinfo{publisher}{ACM}, \bibinfo{address}{New York, NY, USA},
  \bibinfo{pages}{18:1--18:15}.
\newblock
\urldef\tempurl%
\url{https://doi.org/10.1145/3190508.3190551}
\showDOI{\tempurl}


\bibitem[\protect\citeauthoryear{Zachary}{Zachary}{1977}]%
        {zachary1977}
\bibfield{author}{\bibinfo{person}{Wayne~W. Zachary}.}
  \bibinfo{year}{1977}\natexlab{}.
\newblock \showarticletitle{An Information Flow Model for Conflict and Fission
  in Small Groups}.
\newblock \bibinfo{journal}{\emph{Journal of Anthropological Research}}
  \bibinfo{volume}{33}, \bibinfo{number}{4} (\bibinfo{year}{1977}),
  \bibinfo{pages}{452--473}.
\newblock
\urldef\tempurl%
\url{https://doi.org/10.1086/jar.33.4.3629752}
\showDOI{\tempurl}


\bibitem[\protect\citeauthoryear{Zaharia, Chowdhury, Das, Dave, Ma, McCauley,
  Franklin, Shenker, and Stoica}{Zaharia et~al\mbox{.}}{2012}]%
        {spark}
\bibfield{author}{\bibinfo{person}{Matei Zaharia}, \bibinfo{person}{Mosharaf
  Chowdhury}, \bibinfo{person}{Tathagata Das}, \bibinfo{person}{Ankur Dave},
  \bibinfo{person}{Justin Ma}, \bibinfo{person}{Murphy McCauley},
  \bibinfo{person}{Michael~J. Franklin}, \bibinfo{person}{Scott Shenker}, {and}
  \bibinfo{person}{Ion Stoica}.} \bibinfo{year}{2012}\natexlab{}.
\newblock \showarticletitle{Resilient Distributed Datasets: A Fault-Tolerant
  Abstraction for In-Memory Cluster Computing}. In
  \bibinfo{booktitle}{\emph{9th {USENIX} Symposium on Networked Systems Design
  and Implementation ({NSDI})}}. \bibinfo{publisher}{USENIX Association},
  \bibinfo{address}{Berkeley, CA, USA}, \bibinfo{pages}{15--28}.
\newblock


\end{thebibliography}
\endgroup

\end{document}